%% file: main.tex
\pdfoutput=1
\documentclass[prl,reprint,amsmath,amssymb,floatfix,superscriptaddress,nofootinbib]{revtex4-2}

\usepackage{graphicx}
\usepackage{bm}
\usepackage{amsthm}
\usepackage{physics}
\usepackage{dsfont}
\usepackage{booktabs}
\usepackage{xcolor}
\usepackage{subcaption}
\usepackage{ragged2e}
\usepackage{hyperref}
\usepackage{tikz}
\usepackage{needspace}
\usetikzlibrary{arrows.meta,calc,decorations.pathreplacing,fadings}

\colorlet{lat}{black!55}
\colorlet{Acol}{blue!55!black}
\colorlet{Bcol}{orange!88!red}
\colorlet{Ccol}{teal!62!black}
\colorlet{tube}{blue!6}
\colorlet{hilite}{orange!88!red}
\colorlet{psicol}{blue!52!black}

\newtheorem{theorem}{Theorem}
\newtheorem{lemma}[theorem]{Lemma}

\newtheorem{proposition}[theorem]{Proposition}
\theoremstyle{definition}
\newtheorem{definition}{Definition}

\providecommand{\bsig}{\bm{\sigma}}
\newcommand{\cG}{\mathcal{G}}
\newcommand{\cX}{\mathcal{X}}
\newcommand{\T}{\mathsf{T}}
\newcommand{\cZ}{\mathcal{Z}}
\newcommand{\Zslit}{\mathcal{Z}^{D}}
\newcommand{\head}[1]{\textbf{#1}.---}
\newcommand{\emhead}[1]{\par\medskip\noindent\textbf{#1}\par\nopagebreak\smallskip}
\newcommand{\SM}{SM}
\makeatletter
\AtBeginDocument{\let\SM@l@section\l@section\let\SM@l@subsection\l@subsection}
\newcommand{\SMtocoff}{\let\l@section\@gobbletwo\let\l@subsection\@gobbletwo\let\l@subsubsection\@gobbletwo}
\newcommand{\SMtocon}{\let\l@section\SM@l@section\let\l@subsection\SM@l@subsection\let\l@subsubsection\@gobbletwo}
\makeatother

\tikzset{sixv/.style={line width=0.35pt}, sixvarr/.style={sixv,-{Latex[length=1.1mm]}}}
\newcommand{\sixvAone}{\tikz[baseline=-0.55ex,scale=0.26]{%
  \draw[sixv] (-1,0)--(1,0) (0,-1)--(0,1);
  \draw[sixvarr] (0,0)--(0,1); \draw[sixvarr] (0,0)--(0,-1);
  \draw[sixvarr] (1,0)--(0,0); \draw[sixvarr] (-1,0)--(0,0);}}
\newcommand{\sixvAtwo}{\tikz[baseline=-0.55ex,scale=0.26]{%
  \draw[sixv] (-1,0)--(1,0) (0,-1)--(0,1);
  \draw[sixvarr] (0,1)--(0,0); \draw[sixvarr] (0,-1)--(0,0);
  \draw[sixvarr] (0,0)--(1,0); \draw[sixvarr] (0,0)--(-1,0);}}
\newcommand{\sixvBone}{\tikz[baseline=-0.55ex,scale=0.26]{%
  \draw[sixv] (-1,0)--(1,0) (0,-1)--(0,1);
  \draw[sixvarr] (0,1)--(0,0); \draw[sixvarr] (0,0)--(0,-1);
  \draw[sixvarr] (-1,0)--(0,0); \draw[sixvarr] (0,0)--(1,0);}}
\newcommand{\sixvBtwo}{\tikz[baseline=-0.55ex,scale=0.26]{%
  \draw[sixv] (-1,0)--(1,0) (0,-1)--(0,1);
  \draw[sixvarr] (0,0)--(0,1); \draw[sixvarr] (0,-1)--(0,0);
  \draw[sixvarr] (1,0)--(0,0); \draw[sixvarr] (0,0)--(-1,0);}}
\newcommand{\sixvCone}{\tikz[baseline=-0.55ex,scale=0.26]{%
  \draw[sixv] (-1,0)--(1,0) (0,-1)--(0,1);
  \draw[sixvarr] (0,0)--(0,1); \draw[sixvarr] (0,0)--(1,0);
  \draw[sixvarr] (0,-1)--(0,0); \draw[sixvarr] (-1,0)--(0,0);}}
\newcommand{\sixvCtwo}{\tikz[baseline=-0.55ex,scale=0.26]{%
  \draw[sixv] (-1,0)--(1,0) (0,-1)--(0,1);
  \draw[sixvarr] (0,1)--(0,0); \draw[sixvarr] (1,0)--(0,0);
  \draw[sixvarr] (0,0)--(0,-1); \draw[sixvarr] (0,0)--(-1,0);}}

\begin{document}
\raggedbottom

\title{Non-equilibrium boundary transition from thermal bulk criticality}

\author{Subhayan Sahu}
\email{ssahu@pitp.ca}
\affiliation{Perimeter Institute for Theoretical Physics, Waterloo, Ontario N2L 2Y5, Canada}
\author{Yijian Zou}
\email{yijianzo@amazon.com}
\affiliation{Perimeter Institute for Theoretical Physics, Waterloo, Ontario N2L 2Y5, Canada}
\affiliation{Amazon Center for Quantum Computing, Pasadena, CA 91125, USA}\thanks{This work was completed prior to joining Amazon.}
\author{Timothy~H.~Hsieh}
\affiliation{Perimeter Institute for Theoretical Physics, Waterloo, Ontario N2L 2Y5, Canada}
\affiliation{Department of Physics and Astronomy, University of Waterloo, Ontario N2L 3G1, Canada}

\begin{abstract}
While a classical Gibbs state is Markovian at every temperature, even at a thermal critical point, we show that its spatial boundary can undergo a non-Markovian transition tuned by a single boundary parameter. Specifically, in the tricritical Ising model, we find that tuning the boundary fugacity drives a transition between two asymptotically Markovian phases, which become local Gibbs states when coarse-grained to a sublinear length.  These two phases, one with and one without long-range order (`extraordinary' and `ordinary' boundaries, respectively), are separated by a non-Markovian transition (`special' boundary) in which the conditional mutual information (CMI) is scale invariant.  We also find that bulk marginals have scale-invariant CMI, and we verify the scaling and renormalization-group predictions for the CMI in the Ising and compact boson models.

\end{abstract}

\maketitle
\addtocontents{toc}{\protect\SMtocoff}

\head{Introduction}Thermal equilibrium has a simple information-theoretic structure. The Gibbs
state of a local classical Hamiltonian is Markovian: two regions $A,C$ fully separated by a buffer $B$ are independent when conditioned on $B$, and the conditional mutual information (CMI)
$I(A:C|B) = S(AB) + S(BC) - S(B) - S(ABC)$ vanishes~\cite{HammersleyClifford1971,Besag1974,Grimmett1973}. This holds at every
temperature, and in particular at a thermal critical point: even when correlations decay slowly in space, the conditional correlations vanish.  For Gibbs states of local quantum Hamiltonians, the CMI decays exponentially with the width of the buffer \cite{ChenRouze2025}; its characteristic length scale-- the Markov length-- is finite. Therefore, a
defining feature of {\it non-equilibrium} classical and quantum states is long-ranged CMI, and of particular interest is non-equilibrium criticality.  Diverging Markov length in non-equilibrium transitions can be driven by decohering equilibrium states \cite{SangHsieh2025, ZhangGopalakrishnan2025,zhang2025stabilitymixedstatephasesweak,vijay2026informationcriticalphasesdecoherence,NegariSahu2026Memory,NegariSahu2026Coherent} and also  arise in the steady states of dynamics breaking detailed balance  ~\cite{ChenGrover2025DP,ChenGrover2026RG,ChenGrover2026}.

\begin{figure}[!t]
\centering
\resizebox{\columnwidth}{!}{\input{figures/fig1_setup}}
\caption{\justifying (a) Marginals of a two-dimensional critical Gibbs state on a line, at the
boundary or in the bulk. (b) A window of $N$ sites is
coarse-grained into $M$ blocks of sublinear length $\ell\sim o(N)$~\cite{NoteONotation}; $\varepsilon_k(\ell)$ is the contiguous `block' CMI of two
blocks separated by $k$ blocks [Eq.~\eqref{eq:distance}]. (c) Boundary marginal of the tricritical Ising model can be tuned through a non-Markovian special point separating two asymptotically Markovian phases by changing the boundary fugacity $\lambda$.}
\label{fig:setup}
\end{figure}
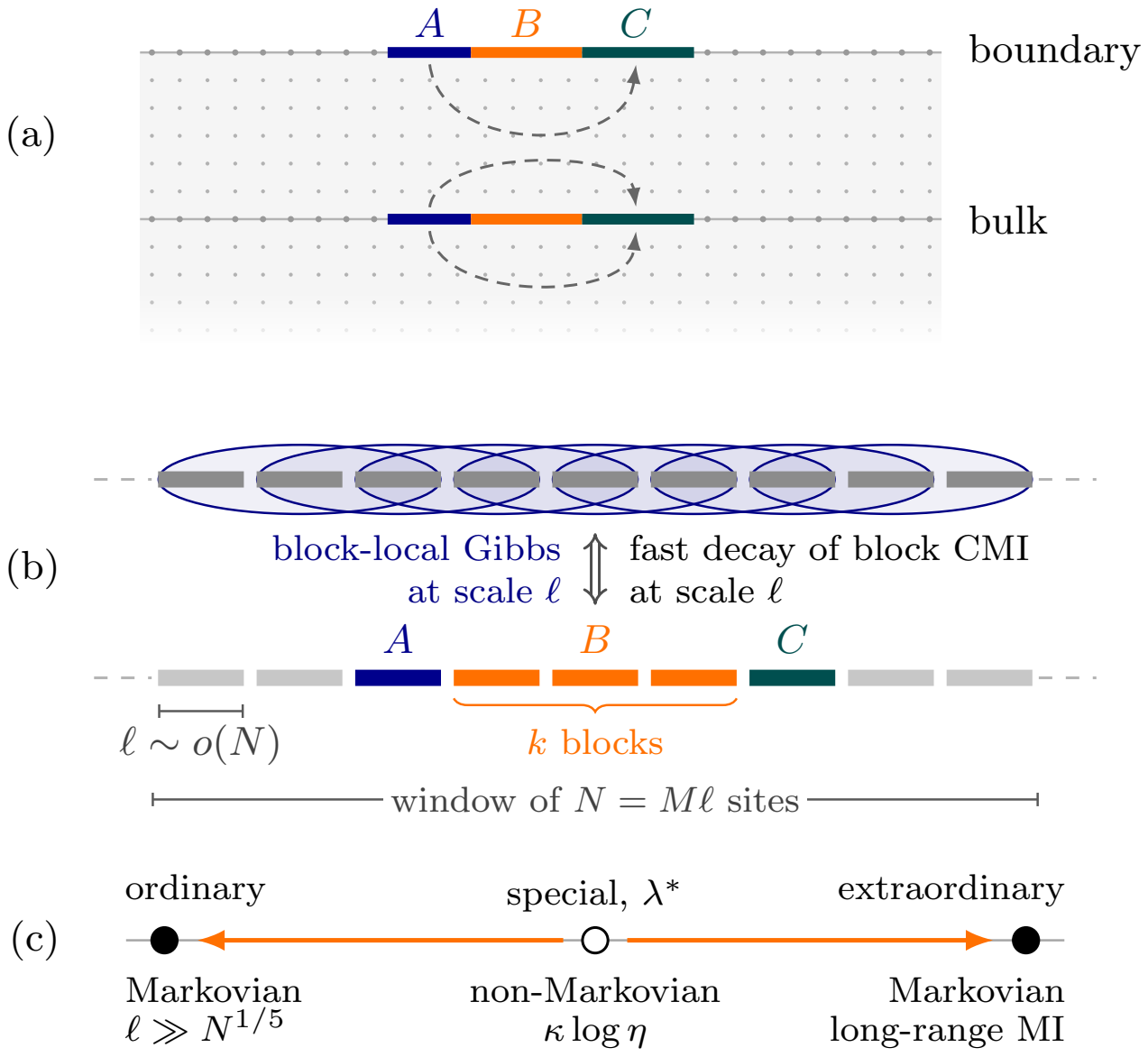

In this work, we present a new mechanism for realizing non-equilibrium transitions.  We consider a $d$ dimensional marginal of a $d+1$ dimensional thermal system; while the bulk system is Markovian, the marginal system need not be \cite{Schonmann1989,vanEnter1993,ZhangGopalakrishnan2025}, as a buffer on the marginal doesn't shield correlations through the bulk [Fig.~\ref{fig:setup}(a)].
At high temperature, the bulk is disordered and its exponentially decaying correlations mediate only short-ranged conditional correlations on the boundary [Supplemental Material (\SM)].  However, when the bulk is at a critical point, we show that the marginal system can exhibit a rich variety of phenomena and in particular, tuning a single parameter of the marginal can drive a non-Markovian transition between two Markovian phases.

Specifically, the boundary marginal of a bulk critical point can be in different universality
classes~\cite{Binder1983,Diehl1986,Diehl1997,Cardy1984,Cardy1989,AffleckLudwig1991,Cardy2004BCFT}
. We demonstrate that the boundary phases and their transitions have a non-equilibrium information-theoretical signature, whose IR behavior we probe using ``block'' CMI, in which the subsystems $A,B,C$ all scale with total system size $N$ ([Fig.~\ref{fig:setup}(b)]).  In \cite{ChenGrover2026RG, ChenGrover2026}, it was emphasized that whether the block CMI is finite or zero in the thermodynamic limit determines whether the state flows under RG to a (non)Markovian fixed point.  We provide a structural characterization of asymptotically Markovian states--those with decaying block CMI--in terms of block-local Gibbs states~\cite{KatoBrandao2019} at a given coarse-graining scale  $\ell \sim o(N)$ ([Fig.~\ref{fig:setup}(b)]).
We find that in the tricritical Ising (TCI) model a single boundary fugacity drives the boundary marginal from the \emph{ordinary} phase which is asymptotically
Markovian, through a non-Markovian \emph{special} point with conformal-invariant CMI, to a Markovian but long-range correlated \emph{extraordinary} phase
[Fig.~\ref{fig:setup}(c)].
We also show that one dimensional marginals embedded in the bulk [Fig.~\ref{fig:setup}(a)], which can be mapped by a quantum-classical mapping into completely dephased quantum critical ground
states \cite{Zou2023}, have a conformal-invariant CMI~\cite{Stephan2009,AlcarazRajabpour2013,AlcarazRajabpour2014,Stephan2014,Zou2023}.

By conformal-invariant CMI, we mean that the CMI
of three contiguous segments with endpoints $x_1<x_2<x_3<x_4$ is invariant under the global
conformal transformations of the line, and depends on the endpoints only through their cross ratio $\eta=x_{31}x_{42}/(x_{41}x_{32})$, with $x_{ij}=x_i-x_j$ as,
\begin{equation}\label{eq:cmi_eta}
I(A:C|B)=\kappa\log\eta,\quad(\kappa>0).
\end{equation}
Conformal invariance implies scale invariance, i.e. the block CMI $I(A\!:\!C|B)\big|_{|A|= |C| =\ell, |B|=k\ell} \equiv \varepsilon_k(\ell)$ is independent of $\ell$,
\begin{equation}
\label{eq:main_bulk}
\varepsilon_k(\ell)=\kappa\log\underbrace{\frac{(k+1)^2}{k(k+2)}}_{\eta_k}\xrightarrow{\;k\gg1\;}\;\frac{\kappa}{k^2}.
\end{equation}
Marginals with conformal-invariant CMI are asymptotically non-Markovian.

\head{Markovianity at a sublinear scale} We first define block-local Gibbs states and characterize them in terms of CMI. Consider the marginal $\rho$ of the Gibbs state on a window
of $N$ contiguous sites of an infinite line, coarse-grained into $M=N/\ell$ blocks of $\ell$ sites,
with $N\gg\ell\gg1$. We call a distribution \emph{block-local Gibbs at scale $\ell$} ($\mathrm{BLG}_\ell$) if it is the
Gibbs state of a Hamiltonian that couples only neighboring blocks, with no bound on the strength of
the couplings. These are the Markov chains of blocks. The non-Markovianity of $\rho$ at scale
$\ell$ is its relative entropy to the closest $\mathrm{BLG}_\ell$,
\begin{equation}\label{eq:distance}
\mathcal N(\rho;\ell)=\min_{q \in \mathrm{BLG}_\ell}D(\rho\|q)=\sum_{k=1}^{M-2}(M-1-k)\,\varepsilon_k(\ell),
\end{equation}
where $\varepsilon_k(\ell)$ is the CMI of two blocks separated by a buffer of $k$ blocks [Fig.~\ref{fig:setup}(b)]. The second equality is exact for a translation-invariant classical
distribution (End Matter), and is the classical counterpart of the approximate Markov chains of
quantum information theory~\cite{FawziRenner2015,KatoBrandao2019}. We call $\rho$
\emph{asymptotically Markovian} if $\mathcal N(\rho;\ell)\to0$ as $N\to\infty$ at some sublinear
scale $\ell=o(N)$, and \emph{asymptotically non-Markovian} if it stays bounded away from zero at
every such scale.

Equation~\eqref{eq:distance} has a structural and an operational consequence. Structurally, the
question is whether the block CMIs at a fixed shape vanish as the scale $\ell$ grows, and not how
the CMI decays with the buffer at a fixed scale. A scale-invariant $\varepsilon_k$
gives
$\mathcal N\propto M$ and a non-Markovian state. Block CMIs that decay with $\ell$ fast enough that
$M\sum_k\varepsilon_k(\ell)\to0$ give an asymptotically Markovian state, even if they decay only as
a power of $k$, in which case the Markov length defined by CMI for $O(1)$ sized $A,C$ is infinite~\cite{ChenGrover2026}. Operationally, a state
that is Markovian at scale $\ell\sim o(N)$ is the stationary state of a reversible block-local Markovian process, namely a Glauber dynamics local at scale $\ell$~\cite{Glauber1963,Martinelli1999}, although how fast this dynamics reaches it depends on its mixing time. Furthermore, when distant blocks are uncorrelated, such states can be prepared from
a product state using just two layers of local classical channels of range
$3\ell$~\cite{KatoBrandao2019,BrandaoKastoryano2019, SwingleKim2014}, with a light cone that is sublinear in $N$
(End Matter). Conversely, a mutual information (MI) of order one between blocks at a distance of order $N$  rules
out every preparation with light-cone radius $o(N)$~\cite{Bravyi_2006}.
A state with
long-range order can be asymptotically Markovian and still require a light cone radius  of order $O(N)$.

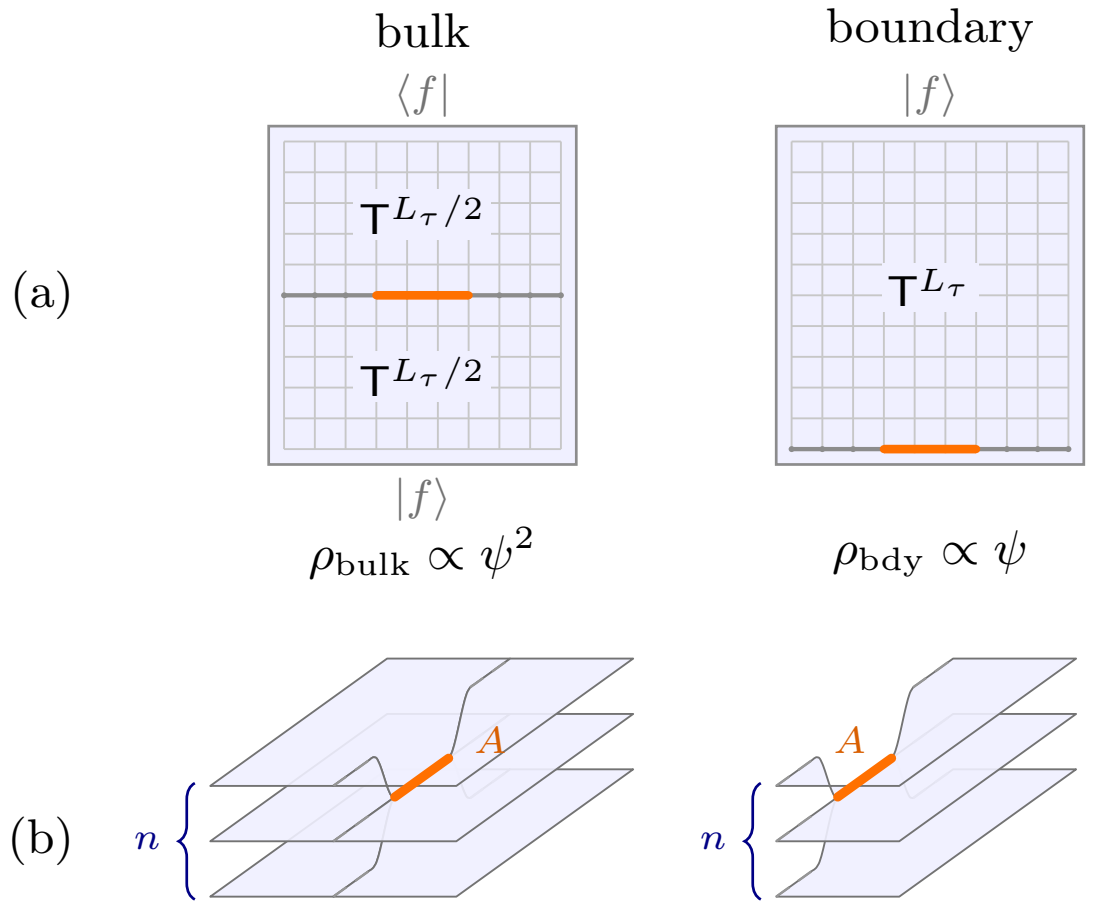
\begin{figure}[t]
\centering
\resizebox{0.85\columnwidth}{!}{\input{figures/fig2_transfer_replica}}
\caption{\justifying (a)
Gibbs marginals can be mapped to critical 1d ground states $\psi(\bsig)$ by quantum-classical mapping. (b) Replica geometry of $Z_{n,A}$: $n$
copies of the plane (bulk) or of the half-plane (boundary) whose rows are glued along $A$ (orange)
and decoupled elsewhere (dashed).}
\label{fig:transfer_replica}
\end{figure}

\head{Replica computation of CMI}Consider a two-dimensional classical Gibbs state on a patch of
$L\times L_\tau$ sites, and its row-to-row transfer matrix $\T$,
which acts on the configurations $\bsig$ of a row [Fig.~\ref{fig:transfer_replica}(a)]. Its leading
eigenvector $\ket{\psi}=\sum_{\bsig}\psi(\bsig)\ket{\bsig}$ is non-negative (Perron--Frobenius), and, by the
quantum-classical mapping, is the quantum critical ground state at a thermal critical point. Summing
the spins of the far edge of the patch is an overlap with the uniform state
$\ket{f}=\bigotimes_i\sum_\sigma\ket{\sigma}_i$, and $\T^{L_\tau}\ket{f}\propto\ket{\psi}$ as
$L_\tau\to\infty$. A row in the bulk therefore receives one factor of $\psi$ from each half of the
patch, and the boundary row a single one,
\begin{equation}\label{eq:marginals}
\rho_{\rm bulk}(\bsig)\propto\psi(\bsig)^2,\qquad
\rho_{\rm bdy}(\bsig)\propto\psi(\bsig)\,e^{\lambda\sum_iw(\sigma_i)},
\end{equation}
where $\lambda\sum_iw(\sigma_i)$ is a boundary term added to the 2d Hamiltonian, with fugacity $\lambda$ and $w(\sigma_i)$ some local spin functional.

The Shannon entropy of a segment $A$ follows from the replica trick,
$S_A=-\partial_n\log Z_{n,A}|_{n\to1}$, with
\begin{equation}\label{eq:replica}
Z_{n,A}=\sum_{\bsig_A}\Big(\sum_{\bsig_{A^c}}\rho(\bsig)\Big)^n.
\end{equation}
Read as a Euclidean path integral, this is the partition function of $n$ decoupled copies
of the two-dimensional critical theory whose spins are identified, or \emph{glued}, along $A$
[Fig.~\ref{fig:transfer_replica}(b)]~\cite{Stephan2011,Stephan2014}; for the boundary marginal the
copies are half-planes. In both cases $Z_{n,A}$ is the overlap of the replicated ground state with a boundary
state that changes from decoupled to glued at the two ends of $A$.

At a critical point we \emph{assume} that, at scales much larger than the lattice spacing, the CMI
of three contiguous segments depends on the endpoints only through their cross
ratio. Since $\eta$ is multiplicative
under the chain rule $I(DA:C|B)=I(A:C|B)+I(D:C|AB)$, this fixes (End Matter) the form Eq.~\eqref{eq:cmi_eta}.

The replica construction provides a sufficient condition for conformal invariance. If the glued edge flows to a conformal
boundary condition distinct from the decoupled one, the ends of $A$ carry
boundary-condition-changing (bcc) operators of dimension $h^{(n)}$, and
$Z_{n,A}\propto\alpha_n^{\ell_A}\ell_A^{-2h^{(n)}}$. If, moreover, $h^{(n)}$ is differentiable at
$n=1$, where $h^{(1)}=0$ (fixed by normalization), Eq.~\eqref{eq:cmi_eta} follows with
$\kappa=2\,\partial_nh^{(n)}|_{n\to1}$. This condition is not necessary: at Ising criticality
$h^{(n)}$ jumps at $n=1$, and yet Eq.~\eqref{eq:cmi_eta} holds, as we show below.

Conformal invariance and CMI scaling with $\kappa>0$ has two consequences (Proposition~\ref{prop:gluing} of the \SM). First, the
block CMIs do not decay with the scale, and Eq.~\eqref{eq:distance} gives
$\mathcal N=\kappa[(M-1)\log2-\log M]$, which grows linearly in $M$ at every sublinear scale: the
marginal is asymptotically non-Markovian. Second, the MI of two disjoint intervals is likewise a
function $G(\eta')$ of their cross ratio $\eta' = 1- 1/\eta$. When $G\neq0$
, intervals of length and separation of order $N$ share a MI of order one, which rules out
a sublinear light cone.

\begin{figure}[t]
\centering
\includegraphics[width=\columnwidth]{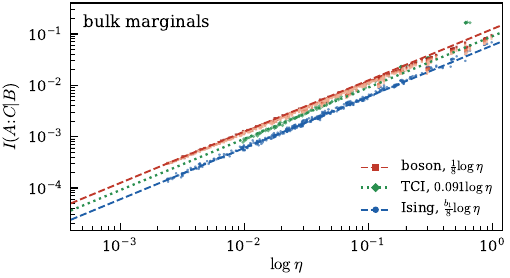}
\caption{\justifying CMI of the bulk marginals of the critical Ising, tricritical Ising (TCI)
and six-vertex models against $\log\eta$, from DMRG on rings of $N=16$--$64$ sites, for
$|A|=|C|=1,2,3$ and all buffers. The four shades of red are four values of the Luttinger parameter.
Dashed lines are the predictions $\tfrac{b_1}{8}\log\eta$ and $\tfrac18\log\eta$; the dotted line
is a fit.}
\label{fig:bulk_vs_surface}
\end{figure}

\begin{figure*}[t]
\centering
\includegraphics[width=\textwidth]{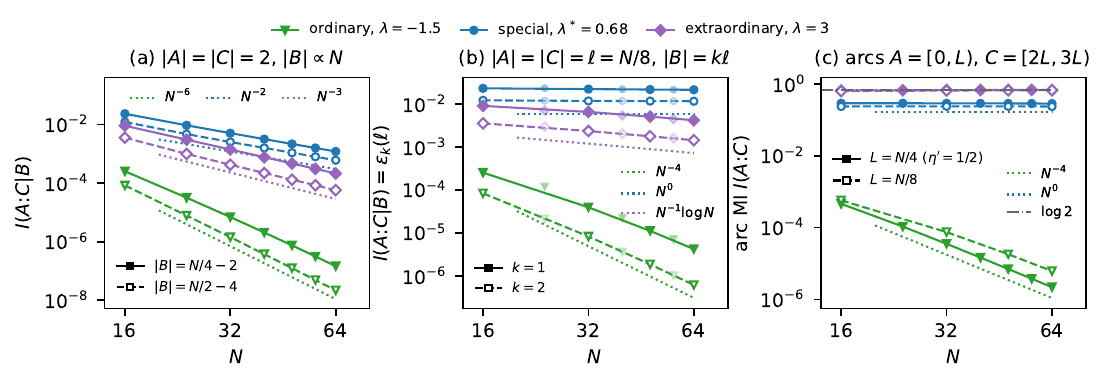}
\caption{\justifying Boundary marginal of the tricritical Ising model realized in the golden chain, at the
ordinary ($\lambda=-1.5$), special ($\lambda^*=0.68$) and extraordinary ($\lambda=3$) boundaries, from the DMRG ground states on rings of $N=16$--$64$ sites, by exact contraction.
(a) CMI of fixed
blocks $|A|=|C|=2$, with $|B|=N/4-2$ (filled) and $|B|=N/2-4$ (open). (b) Block CMI
$\varepsilon_k(\ell)$ for $\ell=N/8$, with $k=1$ (filled) and $k=2$ (open); faint markers have odd
$\ell$. (c) MI of two arcs of $L$ sites at distance $L$, for $L=N/4$ (filled, $\eta'=\tfrac12$) and
$L=N/8$ (open). Dotted lines are the powers $N^{-q}$ predicted in the text, and the dash-dotted
line is $\log2$.}
\label{fig:tci_fss}
\end{figure*}

\head{Bulk marginals at criticality} We show that the conformal scaling with $\kappa>0$ holds generically for bulk marginals of critical Gibbs states. We study three models: the critical Ising model, the tricritical Ising model
realized by the golden chain of Fibonacci anyons~\cite{Feiguin2007,Trebst2008}, and the six-vertex
model, whose critical line is a compact boson with a continuously varying Luttinger parameter $K$. Figure~\ref{fig:bulk_vs_surface} shows the CMI of the three bulk marginals, from density-matrix renormalization group (DMRG) ground states on rings of up to $64$ sites. For each model the data
for all sizes and geometries collapse onto Eq.~\eqref{eq:cmi_eta}. The coefficient agrees
with $\kappa=b_1/8\approx0.060$ for the Ising model, known from the Shannon entropy of the critical
Ising chain~\cite{Stephan2014, Rajabpour2026}, and with $\tfrac18$ for the compact boson at four values of $K$,
and we find $\kappa\approx0.09$ for the tricritical Ising model. The bulk marginals are therefore
asymptotically non-Markovian.

For the compact boson Eq.~\eqref{eq:cmi_eta} we have an analytic prediction: the lattice spin is a conserved density,
$Z\simeq-\partial_x\varphi/\pi$, so identifying the spins of the replicas pins their relative
fields along $A$, a Dirichlet condition, as opposed to the Neumann condition of the decoupled
replicas. Then $h^{(n)}=(n-1)/16$ is analytic at $n=1$, and $\kappa=\tfrac18$ on the whole
critical line, as a replica-free computation confirms (\SM).

In the Ising and tricritical Ising
models the lattice spin reads the scaling fields inexactly, and the fate of gluing can be understood perturbatively. Gluing implements an attractive coupling $u\sum_{\alpha<\beta}\int_A\!dx\,\mathcal O_\alpha\mathcal O_\beta$ between the replicas, where $\mathcal O$ (of dimension $\Delta_{\mathcal O}$) is the most
relevant operator carried by the lattice spin. The gluing coupling is relevant for
$2\Delta_{\mathcal O}<1$ since the line is
one-dimensional. The bulk lattice spins of
Ising and tricritical Ising models carry the spin field $\sigma$, with $2\Delta_\sigma=\tfrac14$
and $\tfrac3{20}$, so the decoupled replica are unstable and gluing is strongly relevant. For replica index $n > 1$, this implies $Z_{n,A}\propto\alpha_n^{\ell_A}\,\ell_A^{-2h^{(n)}}$, where $h^{(n)}$ is the bcc operator dimension, and a subsystem R\'enyi entropy $S_A^{(n)}=s_0^{(n)}+\alpha^{(n)}\,\ell_A+\kappa^{(n)}\log\ell_A$. This implies a conformal scaling of the R\'enyi-CMI for $n>1$. The $n\to 1$ limit might be singular, however, and $\kappa$ may not be a simple function of $h^{(n)}$. For example, Ising criticality has a replica locking transition for R\'enyi
entropies at $n=1$~\cite{StephanMisguichPasquier2010,Stephan2014, KhannaMurcianoVasseur2026}. We expect the conformal scaling of CMI to hold for the bulk marginal
of any CFT whose lattice spin carries a relevant $2\Delta_\sigma<1$, as supported by the numerics.

\head{Boundary phase transitions}For systems with $\mathbb Z_2$ symmetry at a bulk critical point, the boundary can be
\emph{ordinary}, which is stable against every symmetric boundary perturbation;
\emph{extraordinary}, breaking the symmetry spontaneously at the boundary; or \emph{special}, as a multicritical point between the two, reached by tuning a single
symmetric boundary coupling. In two dimensions each class is a conformal boundary
condition~\cite{Cardy1984,Cardy1989,AffleckLudwig1991,Cardy2004BCFT}, a boundary perturbation of dimension $\Delta$ is relevant for $\Delta<1$,
and an ordered boundary is stable only if the domain wall between its two sectors, a bcc operator of
dimension $\Delta_{\rm dw}$, is irrelevant, $\Delta_{\rm dw}>1$. Boundary operators have larger dimensions, so perturbative replica gluing can be irrelevant at the boundary even when it is relevant in the bulk.

The tricritical Ising model realizes all three symmetric classes, connected by a single boundary
coupling~\cite{Chim1996,Affleck2000}, which in the golden chain is a fugacity $\lambda$ of the
vacancies, $\rho_{\rm bdy}\propto\psi\,e^{\lambda\,\#{\rm vacancies}}$. We study the golden chain as a function of $\lambda$ numerically (see details in \SM). At the special point,
$\lambda=\lambda^*\approx0.68$, the boundary condition is the degenerate condition $(d)$, whose
boundary spin $\sigma_b$, with $\Delta=\tfrac1{10}$, is carried by the lattice spin, so that the
gluing is strongly relevant. For $\lambda<\lambda^*$ the boundary flows to the ordinary condition
$(0)$, whose leading boundary operator $\psi_{(3,1)}$ has $\Delta=\tfrac32$, and the gluing is
irrelevant. For $\lambda>\lambda^*$ it flows to the extraordinary condition $(-)+(+)$, stable since
its domain wall $\psi_{(1,4)}$ has $\Delta_{\rm dw}=\tfrac32$. There the lattice spin carries the
label of the ordered sector, of dimension zero, a single bit shared by all sites.

\begin{table*}[t]
\caption{\justifying\label{tab:surface}Bulk and boundary marginals of the Ising, tricritical Ising (TCI)
and compact boson models. We
give the leading operator $\mathcal O$ carried by the lattice spin, twice its dimension, the contiguous CMI scaling, the scale beyond
which the marginal is asymptotically Markovian, and whether it can be prepared by a sublinear light cone local channel. $^\dagger$The CMI is carried by the domain walls $\psi_{(1,4)}$ (see text).
$^\ddagger$The lattice spin is a conserved density, and perturbative gluing power-counting does not apply (see text).}
\begin{ruledtabular}
\begin{tabular}{llclllc}
marginal & class & $\mathcal O$, $2\Delta_{\mathcal O}$ & gluing & $\varepsilon_k(\ell)$ & Markovian for & $o(N)$ light cone\\
\hline
Ising, bulk & -- & $\sigma$, $\tfrac14$ & relevant & $\kappa\log\eta_k$, $\kappa=b_1/8\approx0.060$ & never & no\\
TCI, bulk & -- & $\sigma$, $\tfrac3{20}$ & relevant & $\kappa\log\eta_k$, $\kappa\approx0.09$ & never & no\\
boson, bulk & -- & --,\,$\geq 1$ & exact$^\ddagger$ & $\tfrac18\log\eta_k$ & never & no\\
\hline
Ising, free boundary & ordinary & $\sigma_b$, $1$ & marg.\ irrelevant & $\log\eta_k/[8\log^2(\ell/\ell_0)]$ & $\ell\gg N/\log^2N$ & yes\\
Ising, fixed boundary & normal & $T$, $4$ & irrelevant & $\propto\ell^{-6}k^{-8}$ & $\ell\gg N^{1/7}$ & yes\\
TCI boundary, $\lambda<\lambda^*$ & ordinary & $\psi_{(3,1)}$, $3$ & irrelevant & $\propto\ell^{-4}k^{-6}$ & $\ell\gg N^{1/5}$ & yes\\
TCI boundary, $\lambda=\lambda^*$ & special & $\sigma_b$, $\tfrac15$ & relevant & $\kappa\log\eta_k$, $\kappa\approx0.06$ & never & no\\
TCI boundary, $\lambda>\lambda^*$ & extraordinary & $\psi_{(1,4)}$, $3$ & first order$^{\dagger}$ & $\propto\ell^{-1}k^{-3}\log\ell$ & $\ell\gg(N\log N)^{1/2}$ & no\\
boson, boundary & Neumann & $\partial_x\varphi$, $2$ & exact$^\ddagger$ & $\tfrac18\log\eta_k$ & never & no\\
\end{tabular}
\end{ruledtabular}
\end{table*}
Figure~\ref{fig:tci_fss} shows the boundary marginal on the three sides. When
every length is a fixed fraction of $N$, a scale-invariant quantity is independent of $N$, while a
CMI that decays with the scale falls as a power of $N$. At the special point the block CMIs and
the MI of two arcs do not depend on $N$, and the CMI of fixed blocks falls as $N^{-2}$, as
Eq.~\eqref{eq:cmi_eta} requires when $\log\eta\propto|B|^{-2}$. The conformal scaling therefore
holds, with $\kappa\approx0.06$ for every $N$ (see \SM), and the
special boundary is asymptotically non-Markovian and cannot be prepared with a sublinear light cone. On
both sides of $\lambda^*$ the block CMIs decay with $N$, so that the ordinary and extraordinary
boundaries are both asymptotically Markovian. They differ in their long-range correlations: the arc
MI decays at the ordinary boundary, but approaches $\log2$ at the extraordinary one, a finite
long-range MI that rules out any preparation with a sublinear light cone.

What sets the decay of the block CMIs on the two sides? At the ordinary boundary the lattice spin
reads $\psi_{(3,1)}$ only up to local noise, so the gluing is perturbative and irrelevant, and can be
treated at second order (End Matter). The block CMIs decay with the scale, $\varepsilon_k(\ell)\propto\ell^{2-4\Delta_{\mathcal O}}
k^{-4\Delta_{\mathcal O}}$, and $\mathcal N\sim u^2N\ell^{-(4\Delta_{\mathcal O}-1)}$, so that the
marginal is asymptotically Markovian for
\begin{equation}\label{eq:threshold}
\ell\gg N^{1/(4\Delta_{\mathcal O}-1)},
\end{equation}
a threshold that is sublinear precisely when the gluing is irrelevant.
For
$\Delta_{\mathcal O}=\tfrac32$, Eq.~\eqref{eq:second_order} gives $\varepsilon_k(\ell)\propto
\ell^{-4}k^{-6}$, a CMI of fixed blocks $\propto|B|^{-6}$ and an arc MI $\propto N^{-4}$
, as found in
Fig.~\ref{fig:tci_fss}.

The extraordinary boundary requires a different approach. At the $\mathbb{Z}_2$ ordered surface of the golden chain every other site is a vacancy, and the two sectors are the two sublattices of vacancies; a domain wall is where the pattern shifts by one site. In the $n-$replica picture, gluing the spins on $A$
only collapses the boundary Cardy state onto its aligned components,
$\prod_{\alpha=1}^{n}\big(\ket{-}+\ket{+}\big)_\alpha = \sum_{s_1,\dots,s_n}\ket{s_1,\dots,s_n}\to\sum_{s}\ket{s,\dots,s}$
, without changing the boundary condition at the ends of $A$ in any of them. The sector thus sets the
MI of distant blocks to $\log2$, but contributes nothing to the CMI. The CMI is instead carried by
the domain walls, which are visible in the configuration and come in pairs.
The CMI is first order in the density of
domain wall pairs, $\propto r^{-2\Delta_{\rm dw}}$, and with $\Delta_{\rm dw}=\tfrac32$ it gives
$\varepsilon_k(\ell)\propto\ell^{-1}k^{-3}\log\ell$ (End Matter), consistent with the numerical
results in Fig.~\ref{fig:tci_fss}. The ordered marginal is asymptotically Markovian for
$\ell\gg(N\log N)^{1/(2\Delta_{\rm dw}-1)}$, a threshold that is sublinear precisely when the ordered
boundary is stable, $\Delta_{\rm dw}>1$.

The Ising model has no extraordinary boundary, since its domain wall has $\Delta_{\rm
dw}=\tfrac12$. Its free boundary is ordinary, with a boundary spin of $\Delta=\tfrac12$, so the
gluing is marginal. At one loop the coupling of $n$ replicas runs as $du/d\log L=-2(2-n)\,u^2$
(\SM), which is marginally irrelevant at $n\to1$, $u\simeq1/[2\log(L/\ell_0)]$, and gives
\begin{equation}\label{eq:ising_log}
\varepsilon_k(\ell)\simeq\frac{\log\eta_k}{8\log^2(\ell/\ell_0)},
\end{equation}
so that the free boundary is Markovian only for $\ell\gg N/\log^2N$, as confirmed numerically (\SM). A boundary symmetry-breaking field drives it to the
fixed boundary, where only the stress tensor remains, and Eq.~\eqref{eq:threshold} gives
$\ell\gg N^{1/7}$. The compact boson has a single stable boundary class, the Neumann condition, since
a staggered boundary field is irrelevant there. Its gluing is again exact, with $\kappa=\tfrac18$, and
its boundary marginal is non-Markovian along the whole critical line (\SM).

\head{Discussion}Critical thermal states are Markovian, but they contain lower-dimensional
marginals whose non-Markovianity is itself critical: a scale-invariant CMI with a universal
coefficient, and transitions driven by boundary couplings.
The Markov length is infinite in all our examples, including the Markovian ones.
Asymptotic Markovianity at a
sublinear scale is what distinguishes these states, in line
with recent observations that the Markov length can diverge in states close to Markovian ones and
is unstable to weak local channels~\cite{ChenGrover2026,NegariZouHsieh2026,NewsomLevin2026}.

It is interesting to compare our result with non-equilibrium transitions occuring in steady states of critical $1+1d$ stochastic dynamics such as directed percolation~\cite{ChenGrover2025DP}, which in the path integral formulation corresponds to a \emph{bulk} critical parametrization in $1+1d$ resulting in a non-equilibrium transition in the $1d$ steady state. Our results show that even a \emph{boundary} field in $2d$ equilibrium states can drive a non-equilibrium transition in the $1d$ boundary.

Several questions remain open. The conformal invariance of the generic critical marginals and an analytic understanding of $\kappa$ for different 2d CFT bulks and boundaries would be useful to rigorously prove beyond the compact boson. In three dimensions the surface phase diagram is richer, with ordinary,
special and extraordinary transitions on surfaces~\cite{Binder1983,Diehl1986,Diehl1997}, an
extraordinary-log class~\cite{metlitski2021boundarycriticalityonmodel,PhysRevLett.128.215701}, as well as universal line defects~\cite{billó2013linedefects3dising,Hu2024,Zhou_2024}, and
it would be natural to ask if these low-dimensional marginals are Markovian.
Partial dephasing, or measurements of finite strength, would make the strength of the gluing
tunable, and could drive Markovianity transitions in the bulk as well. Finally, whether asymptotic
Markovianity is stable under weak local channels, and could serve as a criterion for mixed-state
phases, is an open question.

\begin{acknowledgments}
\head{Acknowledgements}
We acknowledge useful discussions with Tarun Grover.
Research at Perimeter Institute is supported in part by the Government of Canada through Innovation,
Science and Economic Development Canada and by the Province of Ontario through the Ministry of
Colleges and Universities. We also acknowledge the use of AI in assisting with writing, simulations,
and prototyping analytical derivations.
\end{acknowledgments}

\makeatother

\clearpage
\begin{center}\textbf{\large End Matter}\end{center}
\nopagebreak

\emhead{Asymptotic Markovianity}

\begin{figure}[h]
\centering
\resizebox{\columnwidth}{!}{\input{figures/fig_chain_cmi}}
\caption{\justifying (a) Contiguous CMI $\varepsilon_k$. (b) Annular CMI
$\varepsilon_\circ$.}
\label{fig:chain_cmi}
\end{figure}
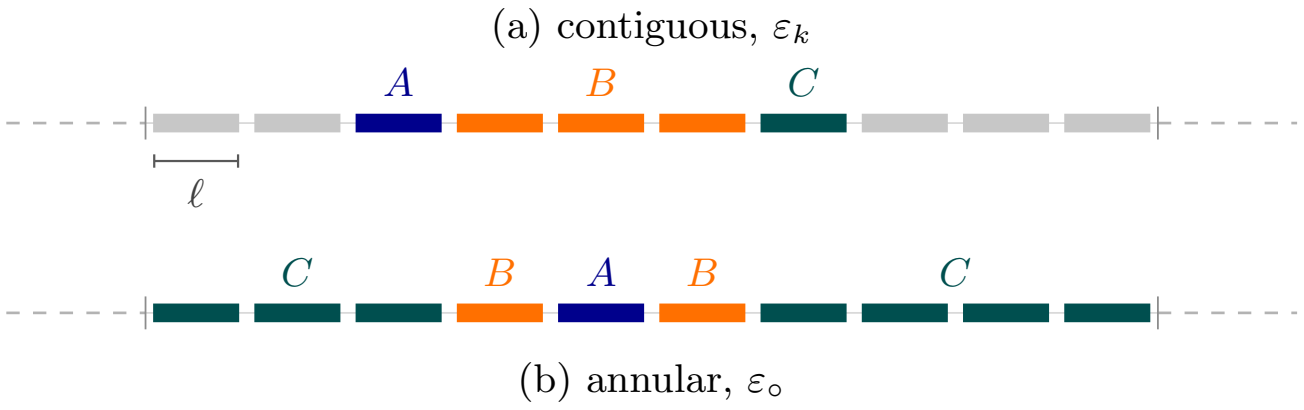

We summarize the results of Appendix~\ref{sec:markov} of the \SM, where they are stated and proved.
The window of $N$ sites is coarse-grained into an open chain of $M=N/\ell$ blocks, and the state is
compared with the block-local Gibbs states $\cG_2(\ell)$, the Markov chains of blocks
(Fig.~\ref{fig:chain_cmi}).

\emph{(i) Decay of contiguous CMI $\iff$ Block-local Gibbs}
\newline
We prove Eq.~\eqref{eq:distance} in Lemma~\ref{thm:open} of \SM, which states that a translation-invariant state is block-local Gibbs at a sublinear scale if and only
if its contiguous CMIs decay fast enough with the scale, i.e., schematically,
\begin{equation}\label{eq:em_statement1}
\frac N\ell\sum_k\varepsilon_k(\ell)\xrightarrow{\;N\to\infty\;}0\quad\text{for some }\ell=o(N).
\end{equation}

\emph{(ii) Decay of annular CMI and correlations $\implies$ fast preparation}
\newline
In Lemma~\ref{cor:twolayer_open} in \SM, we find an information theoretic signature of asymptotically Markovian states which are also preparable from a trivial uncorrelated state. Short-range
correlations and a vanishing annular CMI at a sublinear scale $\ell \sim o(N)$ therefore connect the state to the
uncorrelated product state by a circuit whose light cone is sublinear, as for the Gibbs state of a
one-dimensional local Hamiltonian at any nonzero temperature.

We use these two results to classify the boundary phases of bulk critical thermal states. In particular, using the 2d tricritical Ising model as our main example, we showed that the boundary can be tuned through an out-of-equilibrium, asymptotically non-Markovian transition, by tuning the boundary fields. Viewed as a 1d distribution, the boundary phase transition is a non-trivial mixed state state of matter. This classification is not apparent to the Markov length, which diverges at all points in the boundary phase diagram. We clarify the connection between block-local Gibbsianity and Markov length next.

\emph{Markov length.} The Markov length $\xi$ is defined by the decay of the CMI with the width of
the buffer at a fixed lattice scale, $I(A:C|B)\sim e^{-|B|/\xi}$, and a finite $\xi$ underlies the
definition of mixed-state phases through local reversibility~\cite{SangHsieh2025}. Asymptotic
Markovianity instead asks how the block CMIs at a fixed shape decay with the scale $\ell$. For a
translation-invariant state with interval entropy $S(r)$, the block CMI is a second difference of
$S$, and for $k\gg1$~\cite{ChenGrover2026}
\begin{equation}\label{eq:em_phi}
\varepsilon_k(\ell)\simeq\frac{\phi(k\ell)}{k^2},\qquad\phi(r)=-r^2S''(r).
\end{equation}
At a fixed scale the CMI decays with the buffer as $\phi(k\ell)$, so $\xi$ is finite only if $\phi$
decays exponentially. For asymptotic Markovianity it is enough that $\phi(r)\to0$: since
$\sum_k\varepsilon_k(\ell)\le\frac{\pi^2}6\sup_{r\ge\ell}\phi(r)$, a scale $\ell=o(N)$ growing fast
enough gives Eq.~\eqref{eq:em_statement1}. The two notions are therefore distinct for every power-law or
slower decay of $\phi$. A diverging Markov length thus does
not rule out a block-local Gibbs description at a sublinear scale~\cite{ChenGrover2026}.

\emhead{Cross-ratio form of the CMI}

Let the CMI of contiguous segments $A=[x_1,x_2]$, $B=[x_2,x_3]$, $C=[x_3,x_4]$ be a function
$f(\eta)$ of their cross ratio $\eta=x_{31}x_{42}/(x_{41}x_{32})>1$. For a segment $D=[x_0,x_1]$ to
the left of $A$, the chain rule $I(DA:C|B)=I(A:C|B)+I(D:C|AB)$ relates three CMIs of contiguous
segments, whose cross ratios satisfy
$\eta(x_0,x_2,x_3,x_4)=\eta(x_1,x_2,x_3,x_4)\,\eta(x_0,x_1,x_3,x_4)$. Hence
$f(\eta_1\eta_2)=f(\eta_1)+f(\eta_2)$ for all $\eta_1,\eta_2>1$, since every such pair is realized
[take $x_1=0$, $x_3=1$, $x_4=s>\eta_2$, $x_2=s(\eta_1-1)/(s\eta_1-1)$, and move $x_0$ from $x_1$ to
$-\infty$, which takes $\eta(x_0,x_1,x_3,x_4)$ from $1$ to $s$]. Since $I(D:C|AB)\ge0$, $f$ is
non-decreasing, and the only monotone solution of this Cauchy equation is $f(\eta)=\kappa\log\eta$
with $\kappa\ge0$, which is Eq.~\eqref{eq:cmi_eta}. For a translation-invariant state it is
equivalent to $S_A=s_0+\alpha\ell_A+\kappa\log\ell_A$. The argument fixes the form of the CMI but
not $\kappa$, nor the MI of disjoint intervals, which is a general function of their cross ratio.

\emhead{Perturbative computation of the boundary CMI}

For a classical distribution $\rho_{ABC}$, the CMI is the average of the conditional MI over configurations of the
buffer,
\begin{equation}\label{eq:cmi_conditional}
I(A:C|B)=\sum_{x_B}\rho(x_B)\,I(A:C)\big|_{\rho(\cdot|x_B)}.
\end{equation}
We will show that the ordinary and the extraordinary boundaries have different dominant contributions. In the ordinary case, the conditional MI is small and nearly the same on all
typical buffer configurations, and the CMI is this common value. In the extraordinary case, the conditional MI
is concentrated on special buffer configurations, on which it is much larger than on typical ones,
and the CMI is set by their weight and their conditional MI.

\emph{Ordinary boundary.} At an ordinary boundary the lattice spin carries a boundary operator
$\mathcal O$, with $\langle\mathcal O(x)\mathcal O(y)\rangle=|x-y|^{-2\Delta_{\mathcal O}}$, of
irrelevant dimension, $2\Delta_{\mathcal O}>1$. Consider the replica partition functions $Z_{n,R}$
of the subsystem entropies. Identifying the replicas on a region $R$ adds to the action of $n$
independent copies the attractive potential $\delta\mathcal S=-u_n\int_R\mathcal O^{(n)}$, with
$\mathcal O^{(n)}=\sum_{\alpha<\beta}\mathcal O_\alpha\mathcal O_\beta$ of dimension
$2\Delta_{\mathcal O}$. Its dimensionless strength at a scale $\ell$ is
$u_n\ell^{1-2\Delta_{\mathcal O}}$, which vanishes as $\ell\to\infty$, so that $\log Z_{n,R}$ can be
expanded in powers of $u_n$, with higher orders suppressed at large scales.

The first order in $u_n$ is a single integral over $R$, which contributes to the volume law of $S_R$
and cancels in $I(A:C|B)=S_{AB}+S_{BC}-S_B-S_{ABC}$, as do the terms attached to single endpoints of
$R$. The second order is a sum over pairs of points of $R$,
\begin{equation}\label{eq:em_2nd}
\log Z_{n,R}\supset\frac{u_n^2}{2}\,\frac{n(n-1)}{2}\int_R\!dx\int_R\!dy\,|x-y|^{-4\Delta_{\mathcal O}}.
\end{equation}
At this order, a pair of spatial points $x,y$ contributes $S_R$ only if $R$ contains both of its points,
\begin{align}\label{eq:pert_entropy}
&S_R = \alpha|R| - \nonumber\\&\left(\lim_{n\to 1} \partial_n\frac{u_n^2}{2}\,\frac{n(n-1)}{2}\right)\int_R\!dx\int_R\!dy\,|x-y|^{-4\Delta_{\mathcal O}}+O(u^3).
\end{align}
This reduces the subleading term of  the entropy to only bipartite correlations; in both the MI and CMI, the only surviving term is the bipartite correlation directly between a point in $A$ and one in $C$. With
$u=u_{n\to1}$, we thus have,
\begin{equation}\label{eq:second_order}
I(A:C) \simeq I(A:C|B)\simeq\frac{u^2}{2}\int_A\!dx\int_C\!dy\,|x-y|^{-4\Delta_{\mathcal O}}.
\end{equation}
At this order the CMI does not depend on $B$. Conditioning on $B$
enters only through connected terms with a point in $B$, which start at third order and are smaller
by $u\ell^{1-2\Delta_{\mathcal O}}$. In terms of Eq.~\eqref{eq:cmi_conditional}, the conditional MI is
the same on all typical buffer configurations, and equal to the unconditional MI. The buffer
configurations are power-law correlated, but have no long-range order and no sharp defects. Their
correlations with $A$ and $C$ are weak and, since $2\Delta_{\mathcal O}>1$, concentrated near the
ends of $B$, so that fixing $x_B$ changes the correlations of $A$ and $C$ only at higher orders in
$\ell^{1-2\Delta_{\mathcal O}}$.

For $|A|,|C|\ll|B|$, $I(A:C|B)\simeq\tfrac12u^2|A||C||B|^{-4\Delta_{\mathcal O}}$, and for blocks
\begin{equation}\label{eq:em_eps}
I(A:C|B) = \varepsilon_k(\ell)\simeq\frac{u^2}{2}\,\ell^{2-4\Delta_{\mathcal O}}J_{4\Delta_{\mathcal O}}(k),
\end{equation}
with $J_a(k)=\int_0^1\!\int_0^1ds\,dt\,(k+s+t)^{-a}\sim k^{-a}$. Since $J_a(k)$ is the second
difference of $k^{2-a}/[(a-1)(a-2)]$, the sum over buffers telescopes,
\begin{equation}\label{eq:em_s}
\sum_k\varepsilon_k(\ell)\simeq\frac{u^2}{2}\,\frac{1-2^{2-4\Delta_{\mathcal O}}}{(4\Delta_{\mathcal O}-1)(4\Delta_{\mathcal O}-2)}\,
\ell^{-(4\Delta_{\mathcal O}-2)},
\end{equation}
and $\mathcal N\simeq M\sum_k\varepsilon_k(\ell)\sim u^2N\ell^{-(4\Delta_{\mathcal O}-1)}$, which gives the
threshold Eq.~\eqref{eq:threshold}.

\emph{Annular CMI.} Since the CMI at this order does not depend on $B$, it is additive, like the MI.
Eq.~\eqref{eq:second_order} also holds for any disjoint unions of intervals, with $A$ and $C$ not
adjacent. For a block $X_0$ with neighbors $X_{\pm1}$,
the rest of the window consists of the blocks $X_{\pm(k+1)}$ with $k\ge1$, each separated from $X_0$
by $k$ blocks, so that the annular CMI is
\begin{equation}\label{eq:em_annular}
\begin{split}
\varepsilon_\circ&=I\big(X_0:\{X_{\pm(k+1)}\}_{k\ge1}\,\big|\,X_{-1}X_1\big)\\
&\simeq2\sum_{k\ge1}\varepsilon_k(\ell),
\end{split}
\end{equation}
which vanishes as $\ell^{-(4\Delta_{\mathcal O}-2)}$. The MI of two blocks has the same kernel, so
the MI of two blocks one block apart is $\simeq\varepsilon_1(\ell)$, and all terms of
the bound of Lemma~\ref{cor:twolayer_open} [Eq.~\eqref{eq:twolayer_open}] are of order $M\sum_k\varepsilon_k(\ell)$, and above the threshold the
marginal is prepared by a sublinear depth classical circuit.

\emph{Extraordinary boundary.} We estimate the CMI carried by the domain walls. Let
$g(r)=y^2r^{-2\Delta_{\rm dw}}$ be the density of domain wall pairs at separation $r$, with $y$ the
fugacity of a domain wall at the lattice scale. On typical buffers every wall in $B$ is paired
within $B$, and $A$ and $C$ are nearly independent given $x_B$. The CMI comes from two kinds of rare
buffers.

\emph{Exclusion.} If $x_B$ contains a wall whose partner lies outside $B$, the partner lies in $A$
with probability $q_A$ or in $C$ with probability $q_C$, but never in both, so that the MI of $A$
and $C$ given $x_B$ is that of two exclusive events, $\simeq q_Aq_C$. For a wall near the middle of
$B$, $q_A\simeq q_C\sim1/k$, and $B$ contains such a wall with probability
$\sim y^2k\ell\,(k\ell)^{1-2\Delta_{\rm dw}}$, which gives $\sim y^2\ell^{2-2\Delta_{\rm dw}}k^{-2\Delta_{\rm dw}}$.

\emph{Coincidence.} If $x_B$ has no walls, a lone wall deep in $A$ has its partner either farther
out, with probability $p_A\sim y^2\ell^{1-2\Delta_{\rm dw}}$ per site, or in $C$, with probability
$g(k\ell)$ per pair of sites. Since both blocks see their wall sharply, these configurations
contribute their weight $\sim y^2\ell^{2-2\Delta_{\rm dw}}k^{-2\Delta_{\rm dw}}$ times the logarithm of the
odds $g(k\ell)/p_Ap_C\sim\ell^{2\Delta_{\rm dw}-2}/y^2k^{2\Delta_{\rm dw}}\gg1$. Altogether,
\begin{equation}\label{eq:em_wall}
\varepsilon_k(\ell)\sim y^2\,\ell^{2-2\Delta_{\rm dw}}k^{-2\Delta_{\rm dw}}
\Big[c_1+c_2\log\frac{\ell^{2\Delta_{\rm dw}-2}}{y^2k^{2\Delta_{\rm dw}}}\Big],
\end{equation}
first order in $g$, whereas Eq.~\eqref{eq:em_eps}, quadratic in $g$, gives only
$\ell^{2-4\Delta_{\rm dw}}k^{-4\Delta_{\rm dw}}$. Then $\mathcal N\propto N\ell^{1-2\Delta_{\rm dw}}\log\ell$,
which vanishes for $\ell\gg(N\log N)^{1/(2\Delta_{\rm dw}-1)}$. In Fig.~\ref{fig:tci_fss}(a) the blocks $A$ and $C$ have fixed sizes, so the coincidence term is
suppressed and the exclusion alone gives $N^{-3}$.

\emhead{Models}

The three classical models are studied through the ground states $\psi>0$ of their row-to-row
transfer matrices: the transverse-field Ising chain $H=-\sum_i(Z_iZ_{i+1}+X_i)$, the $c=\tfrac12$
Ising CFT; the golden chain $H=-\sum_iP^{(1)}_i$ of Fibonacci anyons~\cite{Feiguin2007}, the
$c=\tfrac7{10}$ tricritical Ising CFT; and the XXZ chain
$H=-\tfrac12\sum_j(X_jX_{j+1}+Y_jY_{j+1}-\Delta Z_jZ_{j+1})$ of the six-vertex model, a $c=1$ compact
boson with $K=\pi/[2\arccos(-\Delta)]$ for $-1<\Delta\le1$. Details and numerical methods are given
in Appendices~\ref{sec:surface} and~\ref{app:mps} of the \SM.

\clearpage
\onecolumngrid
\begin{center}
\textbf{\large Supplemental Material for ``Non-equilibrium boundary transition from thermal bulk criticality''}
\end{center}
\vspace{4pt}
\addtocontents{toc}{\protect\SMtocon}
\tableofcontents
\twocolumngrid

\setcounter{figure}{0}
\setcounter{table}{0}
\renewcommand{\thefigure}{S\arabic{figure}}
\renewcommand{\thetable}{S\arabic{table}}
\renewcommand{\theHfigure}{S\arabic{figure}}
\renewcommand{\theHtable}{S\arabic{table}}
\appendix
\setcounter{secnumdepth}{3}

This Supplemental Material gives a self-contained account of the results of the Letter.
Appendix~\ref{sec:markov} defines block-local Gibbs states and asymptotic Markovianity and proves the
results quoted in the End Matter, and Appendix~\ref{app:highT} shows that the marginals are
Markovian at high temperature. Appendix~\ref{sec:replica} develops the replica formulation and the
consequences of conformal scaling, and Appendix~\ref{sec:surface} applies them to the boundary of each of the three models.
Appendix~\ref{app:mps} describes the numerical methods.

\section{Markovianity and block-local Gibbs states}
\label{sec:markov}

\subsection{Marginals of a local Gibbs state}

Consider classical spins $x=\{x_j\}_{j\in\Lambda}$ on a lattice $\Lambda$, with a finite number of
states per site. A local Gibbs state is a distribution of the form
\begin{equation}\label{eq:gibbs}
\rho(x)=\frac{e^{-H(x)}}{Z},\qquad H(x)=\sum_{X}h_X(x_X),
\end{equation}
where each term $h_X$ depends only on the spins in a set $X$ of diameter at most $r$, the range of
the interaction. The temperature is absorbed into $H$. Such states have a simple conditional
independence structure. Divide the lattice into three regions, $\Lambda=A\sqcup B\sqcup C$, such that
$B$ shields $A$ from $C$, i.e.\ every path from $A$ to $C$ crosses at least $r$ sites of $B$. Then no term of $H$ touches both $A$ and $C$, and $H$ splits as
$H=H_{AB}(x_A,x_B)+H_{BC}(x_B,x_C)$. The conditional distribution of $C$,
\begin{equation}
\rho(x_C|x_A,x_B)=\frac{e^{-H_{BC}(x_B,x_C)}}{\sum_{x_C'}e^{-H_{BC}(x_B,x_C')}}=\rho(x_C|x_B),
\end{equation}
does not depend on $x_A$. Equivalently, the CMI vanishes,
\begin{equation}\label{eq:cmi_def}
I(A:C|B)=S_{AB}+S_{BC}-S_B-S_{ABC}=0,
\end{equation}
where $S$ denotes the Shannon entropy of the corresponding marginal. Conditioned on the buffer $B$,
the two sides are exactly independent. The Hammersley--Clifford theorem states that the converse
also holds for strictly positive distributions: a distribution with this conditional independence
property for every shielding buffer is a local Gibbs state~\cite{HammersleyClifford1971,Besag1974,Grimmett1973}.
Note that it is insensitive to thermodynamics: the CMI vanishes at every temperature, including at a critical point where correlations decay as power
laws. For quantum Gibbs states of non-commuting Hamiltonians, exact conditional independence is
replaced by a CMI that decays exponentially with the width of $B$, at every nonzero
temperature~\cite{KatoBrandao2019,Kuwahara2020,ChenRouze2025,KatoKuwahara2025,Tang}.

The argument above relies on $A$, $B$ and $C$ exhausting the lattice. Consider instead the marginal
of a $d$-dimensional Gibbs state on a $(d-1)$-dimensional slice $L\subset\Lambda$, either on the
boundary of the system or in the bulk,
\begin{equation}
\rho_L(x_L)=\sum_{x_{\Lambda\setminus L}}\rho(x).
\end{equation}
A tripartition of the slice itself, $L=A\sqcup B\sqcup C$, never shields $A$ from $C$ in $\Lambda$:
the summed spins in $\Lambda\setminus L$ connect the two sides around the buffer
[Fig.~\ref{fig:setup}(a)]. The Hammersley--Clifford theorem therefore says nothing about
$I(A:C|B)$ for the native tripartitions of the slice. Whether the marginal is Markovian depends on
how correlations propagate through the bulk. At high temperature they decay exponentially, and so
does the CMI of the slice, as we show with a cluster expansion in Appendix~\ref{app:highT}. At a critical point they decay only as power laws, and the question
becomes nontrivial.

Consider an infinite boundary, or an infinite line in the bulk, and the marginal
$\rho(x_1,\dots,x_N)$ of the Gibbs state on a window of $N$ contiguous sites of it
[Fig.~\ref{fig:setup}(a)], with every other spin, on the line and off it, summed. We ask
whether this one-dimensional distribution is approximately a local Gibbs state after
coarse-graining. We allow the range of the interaction to grow with $N$, as long as it remains
sublinear in $N$.

\begin{definition}[1d block-local Gibbs states on an open chain]\label{def:gibbs_open}
Consider a family of distributions on windows of $N$ sites, coarse-grained into an open chain of
$M=N/\ell$ consecutive blocks of $\ell$ sites, $X_1,\dots,X_M$. $\cG_r(\ell)$ is the closure of the
set of distributions $e^{-H}$ with
\begin{equation}\label{eq:quasilocal_open}
H=\sum_{i=1}^{M-r+1}h_i,\qquad \sum_xe^{-H(x)}=1,
\end{equation}
where $h_i$ is a real function of the $r$ consecutive blocks $X_i,\dots,X_{i+r-1}$. The family is
\emph{block-local Gibbs} if it lies in $\cG_r(\ell)$ for a fixed $r$ and a sublinear scale
$\ell=o(N)$.
\end{definition}

We emphasize three aspects of this definition: there is no bound on the strength of
the terms, the range $r\ell$ on the original lattice may grow sublinearly with $N$, and any
Hamiltonian of range $R\le\ell$ on the fine lattice lies in $\cG_2(\ell)$. The value of $r\sim O(1)$ is
immaterial, since $\cG_2(\ell)\subset\cG_3(\ell)\subset\cG_2(2\ell)$: grouping the blocks in pairs
turns a term on three consecutive blocks into a term on two consecutive pairs. We write $X_{[a,b]}=X_aX_{a+1}\cdots X_b$.

On an open chain, the easy direction of Hammersley--Clifford is straightforward. The elements of
$\cG_2(\ell)$ are the Markov chains $X_1\to X_2\to\cdots\to X_M$, and more generally every
$q\in\cG_r(\ell)$ satisfies
\begin{equation}\label{eq:hc_open}
I\big(X_{[a,i]}:X_{[j,b]}\,\big|\,X_{[i+1,j-1]}\big)=0\qquad\text{for } j-i-1\ge r-1,
\end{equation}
for any $a\le i<j\le b$, even though the blocks outside $X_{[a,b]}$ are summed. The contiguous
tripartition of the chain therefore shields $A$ from $C$, and the contiguous CMI
[Fig.~\ref{fig:chain_cmi}(a)] must vanish.

\subsection{Block-local Gibbs and asymptotic (non-)Markovianity}

For a generic state on the window, asymptotic Markovianity or non-Markovianity can be defined in terms of the minimum distance to any block-local Gibbs state at scale $\ell = o(N)$.

\begin{definition}[Asymptotic Markovianity]\label{def:markov}
The \emph{non-Markovianity} of a distribution $\rho$ on a window of $N$ sites at scale $\ell$ is its minimum
relative entropy to a block-local Gibbs state,
\begin{equation}\label{eq:nonmarkov}
\mathcal{N}_r(\rho;\ell)=\min_{q\in\cG_r(\ell)}D(\rho\|q),\quad D(\rho\|q)=\sum_x\rho(x)\ln\frac{\rho(x)}{q(x)}.
\end{equation}
A family of distributions $\rho_N$ is \emph{asymptotically Markovian} if $\mathcal{N}_r(\rho_N;\ell)\to0$ as
$N\to\infty$ for some scale $\ell=o(N)$, and \emph{asymptotically non-Markovian} if
$\mathcal{N}_r(\rho_N;\ell)$ stays bounded away from zero for every scale $\ell=o(N)$.
\end{definition}

The relative entropy bounds the trace distance through Pinsker's inequality,
$\frac12\|\rho-q\|_1\le\sqrt{D(\rho\|q)/2}$, so an asymptotically Markovian family is also close in trace
distance to a block-local Gibbs state.

On an open chain, the distance to the block-local Gibbs states is exactly a sum of contiguous CMIs.
Define
\begin{equation}\label{eq:epsk_open}
\varepsilon_k(\ell)=\max_i\,I\big(X_i:X_{i+k+1}\,\big|\,X_{[i+1,i+k]}\big),
\end{equation}
the contiguous CMI of two blocks separated by a buffer of $k$ blocks, with all blocks outside
$X_{[i,i+k+1]}$ summed [Fig.~\ref{fig:chain_cmi}(a)]. For the window of an infinite translationally
invariant line, the maximum is attained at every $i$, and $\varepsilon_k(\ell)$ does not depend on
$N$.

The following lemma is a simple classical version of the result of Kato and
Brand\~ao~\cite{KatoBrandao2019}, that one-dimensional quantum states with small CMI are close to
Gibbs states of local Hamiltonians. For classical distributions the closest block-local Gibbs
state is explicit, and the distance is an exact sum of block CMIs rather than a bound.

\begin{lemma}[Distance to block-local Gibbs states on an open chain]\label{thm:open}
Let $\rho$ be any distribution on an open chain of $M\ge3$ blocks, and let
\begin{equation}\label{eq:zipper_open}
q_*(x)=\rho(x_1,x_2)\prod_{i=2}^{M-1}\rho(x_{i+1}|x_i).
\end{equation}
Then $q_*$ is the closest element of $\cG_2(\ell)$ to $\rho$, and
\begin{align}
\mathcal N_2(\rho;\ell)=D(\rho\|q_*)&=\sum_{i=2}^{M-1}U_i,\label{eq:N_open}\\
U_i=I\big(X_{[1,i-1]}:X_{i+1}|X_i\big)&=\sum_{j=1}^{i-1}I\big(X_j:X_{i+1}|X_{[j+1,i]}\big).\nonumber
\end{align}
If $\rho$ is translationally invariant,
\begin{align}
\mathcal N_2(\rho;\ell)&=\sum_{k=1}^{M-2}(M-1-k)\,\varepsilon_k(\ell)\label{eq:N_open_TI}
\end{align}
\end{lemma}

\begin{proof}
Each factor of $q_*$ depends on at most two consecutive blocks, so $q_*\in\cG_2(\ell)$. Expanding
$\rho$ with the chain rule in the order $X_1,\dots,X_M$, the factor $\rho(x_1,x_2)$ cancels in
$\ln(\rho/q_*)$, and each ratio $\rho(x_{i+1}|x_{[1,i]})/\rho(x_{i+1}|x_i)$ averages to $U_i$. For a
strictly positive $q\in\cG_2(\ell)$, $\ln q_*-\ln q$ is a sum of functions of two consecutive
blocks, and $\rho$ and $q_*$ have the same marginals on consecutive pairs, so
\begin{equation}\label{eq:pythagoras}
D(\rho\|q)-D(\rho\|q_*)=\mathbb E_\rho\ln\frac{q_*}{q}=\mathbb E_{q_*}\ln\frac{q_*}{q}=D(q_*\|q)\ge0.
\end{equation}
The inequality extends to the closure, since $D(\rho\|\cdot)$ is continuous wherever it is finite.
Peeling $X_{[1,i-1]}$ off one block at a time writes $U_i$ as contiguous CMIs. The $j$-th term has a
buffer of $k=i-j$ blocks, and a given $k$ occurs for the $M-1-k$ values $i=k+1,\dots,M-1$.
\end{proof}

In short, a translationally invariant state is asymptotically Markovian if and only if its block
CMIs vanish at large scales fast enough that $M\sum_k\varepsilon_k(\ell)\to0$ for some $M=N/\ell\to\infty$.

For a translationally invariant
state on the infinite line, the total contiguous CMI per block, $\sum_k\varepsilon_k(\ell)$, has
nondecreasing partial sums bounded by the entropy of a block, so it is finite and independent of $N$. The weights in Eq.~\eqref{eq:N_open_TI} lie between $M-1-K$ and $M-2$ for
$k\le K$, and the distance $\mathcal N_2(\rho;\ell)$ can be bounded as,
\begin{equation}\label{eq:N_open_bounds}
(M-1-K)\sum_{k=1}^{K}\varepsilon_k(\ell)\;\le\;\mathcal N_2(\rho;\ell)\;\le\;(M-2)\sum_k\varepsilon_k(\ell)
\end{equation}
for every $1\le K\le M-2$. A family of states is therefore asymptotically Markovian
(Definition~\ref{def:markov}) if $(M-2)\sum_k\varepsilon_k(\ell) \approx (N/\ell)\sum_k\varepsilon_k(\ell)\to0$ at some scale $\ell=o(N)$. If instead
$\varepsilon_1(\ell)$ stays bounded away from zero for every $\ell=o(N)$, then
$\mathcal N_2(\rho;\ell)\ge(M-2)\,\varepsilon_1(\ell)\to\infty$, and the state is non-Markovian.

\subsection{Relation to the Markov length}

The Markov length $\xi$ is defined through the decay of the contiguous CMI with the width $r$ of the buffer at
a fixed lattice cutoff, $I(A:C|B)\sim e^{-r/\xi}$. A finite Markov length underlies the definition
of mixed-state phases through local reversibility~\cite{SangHsieh2025}. However, states with diverging Markov length can still be asymptotically Markovian and preparable from a trivial state using sublinear light cone local circuits, as has been shown recently in~\cite{ChenGrover2026}. Here we adopt an argument from~\cite{ChenGrover2026} to compare the Markov length description with the notion of asymptotic Markovianity defined in this section.

Consider a translationally invariant family and let $S(r)$ be the entropy of an interval of $r$
sites. The contiguous CMI between two blocks of $\ell$ sites, separated by a buffer of $k\ell$
sites, is then a second difference of $S$,
$\varepsilon_k(\ell)=2S\big((k+1)\ell\big)-S(k\ell)-S\big((k+2)\ell\big)$. For $k\gg1$ it becomes a
second derivative, $\varepsilon_k(\ell)\simeq-\ell^2S''(k\ell)$, and takes the
form~\cite{ChenGrover2026}
\begin{equation}\label{eq:epsk_scaling_open}
\varepsilon_k(\ell)\simeq\frac{1}{k^2}\,\phi(k\ell),\qquad\phi(r)=-r^2S''(r).
\end{equation}
We call the contiguous CMI \emph{UV finite} if $\phi$ is bounded in the limit $\ell \to \infty$. Then the total
contiguous CMI is upper bounded as
\begin{equation}
\sum_k\varepsilon_k(\ell)\;\le\;\frac{\pi^2}{6}\,\sup_{r\ge\ell}\phi(r),
\end{equation}
where the bound holds for every $k$, not only for $k\gg1$: treating $S$ as a smooth function,
$\varepsilon_k(\ell)=-\int_0^\ell\!du\int_0^\ell\!dv\,S''(k\ell+u+v)\le k^{-2}\sup_{r\ge k\ell}\phi(r)$,
and $\sum_kk^{-2}=\pi^2/6$.
If $\phi(r)\to0$ as $r\to\infty$, we can choose $\ell=o(N)$
growing fast enough that $(N/\ell)\sum_k\varepsilon_k(\ell)\to0$, and the state is asymptotically Markovian~\footnote{With $\bar\phi(r)=\sup_{r'\ge r}\phi(r')$, take $\ell=N\delta_N$ with
$\delta_N=\max\{\bar\phi(\sqrt N)^{1/2},N^{-1/2}\}\to0$. Then $\ell\ge\sqrt N$, and
$(N/\ell)\,\bar\phi(\ell)\le \bar\phi(\sqrt N)/\delta_N\le \delta_N\to0$.}. Thus, for a UV-finite contiguous CMI, the state is
asymptotically Markovian if $\phi(\ell)\to0$ as $\ell\to\infty$.

This is still consistent with a diverging Markov length. At a fixed scale $\ell$, the CMI decays with the
buffer as $\varepsilon_k(\ell)=\phi(k\ell)/k^2$, so the Markov length is finite only if $\phi(r)$ itself
decays exponentially. Any slower decay of $\phi$ gives $\xi=\infty$, yet $\phi\to0$ suffices for asymptotic
Markovianity.

\subsection{Preparation of asymptotically Markovian states}
\label{sec:preparation}

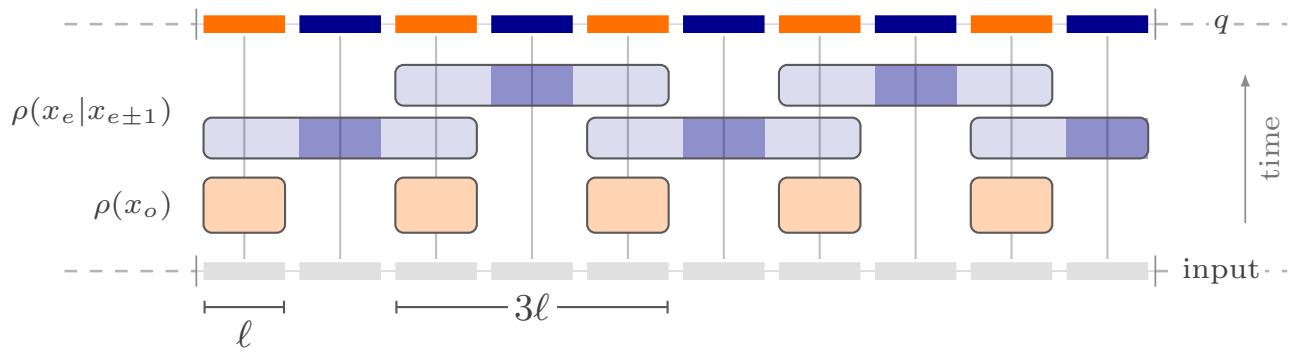
\begin{figure}[t]
\centering
\resizebox{\columnwidth}{!}{\input{figures/fig_twolayer}}
\caption{\justifying Two-layer preparation of Lemma~\ref{cor:twolayer_open} on the open chain of
Fig.~\ref{fig:chain_cmi}, as a brickwork circuit of classical channels, with time running upward.
The first layer samples every odd block (orange) independently from its marginal, with channels acting
on single blocks of $\ell$ sites. The second layer samples, in parallel, every even block (blue) from its
conditional distribution given its two neighbours, with channels of range $3\ell$ that only read the
odd blocks; the last block has a single neighbour. Neighbouring channels of the second layer share an
odd block and are drawn in two staggered rows, but act in parallel. The error is bounded by the MIs of consecutive odd blocks,
contiguous CMIs, and one annular CMI $\varepsilon_\circ$ [Fig.~\ref{fig:chain_cmi}(b)] per even block,
with $X_e$ in the role of $A$ and $X_{e\pm1}$ in the role of $B$.}
\label{fig:twolayer}
\end{figure}

Asymptotic Markovianity at scale $\ell$ also has an operational
meaning. The state~\eqref{eq:zipper_open} can be sampled by a sequential sweep of $M-1$ classical
channels of range $2\ell$, with error $\mathcal N_2(\rho;\ell)$, the smallest possible for an output
in $\cG_2(\ell)$. When, in addition, the MI
between blocks decays, a circuit of depth two and range $3\ell$ suffices [Fig.~\ref{fig:twolayer}].

\begin{lemma}[Two-layer preparation on an open chain]\label{cor:twolayer_open}
Sample every odd block independently from its marginal $\rho(x_o)$, and then, in parallel, every
even block $e<M$ from $\rho(x_e|x_{e-1},x_{e+1})$, and $X_M$ from $\rho(x_M|x_{M-1})$ if $M$ is even.
The output $q\in\cG_3(\ell)$ is produced by two layers of classical channels of range at most
$3\ell$, and
\begin{equation}\label{eq:twolayer_open}
\begin{split}
D(\rho\|q)\le{}&\sum_{j=1}^{\lceil M/2\rceil-1}I\big(X_{2j-1}:X_{2j+1}\big)\\
&+\Big\lfloor\frac M2\Big\rfloor\big[\varepsilon_\circ(\ell)+2\sum_k\varepsilon_k(\ell)\big],
\end{split}
\end{equation}
where the sum runs over the MIs of consecutive odd blocks, separated by a single block, and
\begin{equation}\label{eq:annular_open}
\varepsilon_\circ(\ell)=\max_i\,I\big(X_i:X_{[1,i-2]}X_{[i+2,M]}\,\big|\,X_{i-1}X_{i+1}\big)
\end{equation}
is the annular CMI of the open chain [Fig.~\ref{fig:chain_cmi}(b)], with a single neighbour at the
ends. It is bounded by the contiguous CMIs,
\begin{equation}\label{eq:annular_bound}
\varepsilon_\circ(\ell)\le\sum_{k\ge1}(k+2)\,\varepsilon_k(\ell).
\end{equation}
\end{lemma}
\begin{proof}
The output is
\begin{equation*}
q(x)=\prod_{o\,{\rm odd}}\rho(x_o)\prod_{e\,{\rm even}}\rho(x_e|x_{e-1},x_{e+1}),
\end{equation*}
with only
$x_{M-1}$ in the last factor if $M$ is even, a product of functions of at most three consecutive
blocks. Split $D(\rho\|q)$ with the chain rule, first over the odd blocks and then over the even
blocks in increasing order. The odd part is the total correlation of the odd blocks,
$\mathrm{TC}(X_1,X_3,\dots)=D(\rho_{\rm odd}\|\prod_o\rho_{X_o})$,
and the $e$-th even term is $\mathbb E_\rho\ln[\rho(x_e|x_{\rm odd},x_{{\rm even}<e})/\rho(x_e|x_{e-1},x_{e+1})]$,
a CMI conditioned on the neighbours of $X_e$. This gives the exact identity
\begin{equation}
\begin{split}
D(\rho\|q)&=\mathrm{TC}(X_1,X_3,\dots)\\
&+\sum_{e\,{\rm even}}I\big(X_e:X_{{\rm odd}\setminus\{e\pm1\}}X_{{\rm even}<e}\,\big|\,X_{e-1}X_{e+1}\big),
\end{split}
\end{equation}
and each term of the sum is at most $\varepsilon_\circ(\ell)$. The chain rule over the odd blocks writes
the total correlation as a sum of MIs, each of which splits into the MI with the nearest odd block and
a CMI,
\begin{equation}
\begin{split}
\mathrm{TC}(X_1,X_3,\dots)&=\sum_{j\ge1}I\big(X_{2j+1}:X_1X_3\cdots X_{2j-1}\big)\\
&=\sum_{j\ge1}\Big[I\big(X_{2j-1}:X_{2j+1}\big)\\
&\quad+I\big(X_{2j+1}:X_1\cdots X_{2j-3}\,\big|\,X_{2j-1}\big)\Big],
\end{split}
\end{equation}
where $X_1\cdots X_{2j-3}$ denotes the odd blocks only. Adding variables to either argument cannot
decrease a CMI, so the last term is at most $I(X_{[2j,2j+1]}:X_{[1,2j-2]}\,|\,X_{2j-1})$, a contiguous
CMI. Peeling off one block at a time writes it as contiguous CMIs of single blocks, with buffers of $k$
and $k+1$ blocks, so it is at most $2\sum_k\varepsilon_k(\ell)$. The sum has at most $\lfloor M/2\rfloor$ terms, which gives
Eq.~\eqref{eq:twolayer_open}. For the bound~\eqref{eq:annular_bound}, fix a block $X_e$ with two neighbours, and let $L=X_{[1,e-2]}$,
$R=X_{[e+2,M]}$ and $Z=X_{[e+1,M]}$. By the chain rule,
\begin{equation}
\begin{split}
I\big(X_e:LR\,\big|\,X_{e-1}X_{e+1}\big)&=I\big(X_e:R\,\big|\,X_{e-1}X_{e+1}\big)\\
&+I\big(X_e:L\,\big|\,X_{e-1}Z\big).
\end{split}
\end{equation}
The first term is at most $I(X_{e-1}X_e:R\,|\,X_{e+1})$, a contiguous CMI. Peeling off one block of
$R$ and then one block of $X_{e-1}X_e$ at a time writes it as contiguous CMIs of single blocks, with
buffers of $k$ and $k+1$ blocks for the $k$-th block of $R$, so it is at most
$\sum_k(\varepsilon_k+\varepsilon_{k+1})\le2\sum_k\varepsilon_k(\ell)$. For the second term, the identity
$I(L:X_e|X_{e-1}Z)=I(L:X_e|X_{e-1})+I(L:Z|X_{e-1}X_e)-I(L:Z|X_{e-1})$, which follows from expanding
$I(L:X_eZ|X_{e-1})$ in two orders, gives
\begin{equation}
\begin{split}
I\big(X_e:L\,\big|\,X_{e-1}Z\big)&\le I\big(X_e:L\,\big|\,X_{e-1}\big)\\
&+I\big(L:Z\,\big|\,X_{e-1}X_e\big).
\end{split}
\end{equation}
The first CMI is contiguous and at most $\sum_k\varepsilon_k(\ell)$. The second is the CMI across a cut of two blocks.
Peeling off the blocks of $Z$ and $L$ one at a time writes it as the contiguous CMIs of all pairs
$X_j\in L$, $X_m\in Z$, with buffer $k=m-j-1\ge2$, and a given $k$ occurs for $k-1$ pairs, so it is at
most $\sum_{k\ge2}(k-1)\,\varepsilon_k(\ell)$. Adding the three contributions gives
Eq.~\eqref{eq:annular_bound}. At the ends the annular CMI is itself contiguous and at most $\sum_k\varepsilon_k(\ell)$.
\end{proof}

The annular CMI survives in Lemma~\ref{cor:twolayer_open} because each even block is sampled from
both of its neighbours at once. The weight in
Eq.~\eqref{eq:annular_bound} grows with $k$ because of the CMI across a cut of two blocks, which counts a pair of
blocks at separation $k$ once for each of the $k-1$ positions of the cut between them.

The light cone of every output block has a radius of order $\ell=o(N)$, in contrast to the sweep, whose last
block depends on the first. This is the classical form of the depth-two preparation of quantum
Gibbs states by Kato and Brand\~ao~\cite[Corollary~6]{KatoBrandao2019}; see also~\cite{BrandaoKastoryano2019, SwingleMcGreevy2016}. The first term of Eq.~\eqref{eq:twolayer_open} is small only if the MI between blocks one block
apart decays. A state with long-range order fails this condition even when it is approximately Markovian.
We now show that such long-range correlations are not only an obstacle for this particular scheme,
but rule out every preparation with a sublinear light cone.

\subsubsection{Light-cone bound}
\label{sec:lightcone}

Lemma~\ref{cor:twolayer_open} gives a sufficient condition for a preparation with a light cone of radius
of order $\ell$. Long-range correlations give a converse
obstruction to any preparation with a sublinear light cone~\cite{Bravyi_2006}.

Consider a circuit of local
classical channels acting on a product input, in which every output site depends only on inputs
within a distance $R$, the radius of its light cone. Let $A$ and $C$ be two regions farther apart
than $2R$. Their backward light cones are disjoint, so the output $q$ satisfies
$q_{AC}=q_A\otimes q_C$. Since the relative entropy can only decrease under marginalization,
\begin{align}
&D(\rho\|q)\ge D(\rho_{AC}\|q_A\otimes q_C)\nonumber\\
&=I_\rho(A:C)+D(\rho_A\|q_A)+D(\rho_C\|q_C)\;\ge\;I_\rho(A:C).
\label{eq:lightcone_mi}
\end{align}
A family of states in which two regions at a separation of order $N$ keep a MI of
order one therefore cannot be prepared with a vanishing error by any circuit whose light cone has
radius $R=o(N)$.

The simplest example is long-range order. If the state is a mixture of two ordered sectors, two
distant blocks share the sector, and their mutual information tends to $\log2$ at every separation.
The state can be asymptotically Markovian, but its preparation requires a light cone of order $N$,
which the sequential sweep provides. Critical correlations can give the same obstruction, as we show
in Proposition~\ref{prop:gluing}.

\section{Marginals at high temperature}
\label{app:highT}

Here we show that at sufficiently high temperature the marginals of a classical Gibbs state on a
slice are Markovian, with a CMI that decays exponentially with the width of the buffer. The
non-Markovianity of the main text is therefore a property of criticality, and not a generic
consequence of marginalization.

\subsection{Setup}

Consider spins taking $Q$ values on the sites of a finite lattice $\Lambda$, with Gibbs distribution
\begin{equation}\label{eq:gibbs_measure}
\rho(x)=\frac1Z\,e^{-\beta H(x)},\qquad H=\sum_{X\in\mathcal{I}}h_X,
\end{equation}
where each term $h_X$ depends only on the spins in $X\subseteq\Lambda$, with $|X|\le R$ and
$\|h_X\|_\infty\le J$, and each site belongs to at most $z$ of the sets $X$. Let $A$, $B$, $C$ be
disjoint subsets of $\Lambda$ such that no term touches both $A$ and $C$, and let
$E=\Lambda\setminus(A\cup B\cup C)$ be the region that is summed over. If $E$ is empty, $B$ shields
$A$ from $C$ and $I(A:C|B)=0$ by the Hammersley--Clifford theorem. Otherwise $A$ and $C$ can be
correlated through $E$ even after conditioning on $B$ [Fig.~\ref{fig:setup}(a)]. We quantify
their separation through $E$ by the \emph{bridging length} $\ell_{AC}$, the smallest number $m$ of
terms $X_1,\dots,X_m\in\mathcal{I}$ with $X_1\cap A\neq\emptyset$, $X_m\cap C\neq\emptyset$, and
$X_i\cap X_{i+1}\cap E\neq\emptyset$ for all $i$, with $\ell_{AC}=\infty$ if no such chain exists. We
denote by $\mathcal{I}_A$ ($\mathcal{I}_C$) the terms that touch both $E$ and $A$ ($C$), and by
$\mathcal{I}_E$ the terms that touch $E$ but neither $A$ nor $C$.

For the marginals on a row of a two-dimensional lattice, $A$, $B$ and $C$ are consecutive segments of
the row, on the boundary or in the bulk, and $E$ is the rest of the lattice. For nearest-neighbor
interactions on the square lattice, $R=2$, $z=4$, $|\mathcal{I}_A|\le2|A|+1$, and
$\ell_{AC}=|B|+3$ whenever the part of the row outside $ABC$ has at least $|B|+2$ sites: the shortest
chain leaves $A$ vertically, runs along the neighboring row past $B$, and returns to $C$.

\subsection{Effective interaction}

Fix a configuration $b$ of $B$. Summing over the configuration $e$ of $E$, the conditional
distribution of $(a,c)$ is
\begin{equation}
\rho(a,c|b)\propto e^{-\beta H_A(a,b)}\,e^{-\beta H_C(c,b)}\,\Xi_b(a,c),
\end{equation}
where $H_A$ ($H_C$) collects the terms contained in $A\cup B$ ($C\cup B$) that touch $A$ ($C$), and
\begin{equation}
\Xi_b(a,c)=\sum_e\prod_{X\in\mathcal{I}_A\cup\mathcal{I}_C\cup\mathcal{I}_E}e^{-\beta h_X(a,b,c,e)}.
\end{equation}
Let $\Xi_b(a,\emptyset)$ denote the same sum with the terms of $\mathcal{I}_C$ omitted, and similarly
$\Xi_b(\emptyset,c)$ and $\Xi_b(\emptyset,\emptyset)$. The effective interaction between $A$ and $C$
generated by summing over $E$ is
\begin{equation}\label{eq:delta-phi-def}
\delta\Phi_b(a,c)=\log\frac{\Xi_b(a,c)\,\Xi_b(\emptyset,\emptyset)}{\Xi_b(a,\emptyset)\,\Xi_b(\emptyset,c)},
\end{equation}
so that
\begin{equation}\label{eq:phi-product}
\rho(a,c|b)=\frac{1}{\mathcal{Z}_b}\,\pi_A(a)\,\pi_C(c)\,e^{\delta\Phi_b(a,c)},
\end{equation}
with $\pi_A(a)\propto e^{-\beta H_A(a,b)}\,\Xi_b(a,\emptyset)$ and
$\pi_C(c)\propto e^{-\beta H_C(c,b)}\,\Xi_b(\emptyset,c)$ normalized distributions that depend on $b$.
The effective interaction is absent from the full Gibbs state and is generated by the
marginalization. At high temperature it decays exponentially with the bridging length.

\begin{lemma}[Decay of the effective interaction]\label{thm:cluster-interaction-decay}
Let $t=e^{\beta J}-1$ and $t_0=(2e^2Rz)^{-1}$. For all $\beta$ such that $t<t_0$, and all
configurations $a$, $b$, $c$,
\begin{equation}\label{eq:delta-phi-bound}
|\delta\Phi_b(a,c)|\le\min\{|\mathcal{I}_A|,|\mathcal{I}_C|\}\,e^{-\ell_{AC}/\xi_\beta},
\end{equation}
with $\xi_\beta^{-1}=\log(t_0/t)$.
\end{lemma}

\begin{proof}[Proof (sketch)]
We use the high-temperature cluster expansion~\cite{KoteckyPreiss1986,FriedliVelenik2017}. Write
$e^{-\beta h_X}=1+f_X$ with $|f_X|\le t$, and expand the product in $\Xi_b(a,c)$. Call two terms
adjacent if they share a site of $E$. Since $a$, $b$ and $c$ are fixed, the sum over $e$ factorizes
over sets of terms that are not connected by adjacency, which gives a polymer representation,
\begin{equation}
\frac{\Xi_b(a,c)}{Q^{|E|}}=\sum_{\{\gamma_1,\dots,\gamma_k\}}\prod_{i=1}^kw(\gamma_i),\qquad
w(\gamma)=\Big\langle\prod_{X\in\gamma}f_X\Big\rangle_\infty .
\end{equation}
Here the polymers $\gamma$ are sets of terms connected by adjacency, the sum runs over families of
polymers that pairwise share no site of $E$, and $\langle\cdot\rangle_\infty$ is the uniform average
over $e$. The weights obey $|w(\gamma)|\le t^{|\gamma|}$. Each term is adjacent to fewer than $Rz$
others, so the number of polymers of $m$ terms containing a given term is at most $(eRz)^{m-1}$, and
for $t<t_0$ the Koteck\'y--Preiss criterion holds with $a(\gamma)=|\gamma|$ and
$d(\gamma)=|\gamma|/\xi_\beta$. Then $\log\Xi_b(a,c)=|E|\log Q+\sum_\Gamma w_c(\Gamma)$ converges
absolutely, where the sum runs over clusters $\Gamma$, connected multisets of polymers, with the
usual truncated weights $w_c$, and for any term $X$
\begin{equation}\label{eq:KP-tail}
\sum_{\Gamma\ni X}|w_c(\Gamma)|\,e^{|\Gamma|/\xi_\beta}\le1,
\end{equation}
where $|\Gamma|$ is the total number of terms in $\Gamma$. The expansions of $\Xi_b(a,\emptyset)$,
$\Xi_b(\emptyset,c)$ and $\Xi_b(\emptyset,\emptyset)$ follow by restricting the sum to clusters
without terms of $\mathcal{I}_C$, of $\mathcal{I}_A$, or of both, with the same weights. In the
combination~\eqref{eq:delta-phi-def} all clusters cancel except those that contain both a term of
$\mathcal{I}_A$ and a term of $\mathcal{I}_C$,
\begin{equation}
\delta\Phi_b(a,c)=\sum_{\substack{\Gamma\cap\mathcal{I}_A\neq\emptyset\\\Gamma\cap\mathcal{I}_C\neq\emptyset}}w_c(\Gamma).
\end{equation}
The terms of such a cluster are connected by adjacency and therefore contain a chain from $A$ to $C$
through $E$, so that $|\Gamma|\ge\ell_{AC}$. Summing Eq.~\eqref{eq:KP-tail} over
$X\in\mathcal{I}_A$, or over $X\in\mathcal{I}_C$, gives Eq.~\eqref{eq:delta-phi-bound}.
\end{proof}

\subsection{Decay of the CMI}

\begin{lemma}\label{lem:cmi-from-phi}
Let $p(a,c)=\mathcal{Z}^{-1}\pi_A(a)\,\pi_C(c)\,e^{\delta\Phi(a,c)}$, with $\pi_A$, $\pi_C$
normalized and $|\delta\Phi(a,c)|\le\epsilon\le\tfrac12$. Then $I(A:C)_p\le16\,\epsilon^2$.
\end{lemma}

\begin{proof}
Let $r=\pi_A\otimes\pi_C$. The MI is the minimum of the relative entropy to product distributions,
so $I(A:C)_p\le D(p\|r)\le\chi^2(p\|r)=\langle(W-1)^2\rangle_r$, with
$W=p/r=e^{\delta\Phi}/\langle e^{\delta\Phi}\rangle_r$. Since $e^{-\epsilon}\le e^{\delta\Phi}\le
e^{\epsilon}$, we have $e^{-2\epsilon}\le W\le e^{2\epsilon}$, and hence $|W-1|\le e^{2\epsilon}-1\le
4\epsilon$ for $\epsilon\le\tfrac12$.
\end{proof}

\begin{lemma}[Decay of the marginal CMI]\label{thm:cmi-decay}
Under the assumptions of Lemma~\ref{thm:cluster-interaction-decay}, let
$\epsilon=\min\{|\mathcal{I}_A|,|\mathcal{I}_C|\}\,e^{-\ell_{AC}/\xi_\beta}$. If
$\epsilon\le\tfrac12$,
\begin{equation}\label{eq:cmi-decay}
I(A:C|B)\le16\,\min\{|\mathcal{I}_A|,|\mathcal{I}_C|\}^2\,e^{-2\ell_{AC}/\xi_\beta}.
\end{equation}
\end{lemma}

\begin{proof}
For each $b$ the conditional distribution has the form~\eqref{eq:phi-product} with
$|\delta\Phi_b|\le\epsilon$ by Lemma~\ref{thm:cluster-interaction-decay}, so that
$I(A:C|B=b)\le16\,\epsilon^2$ by Lemma~\ref{lem:cmi-from-phi}. The bound is uniform in $b$, and
$I(A:C|B)=\sum_b\rho(b)\,I(A:C|B=b)$.
\end{proof}

For the row marginals of a nearest-neighbor model on the square lattice, Eq.~\eqref{eq:cmi-decay}
reads
\begin{equation}
I(A:C|B)\le16\,\big(2\min\{|A|,|C|\}+1\big)^2\,e^{-2(|B|+3)/\xi_\beta},
\end{equation}
so both the bulk and the boundary marginals have a finite Markov length, at most $\xi_\beta/2$.

On the window of an infinite lattice, the chain cannot run around behind $C$, so
$\varepsilon_k(\ell)\le16(2\ell+1)^2e^{-2(k\ell+3)/\xi_\beta}$ for every $k$. By
Eq.~\eqref{eq:N_open_bounds}, $\mathcal N_2(\rho;\ell)\le(M-2)\sum_k\varepsilon_k(\ell)\lesssim N\ell\,e^{-2\ell/\xi_\beta}$,
which vanishes for $\ell\gtrsim\xi_\beta\log N$.

\noindent The high-temperature marginals are therefore
asymptotically Markovian at a logarithmic scale. The threshold $t_0$ is set by the convergence of
the cluster expansion and is not optimal. We expect exponential decay throughout the
high-temperature phase, with a Markov length set by the correlation length, giving way to the power
laws of Appendices~\ref{sec:replica} and~\ref{sec:surface} only at the critical point.

\section{Replica formulation of marginal entropies}
\label{sec:replica}

\subsection{Boundary and bulk marginals of 2d Gibbs states}

Consider a two-dimensional classical lattice model at inverse temperature $\beta$, defined on a
patch of $L\times L_\tau$ sites, $L$ columns and $L_\tau$ rows, with free boundary conditions. We study the marginal
of its Gibbs distribution on a window of $N$ contiguous sites of a row, centred between the left and
right edges of the patch, either on the \emph{boundary}, the bottom row, or in the \emph{bulk}, the
middle row [Figs.~\ref{fig:setup}(a) and~\ref{fig:transfer_replica}(a) of the main text]. We take $L,L_\tau\to\infty$ before $N\to\infty$, so that
the window is far from every edge of the patch and its marginal is the translation-invariant
marginal of Appendix~\ref{sec:markov}, on a line of the boundary of a half-plane or of the bulk of a
plane. Both marginals can be written in terms of the row-to-row transfer matrix $\T$, which acts on
the configurations $\bsig$ of a row of $L$ sites.
We take $\T$ symmetric, so that its left and right leading eigenvectors coincide. Since $\T$ has
non-negative entries, the Perron--Frobenius theorem implies that its leading eigenvector
$\ket{\psi}=\sum_{\bsig}\psi(\bsig)\ket{\bsig}$ is non-degenerate and strictly positive on the
configurations that $\T$ connects.
In the limit $L_\tau\to\infty$ it controls both marginals. By the
quantum-classical mapping, $\T$ is generated by a one-dimensional quantum Hamiltonian on an open
chain of $L$ sites, and $\ket{\psi}$ is its ground state.

Summing over the spins of the far edge of the patch, with
free boundary conditions, is represented by an overlap with the uniform state
$\ket{f}=\bigotimes_{i=1}^L\sum_{\sigma}\ket{\sigma}_i$.
The distribution of the middle row receives one factor of $\psi$ from each half of the
patch,
\begin{align}
\rho_{\rm bulk}(\bsig)&=\frac{\bra{\bsig}\T^{L_\tau/2}\ket{f}\bra{f}\T^{L_\tau/2}\ket{\bsig}}
{\sum_{\bsig}\bra{\bsig}\T^{L_\tau/2}\ket{f}\bra{f}\T^{L_\tau/2}\ket{\bsig}}\nonumber\\
&\xrightarrow{L_\tau\to\infty}\;\frac{\psi(\bsig)^2}{\sum_{\bsig}\psi(\bsig)^2},
\label{eq:p_bulk}
\end{align}
the Born-rule distribution of the ground state measured in the $\bsig$ basis. The marginal on the
boundary receives only one such factor,
\begin{equation}\label{eq:p_surf}
\rho_{\rm bdy}(\bsig)=\frac{\bra{\bsig}\T^{L_\tau}\ket{f}}{\sum_{\bsig}\bra{\bsig}\T^{L_\tau}\ket{f}}
\;\xrightarrow{L_\tau\to\infty}\;\frac{\psi(\bsig)}{\braket{f}{\psi}},
\end{equation}
the amplitude distribution of the same ground state. The two are therefore related pointwise,
$\rho_{\rm bdy}(\bsig)\propto\sqrt{\rho_{\rm bulk}(\bsig)}$. More generally, one can add boundary
fields or fugacities that act only on the boundary row, $\rho_{\rm bdy}(\bsig)\propto\psi(\bsig)\,
e^{\lambda\sum_iw(\sigma_i)}$, which leave the bulk marginal unchanged. They can drive boundary phase
transitions, which we study in Appendix~\ref{sec:surface}. At a thermal critical point, $\ket{\psi}$ is
the ground state of a one-dimensional quantum critical Hamiltonian, and we study the subsystem
entropies and the CMI of $\rho_{\rm bulk}$ and $\rho_{\rm bdy}$ through $\ket{\psi}$, all of
them supported on the window.

\subsection{Subsystem entropies as replicated CFT observables}

The Shannon entropy of a contiguous subsystem $A$, with complement $A^c$, of a marginal $\rho$ is given
by the replica trick,
\begin{equation}\label{eq:Sn_def}
S_A=-\partial_n\log Z_{n,A}\big|_{n\to1},\qquad Z_{n,A}=\sum_{\bsig_A}\Big(\sum_{\bsig_{A^c}}\rho(\bsig)\Big)^n.
\end{equation}
For the bulk marginal, $Z_{n,A}$ is an expectation value in $n$ replicas of the normalized ground
state,
\begin{align}
Z_{n,A}^{\rm bulk}&=\Tr\!\Big[\big(\ket{\psi}\bra{\psi}\big)^{\otimes n}\,\Pi_A^{(n)}\Big],\label{eq:Zn_bulk_slit}\\
\Pi_A^{(n)}&=\bigotimes_{i\in A}\sum_{\sigma_i}\big(\ket{\sigma_i}\bra{\sigma_i}\big)^{\otimes n},\nonumber
\end{align}
where $\Pi_A^{(n)}$ projects, on each site of $A$, onto configurations in which all $n$ replicas
carry the same spin. Read as a Euclidean path integral, Eq.~\eqref{eq:Zn_bulk_slit} is the partition
function of $n$ decoupled copies of the two-dimensional critical theory, coupled by a defect line
along $A$ at $\tau=0$. Following St\'ephan~\cite{Stephan2011,Stephan2014}, we fold the replicas, so
that the defect becomes a boundary condition. Each copy of $\ket{\psi}\bra{\psi}$ is cut into a ket
and a bra half-plane, which gives $2n$
half-planes glued along their $\tau=0$ edges, and
Eq.~\eqref{eq:Zn_bulk_slit} becomes a boundary observable of a $2n$-copy CFT,
\begin{equation}\label{eq:Zn_bulk_folded}
Z_{n,A}^{\rm bulk}=\frac{\big\langle\mathcal{B}_A^{(2n)}\otimes\mathcal{J}_{A^c}^{(2n)}\big|\,(\psi\otimes\psi^*)^{\otimes n}\big\rangle}
{\big\langle\mathcal{J}_{AA^c}^{(2n)}\big|\,(\psi\otimes\psi^*)^{\otimes n}\big\rangle},
\end{equation}
with the boundary states
\begin{align}
\big|\mathcal{B}_A^{(m)}\big\rangle&=\bigotimes_{i\in A}\sum_{\sigma_i}\ket{\sigma_i}^{\otimes m},\nonumber\\
\big|\mathcal{J}_{A}^{(2n)}\big\rangle&=\bigotimes_{i\in A}\Big(\sum_{\sigma_i}\ket{\sigma_i}\otimes\ket{\sigma_i}\Big)^{\otimes n}.
\end{align}
On $A$ all $2n$ sheets are glued to a common value. On $A^c$ the trace glues the ket and the bra of
each replica, and $\mathcal{J}$ is a product of $n$ maximally entangled pairs.

\begin{figure}[t]
\centering
\resizebox{\columnwidth}{!}{\input{figures/fig_replica_sheets}}
\caption{\justifying Replica geometry of $Z_{n,A}$. (a) Bulk marginal: $n$ sheets glued (pinched) along $A$ on
the row $\tau=0$, Eq.~\eqref{eq:Zn_bulk_slit}. Folding at $\tau=0$ gives a book of $2n$ pages,
glued to a common spine on $A$ ($\mathcal{B}$) and joined in ket--bra pairs on $A^c$
($\mathcal{J}$), Eq.~\eqref{eq:Zn_bulk_folded}. (b) Boundary marginal: $n$ half-sheets glued along
$A$, equivalently a book of $n$ pages with a common spine on $A$ ($\mathcal{B}$) and free edges on
$A^c$ ($\mathcal{I}$), Eq.~\eqref{eq:Zn_surf}.}
\label{fig:replica_sheets}
\end{figure}
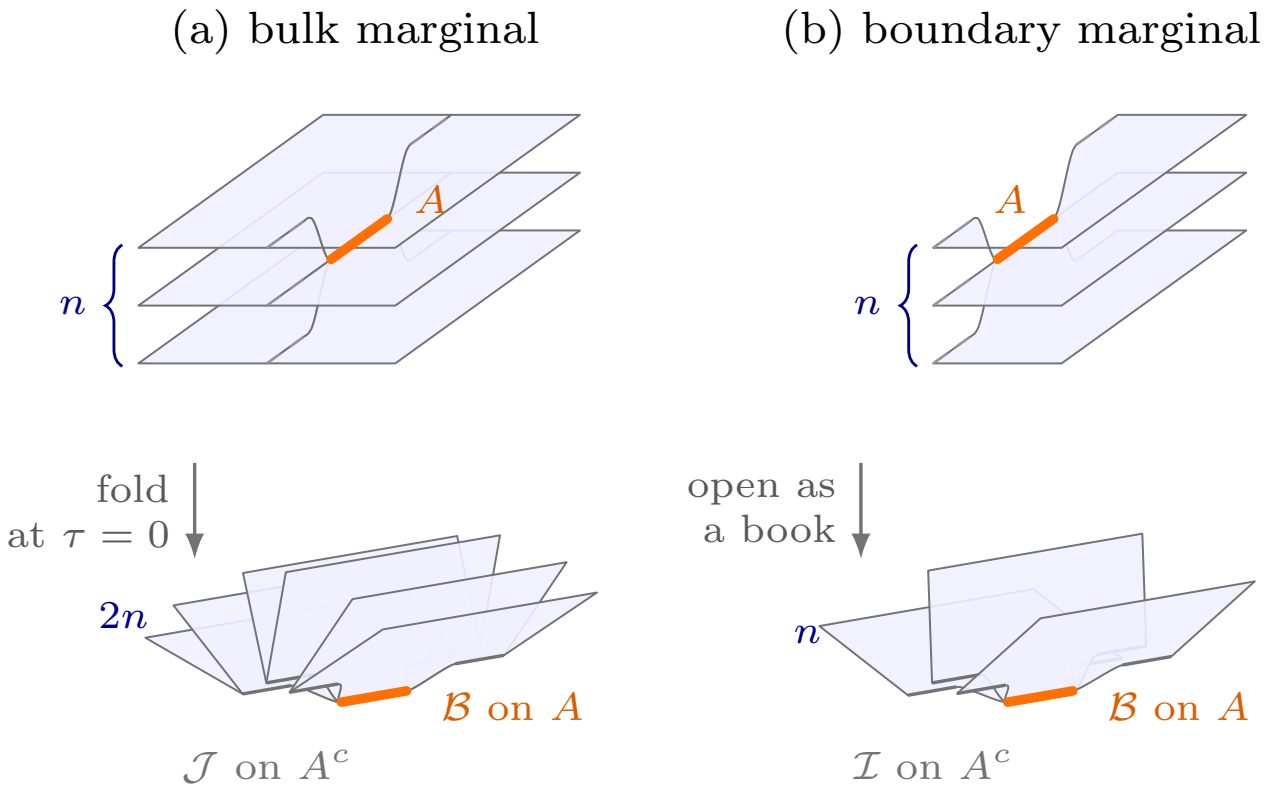

The boundary marginal has the same geometry, with a single copy of $\ket{\psi}$ per sheet,
\begin{align}
Z_{n,A}^{\rm bdy}&=\frac{\big\langle\mathcal{B}_A^{(n)}\otimes\mathcal{I}_{A^c}^{(n)}\big|\,\psi^{\otimes n}\big\rangle}
{\big\langle\mathcal{I}_{AA^c}^{(n)}\big|\,\psi^{\otimes n}\big\rangle},\label{eq:Zn_surf}\\
\big|\mathcal{I}_{A}^{(n)}\big\rangle&=\bigotimes_{i\in A}\Big(\sum_{\sigma_i}\ket{\sigma_i}\Big)^{\otimes n}.\nonumber
\end{align}
Here each of the $n$ sheets is a half-plane that ends on the boundary row. On $A$ the
$n$ sheets are glued, and on $A^c$ each sheet is summed independently. The two replica geometries
are shown in Fig.~\ref{fig:replica_sheets}.

\subsection{Conformal scaling and non-Markovianity}

Both Eqs.~\eqref{eq:Zn_bulk_folded} and~\eqref{eq:Zn_surf} are overlaps of the replicated ground
state with a boundary state. On $A^c$ the sheets are decoupled ($\mathcal{J}$ or $\mathcal{I}$),
while on $A=[0,\ell_A]$ they are glued ($\mathcal{B}$). We first give a sufficient condition for the cross-ratio form of the CMI. Suppose that, in the limit $n \to 1$, the glued boundary
condition flows to a conformal boundary condition of the replicated CFT, distinct from the decoupled
one, and that the lowest dimension $h^{(n)}$ of the boundary-condition-changing (bcc) operator at
the two ends of $A$, vanishes at $n = 1$, where $Z_{1,A} = 1$, and is differentiable there. Then, near $n = 1$,
\begin{align}\label{eq:Zn_bcc}
Z_{n,A}^{\rm bulk}&=\mathcal{A}_n\,\alpha_n^{\ell_A}\,\ell_A^{-2h_{\mathcal{B}\mathcal{J}}^{(n)}},\qquad
Z_{n,A}^{\rm bdy}=\mathcal{A}_n'\,{\alpha_n'}^{\ell_A}\,\ell_A^{-2h_{\mathcal{B}\mathcal{I}}^{(n)}}
\end{align}
where $h_{\mathcal{B}\mathcal{J}}^{(n)}$ and $h_{\mathcal{B}\mathcal{I}}^{(n)}$ are the bcc
dimensions in the $2n$- and $n$-copy theories. By Eq.~\eqref{eq:Sn_def}, the subsystem entropy is
\begin{align}\label{eq:SA_log}
S_A&=s_0+\alpha\,\ell_A+\kappa\log\ell_A,\nonumber\\
\kappa_{\rm bulk}&=2\,\partial_nh_{\mathcal{B}\mathcal{J}}^{(n)}\big|_{n\to1},\qquad
\kappa_{\rm bdy}=2\,\partial_nh_{\mathcal{B}\mathcal{I}}^{(n)}\big|_{n\to1}.
\end{align}

The differentiability of $h^{(n)}$ at $n=1$ is a genuine assumption. It holds for the exact gluing
of the compact boson, where $h^{(n)}=(n-1)/16$ (Appendix~\ref{app:boson_gluing}). It fails for the relevant gluing of the Ising bulk: the replicas
lock for every $n>1$, $h^{(n)}\to c/16$ as $n\to1^+$, and the R\'enyi entropies of the line have a
transition at $n=1$~\cite{StephanMisguichPasquier2010,Stephan2014,KhannaMurcianoVasseur2026}.
Eq.~\eqref{eq:SA_log} with these exponents would give $\kappa=c/8$~\cite{AlcarazRajabpour2013},
whereas $\kappa=b_1/8$~\cite{Stephan2014}. Below we therefore use only the cross-ratio
form~\eqref{eq:cmi_cross_ratio}, which follows from the conformal invariance of the CMI alone (End
Matter), and which we check numerically in each model.

For three contiguous regions $A=[x_1,x_2]$, $B=[x_2,x_3]$ and $C=[x_3,x_4]$, the non-universal terms
$s_0$ and $\alpha\ell_A$ cancel in the CMI, which is UV finite and a function of the cross ratio
alone,
\begin{align}
I(A:C|B)&=\kappa\log\eta,\qquad\eta=\frac{\cX_{13}\cX_{24}}{\cX_{14}\cX_{23}},\label{eq:cmi_cross_ratio}\\
\cX_{ij}&=\;|x_j-x_i|.\nonumber
\end{align}
For two blocks of $\ell$ sites separated by a buffer of $k\ell$ sites,
$\eta=(k+1)^2/[k(k+2)]$, so $\varepsilon_k(\ell)=\kappa\log\eta\simeq \kappa/k^2$ for $k\gg1$. In the language
of Appendix~\ref{sec:markov}, $\phi(r)=\kappa$ is a constant and does not vanish as $\ell\to\infty$.

On the window of an infinite system, Lemma~\ref{thm:open} gives the distance exactly. The
sum $\sum_k\varepsilon_k(\ell)$ telescopes, since the product of the cross ratios
$(k+1)^2/[k(k+2)]$ over all $k$ is $2$, so it equals $\kappa\log2$. Eq.~\eqref{eq:N_open_TI} gives
\begin{equation}\label{eq:N_conformal}
\mathcal N_2(\rho;\ell)=\kappa\big[(M-1)\log2-\log M\big],
\end{equation}
which grows linearly in $M=N/\ell$ for every $\ell=o(N)$. Whenever the gluing is conformal with
$\kappa>0$, the marginal is therefore non-Markovian, with no assumption on the mutual information.

We denote by $\Delta_{\mathcal O}$ the dimension of the most relevant operator $\mathcal O$ carried by
the lattice spins, which is positive at a critical point with a unique ground state. The MI of two
distant sites or blocks then decays as $I\propto\eta'^{\,2\Delta_{\mathcal O}}$, where
$\eta'=\cX_{12}\cX_{34}/\cX_{13}\cX_{24}=1-1/\eta$ is the cross ratio of the two regions, that is, as
$d^{-4\Delta_{\mathcal O}}$ in their distance $d$. We call $2\Delta_{\mathcal O}$ the MI exponent.

The replica route to Eq.~\eqref{eq:cmi_cross_ratio} depends on how the gluing of the replicas flows
under the renormalization group. On the lattice the gluing is a hard constraint, and whether it acts
as a weak perturbation of the decoupled fixed point depends on how the lattice spin reads the
scaling fields. Generically it reads them only up to local noise, and once coarse-grained over a few sites the gluing becomes a coupling
of finite strength between the replicas. If instead the lattice spin is a conserved density, the
steps of a height function as in the six-vertex model [Eq.~\eqref{eq:Z_dictionary}], identifying the spins on $A$ identifies the
relative fields of the replicas exactly. This \emph{exact gluing} imposes a conformal boundary
condition from the outset (Appendix~\ref{app:boson_gluing}), and the power counting below does not
apply to it. For perturbative gluing, the leading coupling between two replicas $\alpha\neq\beta$ is $u\int_Adx\,\mathcal{O}_\alpha\mathcal{O}_\beta$, with
$\mathcal{O}$ the operator introduced above, taken on the defect line (bulk marginal) or on the decoupled
boundary (boundary marginal). The coupling has dimension $2\Delta_{\mathcal{O}}$, which is also the MI exponent. Since the marginal is one-dimensional, the coupling is
relevant, marginal or irrelevant for $2\Delta_{\mathcal{O}}<1$, $=1$ or $>1$. Exact gluing and relevant perturbative gluing leads to Eq.~\eqref{eq:cmi_cross_ratio}, while an irrelevant perturbative gluing leads to block CMI asymptotically decaying with scale $\ell$ (see End Matter). We summarize the consequences
for the marginals.

\begin{proposition}[Conformal CMI scaling implies non-Markovianity]\label{prop:gluing}
Let $\rho_N$ be the bulk or boundary marginal, on a window of $N$
contiguous sites of an infinite line, of a two-dimensional critical
Gibbs state, and suppose that the gluing of the replicas flows to a conformal boundary condition,
exactly or through a relevant flow, such that the subsystem entropies are given by a conformal scaling, with $\kappa >0$. Then:
\begin{itemize}
\item[(i)] The block CMI $\varepsilon_k(\ell)=\kappa\log[(k+1)^2/k(k+2)]$ is independent of $\ell$, with $\kappa>0$ and $\rho_N$ is
asymptotically non-Markovian: its distance to the block-local Gibbs states at every scale
$\ell=o(N)$ diverges, as $\mathcal N_2(\rho_N;\ell)=\kappa[(M-1)\log2-\log M]$.
\item[(ii)] The mutual information of two disjoint intervals $A$ and $C$ is a function $G(\eta')$ of their
cross ratio $\eta'=\cX_{12}\cX_{34}/\cX_{13}\cX_{24}$ alone. If $G(\tfrac19)>0$, every circuit of local classical
channels whose light cone has radius $o(N)$ prepares $\rho_N$ with a relative-entropy error bounded
below by a constant.
\end{itemize}
\end{proposition}

Part~(i) follows from Lemma~\ref{thm:open} and
Eq.~\eqref{eq:N_conformal}, as shown above. For part~(ii), the entropy of two
disjoint intervals $A=[x_1,x_2]$ and $C=[x_3,x_4]$ follows from the replica partition function with gluing
on both intervals. The glued boundary condition now changes at four points, and
Eq.~\eqref{eq:Zn_bcc} generalizes to
\begin{equation}
Z_{n,A\cup C}=\mathcal{A}_n^2\,\alpha_n^{\ell_A+\ell_C}\,
\big(\ell_A\ell_C\big)^{-2h^{(n)}}\,F_n(\eta'),
\end{equation}
where $F_n$ is fixed by the four-point function of the bcc operators and $F_1=1$. The extensive and
single-interval terms cancel in $I(A:C)=S_A+S_C-S_{A\cup C}$, and by Eq.~\eqref{eq:Sn_def}
\begin{equation}
I(A:C)=G(\eta'),\qquad G(\eta')=\partial_n\log F_n(\eta')\big|_{n\to1},
\end{equation}
which depends on the intervals only through their cross ratio.
Take for $A$ and $C$ the first and the last quarter of the window, so that $\eta'=\tfrac19$ for
every $N$. In the output $q$ of a circuit whose light cone has radius $R<N/4$, the two quarters, a
distance $N/2$ apart, are independent, and Eq.~\eqref{eq:lightcone_mi} gives $D(\rho\|q)\ge
G(\tfrac19)$, a constant independent of $N$.

\begin{figure}[t]
\centering
\includegraphics[width=0.9\columnwidth]{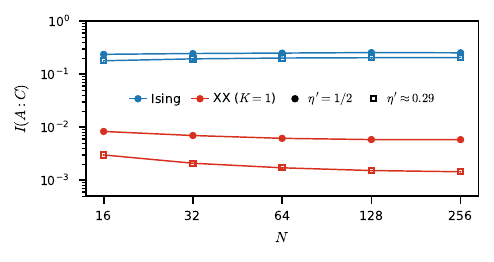}
\caption{\justifying Mutual information of two arcs, $A=[0,L)$ and $C=[2L,3L)$, of the bulk
marginals of the critical Ising chain and of the XX chain ($K=1$), against $N$, from free-fermion
sampling (Appendix~\ref{app:mps}). The arcs are taken at a fixed cross ratio, $\eta'=1/2$ for
opposite quarter arcs ($L=N/4$) and $\eta'=\sin^2(\pi/8)/\sin^2(\pi/4)\approx0.29$ ($L=N/8$). The
mutual information approaches an $N$-independent value $G(\eta')>0$, as in
Proposition~\ref{prop:gluing}(ii). By Eq.~\eqref{eq:lightcone_mi}, it bounds from below the
relative-entropy error of every circuit whose light cone is shorter than half the separation of the
arcs, so neither marginal can be prepared with a light cone of radius $o(N)$.}
\label{fig:bulk_arc_mi}
\end{figure}

The condition for Proposition~\ref{prop:gluing} covers perturbative relevant gluing i.e. $2\Delta_{\mathcal O}<1$, as well as exact
gluing, for which it may be that $2\Delta_{\mathcal O}\ge1$.
For Part (ii), relevant gluing is sufficient to show that $G>0$. It follows from the
correlations of the lattice spins. Let $x_i$ be the lattice spin at site $i$ and $p$ the momentum
at which $\mathcal O$ appears in it, and define
\begin{equation}
m_A=\sum_{i\in A}\cos(pi)\,\big(x_i-\langle x_i\rangle\big),
\end{equation}
and similarly $m_C$. The connected correlator of the weighted spins decays as
$|i-j|^{-2\Delta_{\mathcal O}}$, so for intervals of length proportional to $N$ both
$\mathrm{Var}\,m_A$ and $\mathrm{Cov}(m_A,m_C)$ scale as $N^{2-2\Delta_{\mathcal O}}$. The double sum
over $A\times A$ converges at short distances because $2\Delta_{\mathcal O}<1$, and it dominates the
local contribution, of order $N$. The normalized sums $\bar m_A=m_A/\sqrt{\mathrm{Var}\,m_A}$ and
$\bar m_C$ therefore have a correlation coefficient of order one, fixed by the cross ratio. For
bounded functions $|f|,|g|\le1$ of $A$ and $C$, Pinsker's inequality gives
\begin{equation}
|\mathrm{Cov}_\rho(f,g)|\le\|\rho_{AC}-\rho_A\otimes\rho_C\|_1\le\sqrt{2\,I(A:C)}.
\end{equation}
Assuming that $(\bar m_A,\bar m_C)$ has a nontrivial joint scaling limit, the covariance of
$f=\tanh\bar m_A$ and $g=\tanh\bar m_C$ tends to a nonzero constant, and $G>0$. Figure~\ref{fig:bulk_arc_mi} confirms this for the bulk marginal of the critical Ising
chain, with $2\Delta_\sigma=\tfrac14$: the MI of two arcs at a fixed cross ratio approaches an
$N$-independent value $G(\eta')>0$. Relevant gluing is, however, only a sufficient condition. The bulk
marginal of the XX chain has exact gluing with $2\Delta_{\mathcal O}=2$
[Eq.~\eqref{eq:xxz_bulk_mi_exponent}], and it also has $G>0$. By Proposition~\ref{prop:gluing}(ii),
neither marginal can be prepared by a circuit with a sublinear light cone.

For perturbative irrelevant gluing, by
contrast, the mutual information of the two intervals is of second order in the gluing coupling and vanishes as $N^{2-4\Delta_{\mathcal O}}$, as we show in the End Matter, so there is no
obstruction to sublinear light cone preparation, consistent with the two-layer preparation of Lemma~\ref{cor:twolayer_open}.

\section{Non-Markovianity at the boundary}
\label{sec:surface}

\begin{figure*}[t]
\centering
\resizebox{0.86\textwidth}{!}{\input{figures/fig_surface_rg}}
\caption{\justifying Boundary RG flows of the three models. Filled circles are stable boundary fixed points and
open circles unstable ones; italics give the boundary universality class. Below each fixed point we
indicate the leading boundary operator $\mathcal O$ carried by the lattice spin, the dimension
$2\Delta_{\mathcal O}$ of the gluing coupling, and its RG relevance (End Matter).
(a) Ising: a boundary field $b$ drives the free (ordinary) boundary to a fixed (normal) one. (b)
Tricritical Ising: a vacancy fugacity $\lambda$ tuned to $\lambda^*$ reaches the special boundary
$(d)$; otherwise the boundary flows to the ordinary $(0)$ or to the extraordinary $(-)+(+)$. The
uniform state $\lambda=0$ lies on the ordinary side. (c) Compact boson: a staggered boundary field
$\mu$ is irrelevant at the Neumann boundary, and the pinned N\'eel boundary at $\mu=\infty$ flows back
to it.}
\label{fig:surface_rg}
\end{figure*}
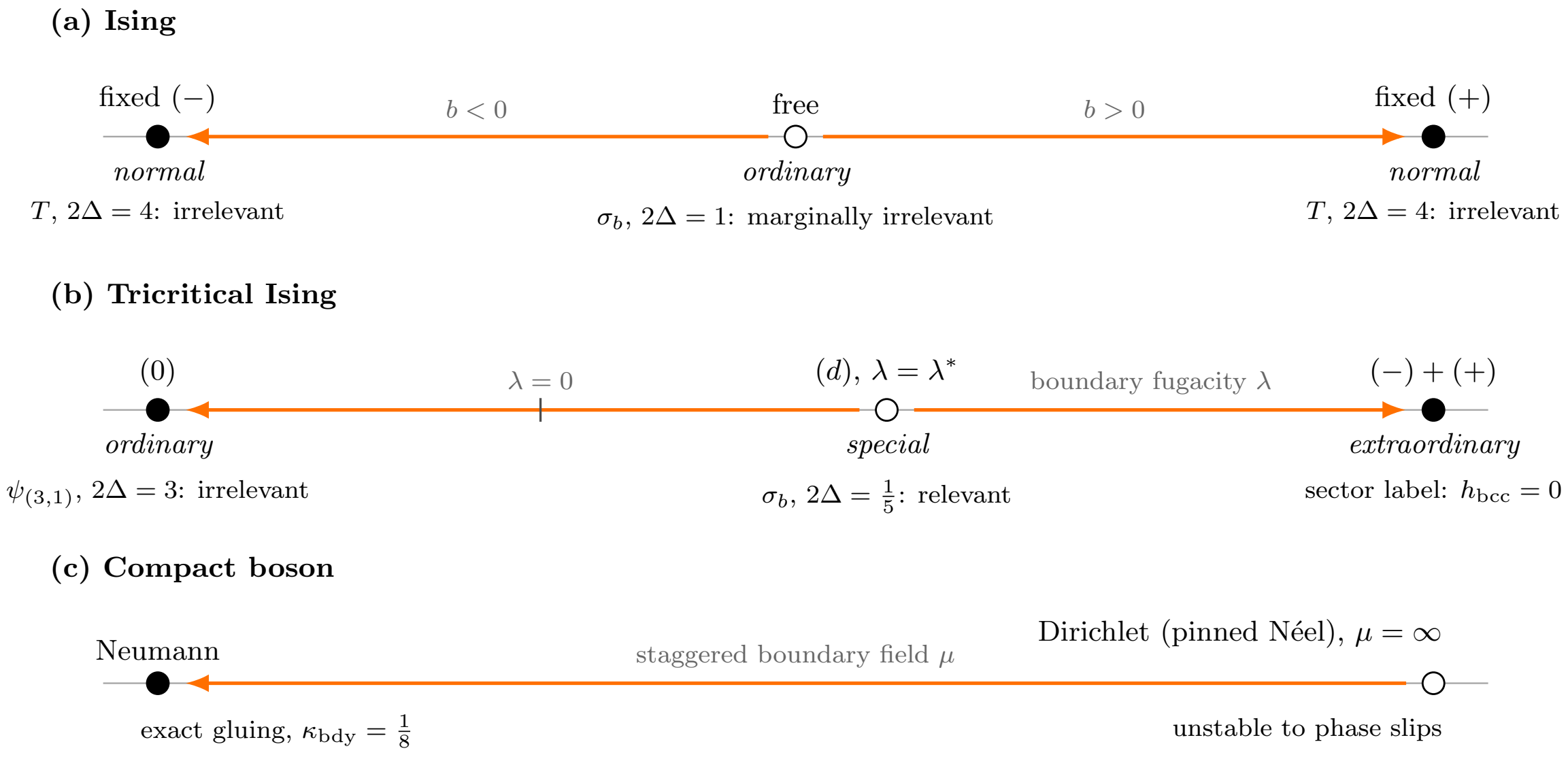

The bulk marginal depends only on the bulk universality class. The boundary marginal,
Eq.~\eqref{eq:p_surf}, depends also on perturbations on the boundary row. The uniform boundary state
$\bra{f}$, reweighted by boundary fields or fugacities, flows to a conformal boundary condition, and
a single bulk critical point admits several such boundary universality classes. In this section we
show that the boundary class decides whether the boundary marginal is Markovian. We first review
boundary criticality in our three models, and then discuss each model in turn. The perturbative
computation of the boundary CMI is given in the End Matter.

\subsection{Boundary criticality}
\label{sec:surface_crit}

At a bulk critical point the spins on the boundary of a semi-infinite system need not order like
the bulk, and the boundary has its own universality classes~\cite{Cardy1984,Diehl1997}. For a
system with a $\mathbb Z_2$ symmetry, four are standard~\cite{Cardy1996}.
\begin{itemize}
\item \emph{Ordinary}: the boundary is critical, with a larger scaling dimension of the order parameter than in the bulk, and is stable against every symmetric boundary
perturbation.
\item \emph{Extraordinary}: the boundary orders at the bulk critical point. With the symmetry
unbroken, the ordered boundary is the symmetric superposition of the two fixed boundary conditions.
\item \emph{Special}: the multicritical point between the two, reached by tuning a single symmetric
boundary coupling, such as an enhanced boundary interaction or a vacancy fugacity.
\item \emph{Normal}: a symmetry-breaking boundary field fixes the boundary spins. Locally it is
equivalent to the extraordinary class~\cite{BurkhardtDiehl1994}, from which it differs only by the
choice of one of the two ordered sectors. For the CMI the two nevertheless differ, since only the
extraordinary boundary has domain walls between the sectors (End Matter).
\end{itemize}
In two dimensions each class is a conformal boundary condition $a$, a Cardy
state~\cite{Cardy1989}. The boundary operators living on $a$ are the fields in the fusion
$a\times a$, and a boundary perturbation of dimension $\Delta$ is relevant if $\Delta<1$. Each
boundary condition carries a boundary entropy $\log g_a$, where $g_a$ is the Affleck--Ludwig
boundary degeneracy, and $g_a$ decreases along every boundary RG
flow~\cite{AffleckLudwig1991,FriedanKonechny2004}. On the lattice it is the universal constant in
the overlap of the ground state with the boundary state~\cite{Stephan2009,DubailStephan2011},
\begin{equation}\label{eq:lng}
\log\frac{\braket{f}{\psi}}{\|f\|}=-a_fN+\log g_a+O(N^{-1}),
\end{equation}
which can be used to identify the boundary fixed points numerically. Since the boundary of a
two-dimensional system is one-dimensional, an ordered boundary is stable only if the domain wall
between the two ordered sectors, a boundary-condition-changing (bcc) operator of dimension
$\Delta_{\rm dw}$, is irrelevant, $\Delta_{\rm dw}>1$. Otherwise there is neither an
extraordinary class nor a special transition.

The boundary fields and fugacities of Appendix~\ref{sec:replica} replace $\bra{f}$ by
$\bra{f_\lambda}=\bigotimes_i\sum_\sigma e^{\lambda w(\sigma)}\bra{\sigma}_i$ and move the boundary
along these flows. Figure~\ref{fig:surface_rg} shows the flows for our three models, which we discuss in
Appendices~\ref{sec:surface_ising}--\ref{sec:surface_boson}. Each boundary fixed point determines the leading boundary operator $\mathcal O$ carried by the
lattice spin, of dimension $\Delta_{\mathcal O}$. It sets the MI exponent, $I\propto\eta'^{\,2\Delta_{\mathcal O}}$, and the dimension
$2\Delta_{\mathcal O}$ of the gluing coupling (Appendix~\ref{sec:replica}).

\subsection{Ising}
\label{sec:surface_ising}

\paragraph*{Model.} In the extreme anisotropic limit the row-to-row transfer matrix of the
two-dimensional Ising model is $\T\simeq e^{-\tau H_{\rm TFIM}}$, with
$H_{\rm TFIM}=-\sum_i\big(Z_iZ_{i+1}+\Gamma X_i\big)$, so that $\ket{\psi}$ is the ground state of the
transverse-field Ising chain, critical at $\Gamma=1$, where the scaling limit is the
$c=\tfrac12$ Ising CFT. A boundary field $b$ gives the boundary state and boundary marginal
\begin{align}
\bra{f_b}&=\bigotimes_i\big(e^{b}\bra{\uparrow}+e^{-b}\bra{\downarrow}\big)_i,\nonumber\\
\rho_{{\rm bdy},b}(\bsig)&\propto\psi(\bsig)\,e^{b\sum_i\sigma_i}.\label{eq:ising_field}
\end{align}

\paragraph*{Boundary operators.} At $b=0$ the boundary state is the product state polarized along
the transverse field, which realizes the free boundary condition, the Cardy state
$\ket{\tilde\sigma}$~\cite{Cardy1989}. Free is the ordinary class. The boundary primaries on it are
given by $\sigma\times\sigma=\mathds1+\epsilon$: the identity and the boundary spin $\sigma_b$, odd
under $\mathbb Z_2$, with $\Delta=\tfrac12$. The field $b$ couples to $\sigma_b$, and since
$\Delta_{\sigma_b}<1$ it drives the free boundary to the fixed condition $(+)$ or $(-)$, the Cardy
states $\ket{\tilde0}$ and $\ket{\tilde\epsilon}$ and the normal class, with crossover length
$\xi_b\propto|b|^{-1/(1-\Delta_{\sigma_b})}=|b|^{-2}$, so that finite-size data depend on $b\sqrt N$
alone. Along the flow $g_a$ decreases from $1$ to $1/\sqrt2$, and the $g$-theorem forbids a
symmetric flow from free to $(+)+(-)$, which has $g_a=\sqrt2>1$. Indeed the domain wall between
$(+)$ and $(-)$ has $\Delta_{\rm dw}=\tfrac12<1$, so the two-dimensional Ising model has neither an
extraordinary nor a special boundary transition. The bcc operator between free and fixed has
$\Delta=\tfrac1{16}$. The Ising model with a boundary field is integrable, and the flow is known
exactly~\cite{GhoshalZamolodchikov1994,ChatterjeeZamolodchikov1994,KonikLeClairMussardo1996}.

At the fixed boundary the only boundary primary is the identity, and the fluctuations of the lattice
spin are carried by the stress tensor $T$, with $\Delta=2$, which every conformal boundary condition
contains\footnote{A conformal boundary condition requires
$T=\bar T$ on the boundary, so that no energy flows across it, and the restriction of $T$ to the
boundary is then a boundary operator of dimension $2$~\cite{Cardy1984,Cardy2004BCFT}.}. The lattice spin therefore carries
$\mathcal O=\sigma_b$ at the free boundary and $\mathcal O=T$ at the fixed one. The two-site MI
measures its dimension. For single sites at distance $x$, with $m=\langle Z_0\rangle$ and
$C(x)=\langle Z_0Z_x\rangle-m^2$, expanding to leading order in $C$ gives~\cite{Zou2023}
\begin{equation}\label{eq:mi_formula}
I(A:B)=\frac{C(x)^2}{2(1-m^2)^2}+O(C^3),
\end{equation}
so that if $C(x)\sim|x|^{-2\Delta_{\rm MI}}$, then $I(A:B)\sim\eta'^{\,2\Delta_{\rm MI}}$, with
$\eta'=\cX_{12}\cX_{34}/\cX_{13}\cX_{24}$ the cross ratio of Proposition~\ref{prop:gluing}(ii), and
$2\Delta_{\rm MI}=2\Delta_{\mathcal O}$ is $1$ at the free boundary and $4$ at the fixed one.

\paragraph*{Gluing and marginal flow at free boundary.} At the fixed boundary the gluing is irrelevant, with $2\Delta_{\mathcal O}=4$,
the largest value possible, since the lattice spin generically overlaps with $T$. By
Eq.~\eqref{eq:threshold} the fixed boundary is asymptotically Markovian for $\ell\gg N^{1/7}$.

At the free boundary the gluing is carried by the boundary spin,
$\mathcal{O}^{(n)}=\sum_{\alpha<\beta}\sigma_{b,\alpha}\sigma_{b,\beta}$, and is marginal at tree
level, $2\Delta_{\sigma_b}=1$. Its fate is decided at one loop. If
$\mathcal{O}^{(n)}(x)\mathcal{O}^{(n)}(y)\sim C_{\mathcal{O}\mathcal{O}}^{\ \mathcal{O}}\,
\mathcal{O}^{(n)}(y)/|x-y|$, the second-order term renormalizes the coupling,
\begin{equation}\label{eq:ising_rg}
\frac{du}{d\log L}=(1-2\Delta_{\sigma_b})\,u+C_{\mathcal{O}\mathcal{O}}^{\ \mathcal{O}}\,u^2 .
\end{equation}
This is the standard one-loop RG of a boundary perturbation $e^{u\int dx\,\mathcal{O}^{(n)}}$~\cite{Cardy1996}.
Raising the short-distance cutoff $a\to a(1+d\ell)$ removes from the second-order term
$\tfrac{u^2}{2}\int\!\int\mathcal{O}^{(n)}\mathcal{O}^{(n)}$ a shell of total width $2a\,d\ell$, since
in one dimension $y$ can lie on either side of $x$. By the operator product this shell contributes
$u^2\,d\ell\,C_{\mathcal{O}\mathcal{O}}^{\ \mathcal{O}}\int dy\,\mathcal{O}^{(n)}(y)$, and absorbing
it into $u$, together with the tree-level rescaling, gives Eq.~\eqref{eq:ising_rg}. The coefficient
follows from the operator product of the boundary spins, normalized as
$\sigma_b(x)\sigma_b(y)=|x-y|^{-1}+\dots$. Expanding
$\mathcal{O}^{(n)}(x)\mathcal{O}^{(n)}(y)=\sum_{\alpha<\beta}\sum_{\gamma<\delta}\sigma_{b,\alpha}(x)
\sigma_{b,\beta}(x)\sigma_{b,\gamma}(y)\sigma_{b,\delta}(y)$ gives three kinds of terms.
\begin{itemize}
\item If $\{\alpha,\beta\}=\{\gamma,\delta\}$, both pairs contract to the identity.
\item If the pairs share one replica, contracting it leaves $\sigma_{b,\mu}\sigma_{b,\nu}(y)$, a term
of $\mathcal{O}^{(n)}$. A given pair $\{\mu,\nu\}$ arises through each of the $n-2$ other replicas,
in two orders, so $C_{\mathcal{O}\mathcal{O}}^{\ \mathcal{O}}=2(n-2)$.
\item If the pairs share no replica, the product is a four-replica operator of dimension $2$, which
is irrelevant.
\end{itemize}
Within a single replica $\sigma_b\times\sigma_b$ contains only the identity module, which has no
field of dimension $1$, so $\mathcal{O}^{(n)}$ is the only marginal operator generated, and
\begin{equation}
\frac{du}{d\log L}=-2(2-n)\,u^2 .
\end{equation}
The gluing coupling is positive, since gluing aligns the replicas. In the Shannon limit $n\to1$ it
is therefore marginally irrelevant, $u(L)\simeq1/[2\log(L/\ell_0)]$ independently of the bare
coupling. Since
$\int_A\int_Cd(x,y)^{-2}=\log\eta$, Eq.~\eqref{eq:second_order} gives a CMI
$\log\eta/[8\log^2(L/\ell_0)]$ at scale $L$, with a universal amplitude; only $\ell_0$ depends on
the lattice.

For blocks of $\ell$ sites, with $\eta_k=(k+1)^2/[k(k+2)]$ and $\sum_k\log\eta_k=\log2$,
\begin{align}
\varepsilon_k(\ell)&\simeq\frac{\log\eta_k}{8\log^2(\ell/\ell_0)},\qquad
\sum_k\varepsilon_k(\ell)\simeq\frac{\log2}{8\log^2(\ell/\ell_0)},\label{eq:ising_log2_open}\\
\mathcal{N}_2(\rho;\ell)&\simeq\frac{(M-1)\log2-\log M}{8\log^2(\ell/\ell_0)}\sim\frac{N}{\ell\,\log^2\ell},\nonumber
\end{align}
by Lemma~\ref{thm:open}, with the coupling evaluated at the block scale; at larger separations it
is smaller, which only lowers $\mathcal N_2$, while the lower
bound $(M-2)\,\varepsilon_1(\ell)$ has the same scaling.
The free boundary is asymptotically Markovian, but only for $\ell\gg N/\log^2N$, at the edge of
sublinearity. Any polynomial scale $\ell=N^{\alpha}$ with $\alpha<1$ leaves a diverging distance from a block-local Gibbs state at a sublinear scale $\ell\sim o(N)$.  Below, we numerically verify the RG predictions.

\paragraph*{Numerics.} We obtain the ground state of the critical transverse-field Ising chain with
DMRG on rings of $N=16,24,\dots,64$ sites, with truncation cutoff $10^{-12}$ and bond dimension up
to $123$, and compute the boundary marginal for
$b\in\{0,0.01,0.02,0.05,0.1,0.2,0.5,1,2\}$ as described in Appendix~\ref{app:mps}. MI exponents are
local slopes $d\log I/d\log\eta'$ at $r\simeq N/2$, averaged over the parity of $r$, and $\log g_a$ is
obtained from three-point fits of Eq.~\eqref{eq:lng}. At $b=0$ we also sample the boundary marginal
exactly with free fermions on rings of up to $N=256$ sites (Appendix~\ref{app:mps}).

\begin{figure}[t]
\centering
\includegraphics[width=\columnwidth]{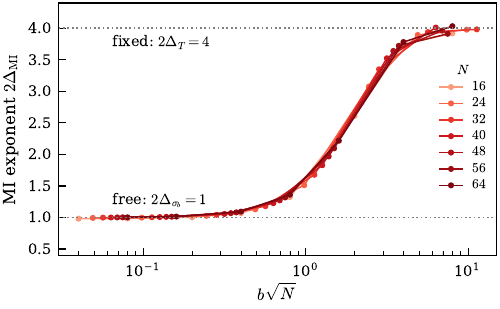}
\caption{\justifying Boundary-field crossover of the critical Ising boundary marginal (DMRG,
$N=16$--$64$, light to dark): exponent of the two-site MI at $r\simeq N/2$ against $b\sqrt N$. All
sizes collapse onto a single crossover from the free value $2\Delta_{\sigma_b}=1$ to the fixed value
$2\Delta_T=4$ (dotted).}
\label{fig:ising_bdy_flow}
\end{figure}

\emph{Boundary-field crossover.} The two-site MI exponent crosses over from the free value
$2\Delta_{\sigma_b}=1$ to the fixed value $2\Delta_T=4$, and all $(N,b)$ collapse onto a single
function of $b\sqrt N$ (Fig.~\ref{fig:ising_bdy_flow}). Along the same crossover, the boundary
entropy~\eqref{eq:lng} decreases monotonically from $\log g_a=0$ to $-\tfrac12\log2$, and the field
suppresses the CMI by several orders of magnitude.

\begin{figure*}[t]
\centering
\includegraphics[width=\textwidth]{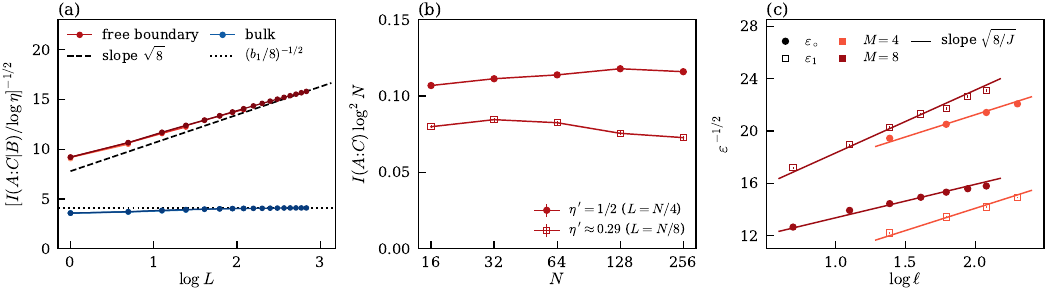}
\caption{\justifying Free boundary marginal of the critical Ising model, $b=0$. (a) Equal intervals
$|A|=|B|=|C|=L$, exact free-fermion sampling on rings of $N=16$--$256$ sites (light to dark):
$[I(A:C|B)/\log\eta]^{-1/2}$ grows as $\sqrt8\log L$ at the free boundary, where the gluing is
marginally irrelevant [Eq.~\eqref{eq:ising_log2_open}], while for the bulk marginal it saturates at
$\kappa^{-1/2}$, with $\kappa=b_1/8$. (b) Mutual information of two arcs, $A=[0,L)$ and $C=[2L,3L)$,
multiplied by $\log^2N$, at fixed cross ratio $\eta'=1/2$ ($L=N/4$) and $\eta'\approx0.29$
($L=N/8$), from free-fermion sampling. The nearly flat curves show the $1/\log^2N$ decay of a
marginally irrelevant gluing. (c) Annular ($\varepsilon_\circ$, filled) and contiguous
($\varepsilon_1$, open) CMIs of rings of $M=4$ and $8$ blocks of $\ell$ sites (DMRG, $N=M\ell\le64$),
as $\varepsilon^{-1/2}$ against $\log\ell$. The lines have the slope $\sqrt{8/J}$ predicted by
Eq.~\eqref{eq:ising_log2_open}, where $J$ is the logarithm of the cross ratio of each geometry on the
ring.}
\label{fig:ising_ff_flow}
\end{figure*}

\emph{Free boundary.} For equal intervals $|A|=|B|=|C|=L$ with $3L/N\le0.2$, the free-fermion data
show the marginal flow: $[I(A:C|B)/\log\eta]^{-1/2}$ grows linearly in $\log L$ with the slope
$\sqrt8$ of Eq.~\eqref{eq:ising_log2_open}, whereas for the bulk marginal it saturates at
$\kappa^{-1/2}$ [Fig.~\ref{fig:ising_ff_flow}(a)]. The mutual information of two arcs,
$A=[0,L)$ and $C=[2L,3L)$, at a fixed cross ratio, $\eta'=1/2$ for $L=N/4$ and $\eta'\approx0.29$ for
$L=N/8$, has at second order the same kernel as the CMI, so the marginally irrelevant coupling gives
a decay as $1/\log^2N$. Indeed $I(A:C)\log^2N$ is nearly constant for $N=16$--$256$, between $0.107$
and $0.118$ for $\eta'=1/2$ and between $0.073$ and $0.085$ for $\eta'\approx0.29$
[Fig.~\ref{fig:ising_ff_flow}(b)], with a residual drift consistent with the unknown lattice scale
$\ell_0$. Unlike in the bulk (Fig.~\ref{fig:bulk_arc_mi}), the MI of macroscopic arcs vanishes, so
Proposition~\ref{prop:gluing}(ii) gives no obstruction to a preparation with a sublinear light cone.
The annular and contiguous CMIs of blocks, which enter Lemma~\ref{cor:twolayer_open}, computed with
DMRG on rings of $M$ blocks of $\ell$ sites, follow the same law: $\varepsilon^{-1/2}$ grows linearly
in $\log\ell$ [Fig.~\ref{fig:ising_ff_flow}(c)], with $85$--$90\%$ of the slope predicted by
Eq.~\eqref{eq:ising_log2_open}. In the DMRG data at $b=0$ the MI exponent goes from $0.95$ to $1.00$
for $N=16\to64$.

\begin{figure}[t]
\centering
\includegraphics[width=\columnwidth]{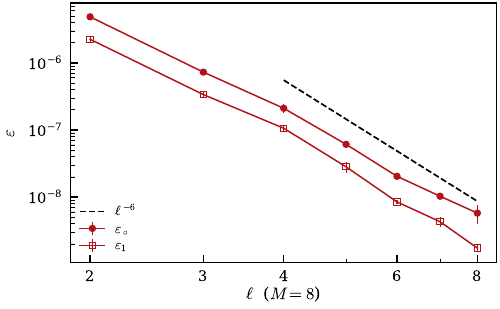}
\caption{\justifying Fixed boundary marginal of the critical Ising model, $b=1$: annular
($\varepsilon_\circ$) and contiguous ($\varepsilon_1$) CMIs of rings of $M=8$ blocks of $\ell$ sites
(DMRG, $N=8\ell\le64$), with the power law $\ell^{-6}$ of Eq.~\eqref{eq:em_eps} (dashed).}
\label{fig:ising_fixed}
\end{figure}

\emph{Fixed boundary.} At $b=1$ the MI exponent goes from $3.45$ to $3.95$ for $N=16\to64$, against
$2\Delta_T=4$. The annular and contiguous CMIs of blocks decay as $\ell^{-6}$
(Fig.~\ref{fig:ising_fixed}), as predicted by Eq.~\eqref{eq:em_eps} for irrelevant
gluing with $2\Delta_{\mathcal O}=4$.

\subsection{Tricritical Ising}
\label{sec:surface_tci}

\paragraph*{Model.} The golden chain is a chain of interacting Fibonacci
anyons~\cite{Feiguin2007,Trebst2008}, with fusion rule $\tau\times\tau=1+\tau$ and quantum dimension
$d_\tau=(1+\sqrt5)/2$. A ring of $N$ anyons is described by its fusion path
$x_0,\dots,x_{N-1}\in\{1,\tau\}$, with $x_{i+1}\in x_i\times\tau$, so that two neighbouring labels
cannot both be $1$. The Hamiltonian $H=-J\sum_iP^{(1)}_i$ favours the trivial fusion channel of
neighbouring anyons. Its only off-diagonal process in the fusion-path basis is the flip
$\tau1\tau\leftrightarrow\tau\tau\tau$, with amplitude $-Jd_\tau^{-3/2}<0$, so that $\psi>0$. For
$J>0$ the chain is critical and described by the tricritical Ising
CFT~\cite{FriedanQiuShenker1984}, with $c=\tfrac7{10}$, and the
two-dimensional Gibbs state behind the marginal is the critical $A_4$ RSOS model~\cite{Feiguin2007}.
One-site translation acts as the $\mathbb Z_2$ of the CFT. We use DMRG on rings of $N=16$--$64$
sites, which gives $c=0.70003$ from the ground-state energy and the low-lying scaling dimensions to
within $2\%$, and exact diagonalization on the constrained basis for $N\le30$. The boundary marginal
with a vacancy fugacity $\lambda$ is
\begin{equation}\label{eq:tci_fugacity}
\rho_{{\rm bdy},\lambda}(\bm x)\propto\psi(\bm x)\,e^{\lambda\,\#\{i:\,x_i=1\}}.
\end{equation}

\paragraph*{Boundary conditions.} The tricritical Ising CFT is the minimal model $\mathcal M(5,4)$,
whose primaries $\phi_{(r,s)}$, $1\le r\le3$, $1\le s\le4$, have dimensions
$h_{(r,s)}=[(5r-4s)^2-1]/80$. Its six Cardy states~\cite{Cardy1989} are, in the language of the
Blume--Capel model~\cite{Chim1996}, the fixed $(-)=(1,1)$ and $(+)=(1,4)$, the vacancy condition
$(0)=(2,1)$, the mixed $(-0)=(1,2)$ and $(0+)=(1,3)$, and the degenerate $(d)=(2,2)$. The boundary
operators $\psi_{(r',s')}$ on $(r,s)$ are the fields in $(r,s)\times(r,s)$, and
Table~\ref{tab:tci_surface} lists them for the three symmetric conditions that appear in the flows
of Fig.~\ref{fig:surface_rg}(b). The degenerate condition carries the boundary spin
$\sigma_b\equiv\psi_{(3,3)}$, with $\Delta=\tfrac1{10}$, and a single symmetric relevant operator,
$\psi_{(1,3)}$, with $\Delta=\tfrac35$, which the fugacity~\eqref{eq:tci_fugacity} generates. Since
translation is the $\mathbb Z_2$, the fugacity cannot generate the odd $\sigma_b$, and $(d)$, the
special class, is reached by tuning, at $\lambda^*\approx0.68$. For $\lambda<\lambda^*$ the boundary
flows to $(0)$, the ordinary class, and for $\lambda>\lambda^*$ to the superposition $(-)+(+)$, the
extraordinary class, which is stable because $\Delta_{\rm dw}=\tfrac32>1$. Along both flows $g_a$
decreases, as required by the $g$-theorem~\cite{AffleckLudwig1991,FriedanKonechny2004}. These are
the $\phi_{1,3}$ boundary flows of the tricritical Ising
model~\cite{Affleck2000,FeveratiPearceRavanini2004}. The uniform state, $\lambda=0$, lies on the
ordinary side.

\begin{table}[t]
\caption{\justifying \label{tab:tci_surface}Symmetric boundary conditions of the tricritical Ising model, their
boundary degeneracy $g_a$, and their boundary operators $\psi_{(r,s)}$, of dimension $h_{(r,s)}$. For
example, $(2,2)\times(2,2)=(1,1)+(1,3)+(3,1)+(3,3)$. The domain wall between $(-)$ and $(+)$ is the
bcc field $(1,1)\times(1,4)=(1,4)$. The even relevant operator at $(d)$ is tuned by
$\lambda-\lambda^*$.}
\begin{ruledtabular}
\begin{tabular}{lcllc}
condition & $g_a$ & operator & role & $\Delta$\\
\hline
$(d)=(2,2)$ & $1.173$ & $\psi_{(3,3)}=\sigma_b$ & odd, relevant & $\tfrac1{10}$\\
 & & $\psi_{(1,3)}$ & even, relevant & $\tfrac35$\\
 & & $\psi_{(3,1)}$ & irrelevant & $\tfrac32$\\
$(0)=(2,1)$ & $0.725$ & $\psi_{(3,1)}$ & irrelevant & $\tfrac32$\\
$(-)+(+)$ & $1.025$ & sector label & MI $\to\log2$ & $0$\\
 & & \begin{tabular}[t]{@{}l@{}}$\psi_{(1,4)}$,\\domain wall\end{tabular} & irrelevant, carries CMI & $\tfrac32$\\
 & & $T$ in a sector & irrelevant, subleading & $2$\\
\end{tabular}
\end{ruledtabular}
\end{table}

\paragraph*{Gluing.} The three symmetric fixed points realize three different behaviors of the
gluing.
\begin{itemize}
\item \emph{Special}, $(d)$ at $\lambda=\lambda^*$. The lattice spins carry $\sigma_b$, and the
gluing is strongly relevant, $2\Delta_{\sigma_b}=\tfrac15$. The CMI takes the form
$\kappa_{\rm bdy}\log\eta$, and the special boundary is non-Markovian.
\item \emph{Ordinary}, $(0)$ for $\lambda<\lambda^*$. The only nontrivial boundary primary is
$\psi_{(3,1)}$, with $\Delta=\tfrac32$, so the gluing is irrelevant with
$2\Delta_{\mathcal O}=3$. By Eq.~\eqref{eq:threshold} the ordinary boundary is asymptotically
Markovian for $\ell\gg N^{1/5}$.
\item \emph{Extraordinary}, $(-)+(+)$ for $\lambda>\lambda^*$. The lattice spins carry the sector
label, which in the golden chain selects one of the two alternating patterns of vacancies. Its
gluing is relevant but creates no bcc operator, and the MI between distant blocks tends to $\log2$.
The CMI is carried by the domain wall $\psi_{(1,4)}$, with $\Delta_{\rm dw}=\tfrac32$, at first order
[Eq.~\eqref{eq:em_wall}], $\varepsilon_k(\ell)\propto\ell^{-1}k^{-3}\log(\ell/y^2k^3)$, while the stress
tensor within a sector contributes only $\ell^{-6}k^{-8}$. Only the upper bound of
Eq.~\eqref{eq:N_open_bounds} is needed, so the boundary is asymptotically Markovian once
$M\sum_k\varepsilon_k(\ell)\propto N\log\ell/\ell^2$ vanishes, that is, for $\ell\gg(N\log N)^{1/2}$.
Its block-local Gibbs representation has couplings between blocks
that grow with $\ell$, since the fugacity of a domain wall decreases as $\ell^{1-\Delta_{\rm dw}}$,
and by the light-cone bound of Appendix~\ref{sec:lightcone} it cannot be prepared by any circuit whose light
cone has radius $o(N)$.
\end{itemize}
The same bulk critical point thus has a non-Markovian boundary class separating two asymptotically
Markovian ones, and the transition between them is driven by a single boundary fugacity.

\begin{figure*}[t]
\centering
\includegraphics[width=\textwidth]{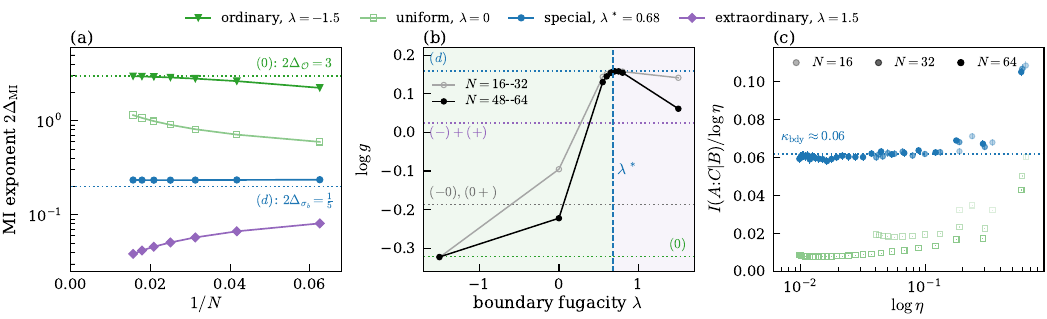}
\caption{\justifying Boundary marginal of the golden chain with a vacancy fugacity $\lambda$, from DMRG
on rings of $N=16$--$64$ sites; colors and markers as in Fig.~\ref{fig:tci_fss}. (a) Exponent of the
two-site MI at $r\simeq N/2$ against $1/N$: flat at the special point $\lambda^*$, rising toward
$3$ at the uniform boundary $\lambda=0$, near $3$ at $\lambda=-1.5$, and falling toward $0$ on the
extraordinary side. (b) Boundary entropy from Eq.~\eqref{eq:lng} against $\lambda$, from
three-point fits at small (gray) and large (black) $N$, with the values of the tricritical Ising
Cardy states (dotted). (c) $I(A:C|B)/\log\eta$ for $|A|=|C|=2$ and $N=16,32,64$ (light to dark). At
$\lambda^*$ the CMI is scale invariant, with a plateau $\kappa_{\rm bdy}\approx0.06$; at $\lambda=0$
the coefficient decreases with $N$.}
\label{fig:tci_surface}
\end{figure*}

\paragraph*{Numerics.} The MI exponent curves for different $N$ cross at $\lambda^*\approx0.68$.
There, the exponent is $0.234$ for every $N$ [Fig.~\ref{fig:tci_surface}(a)], flat in $N$ but $17\%$
above $2\Delta_{\sigma_b}=\tfrac15$, from corrections to scaling or a slightly mistuned $\lambda^*$;
the boundary entropy is $\log g_a=0.157$, against $\log g_{(d)}=0.160$
[Fig.~\ref{fig:tci_surface}(b)]; and $I(A:C|B)/\log\eta$ shows a flat plateau,
$\kappa_{\rm bdy}=0.060$--$0.064$, for every $N$ [Fig.~\ref{fig:tci_surface}(c)]. At $\lambda=-1.5$,
deep in the ordinary regime, the exponent is $2.97$ and $\log g_a=-0.323$, against $3$ and
$\log g_{(0)}=-0.321$. The CMI of fixed blocks decays as $|B|^{-6}$ [Fig.~\ref{fig:tci_fss}(a) of
the main text], and the block CMIs as $\ell^{-4}$ [Fig.~\ref{fig:tci_fss}(b)]. The uniform boundary, $\lambda=0$, is in the middle of the crossover
from $(d)$ to $(0)$ at these sizes: its MI exponent rises from $0.60$ to $1.15$
[Fig.~\ref{fig:tci_surface}(a)] and its CMI coefficient decreases roughly as $1/N$
[Fig.~\ref{fig:tci_surface}(c)]. On the
extraordinary side the MI exponent falls toward zero, and at $\lambda=3$ the MI between distant
sites approaches $\log2$. There, a domain wall is a pair of neighboring labels $\tau\tau$, visible in
the configuration, with density $0.018$ per site at $\lambda=3$ and $0.0023$ at $\lambda=5$
($N=64$).
Buffers that contain an unpaired domain wall have a total probability of only
$1.1\times10^{-2}$ ($\lambda=3$) and $1.3\times10^{-3}$ ($\lambda=5$), yet for $|A|=|C|=2$ they carry
$72$--$77\%$ of the CMI at $|B|=16$: for blocks of fixed size the exclusion dominates. For blocks of
$\ell=8$ sites, buffers without domain walls carry $27\%$ ($\lambda=3$) and $41\%$ ($\lambda=5$) of
$\varepsilon_1$, and buffers with an unpaired wall $41\%$ and $36\%$, so that the coincidence and the
exclusion of the End Matter both contribute at these sizes.

Figure~\ref{fig:tci_fss} of the main text compares the three boundaries at a fixed shape. On a ring, a CMI or MI in
which every length is a fixed fraction of $N$ scales as $N^{-q}$, so that $q$ follows from the data
without fitting a kernel. We compute these quantities by exact contraction of the MPS
(Appendix~\ref{app:mps}) and quote local exponents between the two largest sizes. For fixed blocks (Figure~\ref{fig:tci_fss}(a)),
$|A|=|C|=2$ and $|B|=N/4-2$, we find $q=5.7$ at the ordinary boundary, rising toward
$4\Delta_{\mathcal O}=6$ [Eq.~\eqref{eq:second_order} with $|A|,|C|\ll|B|$], and $q=2.05$ at the special point, where
$\kappa_{\rm bdy}\log\eta\propto N^{-2}$. At the extraordinary boundary $q=2.74$ at $\lambda=3$ and
$2.90$ at $\lambda=5$, rising toward $2\Delta_{\rm dw}=3$ and far from the second-order values $6$
(domain wall) and $8$ ($T$).

For blocks of $\ell=N/8$ sites (Figure~\ref{fig:tci_fss}(b)), the CMI decays with $q=3.9$ at the ordinary
boundary ($k=2$), toward $4\Delta_{\mathcal O}-2=4$, and is independent of $N$ at the special point, as
$\kappa_{\rm bdy}\log\eta_k$. At the extraordinary boundary $q=0.74$ ($\lambda=3$) and $0.87$
($\lambda=5$), below $2\Delta_{\rm dw}-2=1$ [Eq.~\eqref{eq:em_wall}], and far below the
second-order values $4$ and $6$. The extraordinary block exponents lie below $1$ because of the logarithm in Eq.~\eqref{eq:em_wall}:
the local exponent of $\ell^{-1}\log(\ell/y^2k^3)$ is $1-1/\log(\ell/y^2k^3)$, which approaches $1$ from
below, and is closer to $1$ at larger $\lambda$, where $y$ is smaller, as observed. For fixed blocks
the coincidence, and with it the logarithm, is suppressed, and $q$ approaches $2\Delta_{\rm dw}=3$.

The MI of two arcs of $N/4$ sites (Figure~\ref{fig:tci_fss}(c)) decays as $N^{-4.06}$ at the
ordinary boundary, as the second-order kernel $N^{2-4\Delta_{\mathcal O}}$, is independent of $N$ at the
special point, $G(\tfrac12)\approx0.284$, as required by Proposition~\ref{prop:gluing}(ii), and tends
to $\log2$ at the extraordinary boundary, with $\log2-I$ decaying with $q=0.87$ ($\lambda=3$) and $0.97$
($\lambda=5$), consistent with first order in the domain wall, $N^{2-2\Delta_{\rm dw}}=N^{-1}$. These exponents still drift slowly with $N$, and logarithmic corrections may account for part of the drift at the extraordinary boundary.

\subsection{Compact boson}
\label{sec:surface_boson}

\paragraph*{Model.} The six-vertex model is defined on a square lattice by placing an arrow on every
edge, subject to the ice rule: at each vertex exactly two arrows point in and two point out. The six
allowed vertices carry three Boltzmann weights,
$\big(\sixvCone,\sixvCtwo\big)\mapsto a$, $\big(\sixvBone,\sixvBtwo\big)\mapsto b$ and
$\big(\sixvAone,\sixvAtwo\big)\mapsto c$, and the partition function is
$Z=\sum_{\rm configs}a^{n_a}b^{n_b}c^{n_c}$, with $n_{a,b,c}$ the numbers of vertices of each type.
The universal physics is controlled by the anisotropy $\Delta=-(a^2+b^2-c^2)/2ab$.
The row-to-row transfer matrix acts on $(\mathbb{C}^2)^{\otimes N}$, one spin-$\tfrac12$ per vertical
line, and its logarithmic derivative is the XXZ Hamiltonian~\cite{Baxter1985,Franchini_2017}
\begin{equation}
H=-\frac12\sum_{j=1}^N\big(X_jX_{j+1}+Y_jY_{j+1}-\Delta\,Z_jZ_{j+1}\big).
\end{equation}
The ferromagnetic sign of the $XX+YY$ couplings follows from the positivity of the vertex weights,
which makes all off-diagonal matrix elements of $H$ in the $Z$ basis non-positive, so that
$\psi(\bsig)>0$. For $-1<\Delta\le1$ the chain is critical and described by a $c=1$ compact boson
with stiffness $g=\pi^{-1}\arccos(-\Delta)\in(0,1]$,
\begin{equation}\label{eq:boson_action}
\mathcal{A}_g=\frac{g}{4\pi}\int d^2x\,(\nabla\varphi)^2,\qquad\varphi\equiv\varphi+2\pi,
\end{equation}
a Tomonaga--Luttinger liquid with Luttinger parameter~\cite{Giamarchi2004}
\begin{equation}\label{eq:K_of_g}
K=\frac1{2g}=\frac{\pi}{2\arccos(-\Delta)}.
\end{equation}
The free-fermion point $\Delta=0$ is $g=\tfrac12$ ($K=1$), and the Heisenberg point $\Delta=1$ is
$g=1$ ($K=\tfrac12$). The vertex operators $V_p=\cos(p\varphi)$ have dimension $x_p=p^2/2g=Kp^2$,
and the lattice spin in the dephasing basis decomposes as
\begin{equation}\label{eq:Z_dictionary}
Z_x\simeq-\frac1\pi\,\partial_x\varphi+c_1\cos\varphi+\cdots,
\end{equation}
with $c_1$ non-universal: a uniform part carried by the current, of dimension $1$, and an
oscillating part carried by $V_1$, of dimension $K$. The one-site translation acts as
$\varphi\to\varphi+\pi$, so the lowest harmonic allowed in a translation-invariant weight is the
umklapp operator $\cos2\varphi$, of dimension $4K$. By Eq.~\eqref{eq:mi_formula}, the two-site MI of
the bulk marginal decays as $\eta'^{2\Delta_{\rm MI}}$, with
\begin{equation}\label{eq:xxz_bulk_mi_exponent}
2\Delta_{\rm MI}^{\rm bulk}=\min\{2K,\,2\},
\end{equation}
the oscillating part dominating for $0<\Delta\le1$ and the current for $-1<\Delta<0$.

\paragraph*{Boundary conditions.} The uniform boundary state
$\bra{f}=\bigotimes_i(\bra{\uparrow}+\bra{\downarrow})_i\propto\bigotimes_i\bra{+x}_i$ is polarized in
the plane perpendicular to the measured axis. It pins the dual field and leaves $\varphi$ free, a
Neumann condition. The boundary operators diagonal in the $Z$ basis are the current
$\partial_x\varphi$, with $\Delta=1$, which carries the uniform part of $Z$ in
Eq.~\eqref{eq:Z_dictionary}, and the vertex operators $\cos p\varphi$, whose dimensions double at
the Neumann boundary, $\Delta=2Kp^2$. The staggered part of $Z$ is carried by $\cos\varphi$, with
$\Delta=2K$. Every local operator carried by $Z$ at the boundary thus has $2\Delta\ge2$, so a
perturbative gluing would be irrelevant.

A uniform field $e^{\mu\sum_iZ_i}$ is constant on the support of $\psi$, which has $\sum_iZ_i=0$,
and leaves the marginal unchanged. The staggered weight
\begin{equation}\label{eq:boson_field}
\rho_{{\rm bdy},\mu}(\bsig)\propto\psi(\bsig)\,e^{\mu\sum_i(-1)^iZ_i/2}
\end{equation}
couples to $\cos\varphi$, with $\Delta=2K$. For $K>\tfrac12$ it is irrelevant, as in the
Kane--Fisher criterion for a backscattering impurity~\cite{KaneFisher1992}, and its effects
decrease as $\mu N^{1-2K}$, or as $\mu^2N^{2(1-2K)}$ for $\log g$. At $\mu=\infty$ the weight imposes
a N\'eel pattern, a Dirichlet condition for $\varphi$. There the phase slip, a N\'eel domain wall
carried by a vertex operator of the dual field, has $\Delta=1/2K<1$ and is relevant, so the
Dirichlet boundary flows back to Neumann, consistent with $g_D/g_N=\sqrt{2K}>1$~\cite{OshikawaAffleck1997}.
Neumann is therefore the only stable boundary class, for every staggered field. At large $\mu$ there
is a transient pinned regime, with a small MI exponent and a nearly vanishing CMI, up to a crossover
length set by the phase-slip fugacity, which is exponentially small in $\mu$. At the Heisenberg point
$K=\tfrac12$ the staggered field is marginal, and $g_D=g_N$.

\subsubsection{Exact replica gluing}
\label{app:boson_gluing}

\begin{figure*}[t]
\centering
\includegraphics[width=\textwidth]{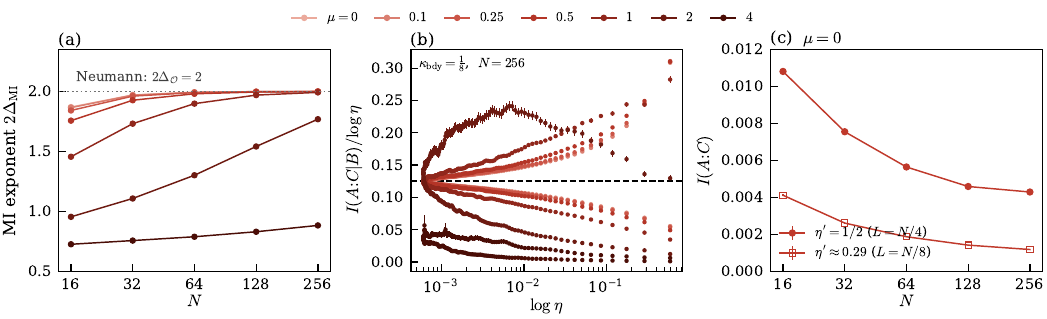}
\caption{\justifying Boundary marginal of the XX chain ($K=1$) in a staggered boundary field $\mu$
(light to dark), from exact free-fermion sampling on rings of $N=16$--$256$ sites. (a) Two-site MI
exponent at $r\simeq N/2$ against $N$. For $\mu\le1$ it converges to the Neumann value $2$; for
$\mu=2,4$ a transient pinned regime flows back toward it. (b) $I(A:C|B)/\log\eta$ for $|A|=|C|=2$ at
$N=256$. All $\mu\le2$ meet the prediction $\kappa_{\rm bdy}=\tfrac18$ at the most symmetric geometry
(smallest $\log\eta$), while $\mu=4$ is still pinned. (c) Uniform boundary, $\mu=0$: mutual
information of two arcs, $A=[0,L)$ and $C=[2L,3L)$, against $N$, at fixed cross ratio $\eta'=1/2$
($L=N/4$) and $\eta'\approx0.29$ ($L=N/8$). It decreases with $N$ but levels off, as expected for an
$N$-independent $G(\eta')>0$ (Proposition~\ref{prop:gluing}(ii)), although it has not converged at
$N=256$.}
\label{fig:boson_surface}
\end{figure*}

\paragraph*{Bulk.} Fold the bulk marginal into $2n$ half-planes, as in
Eq.~\eqref{eq:Zn_bulk_folded}. On $A^c$ the trace glues the ket and the bra of each replica: the $n$
differences within each pair are Dirichlet and the $n$ pair sums are Neumann. On $A$ all $2n$ sheets
are glued: all $2n-1$ relative fields are Dirichlet, and only the overall sum is Neumann. The two
Dirichlet subspaces are nested, and at each end of $A$ exactly $n-1$ orthogonal directions change
from Neumann to Dirichlet. For a single boson the Neumann--Dirichlet bcc operator has dimension
$1/16$, independently of the stiffness~\cite{Oshikawa:1996dj,Mattiello:2018kue}, so that
\begin{equation}
h_{\mathcal{B}\mathcal{J}}^{(n)}=\frac{n-1}{16},\qquad
\kappa_{\rm bulk}=2\,\partial_nh_{\mathcal{B}\mathcal{J}}^{(n)}\big|_{n\to1}=\frac18.
\end{equation}

The same result follows without a replica limit~\cite{Stephan2011,Stephan2014}. Let $\varphi(x)$ be a
field configuration on the row $\tau=0$ of the infinite plane. Its probability in the bulk
marginal is the path integral constrained to $\varphi(x)$ on the row. Writing
$\varphi(x,\tau)=\varphi_{\rm cl}+\varphi_0$, with $\varphi_{\rm cl}$ harmonic away from the row
and equal to $\varphi(x)$ on it, and $\varphi_0$ vanishing on the row, the action splits, and
\begin{equation}\label{eq:wavefunctional}
\begin{split}
\rho_{\rm bulk}[\varphi]&\propto e^{-\mathcal{A}_g[\varphi_{\rm cl}]},\\
\mathcal{A}_g[\varphi_{\rm cl}]&=\;\frac{g}{2\pi}\int\frac{dk}{2\pi}\,|k|\,|\varphi_k|^2.
\end{split}
\end{equation}
For the reduced distribution on $A=[0,\ell_A]$, the field is constrained only on the slit $A$, and
the same decomposition, with $\varphi_0$ Dirichlet on the slit, gives
\begin{equation}\label{eq:pA_boson}
\rho_g[\varphi_A]=e^{-\mathcal{A}_g[\varphi_{\rm cl}]}\,\frac{\Zslit_g}{\cZ_g},
\end{equation}
where $\cZ_g$ is the partition function on the plane and $\Zslit_g$ the same with a Dirichlet slit
along $A$. Since $\mathcal{A}_g$ is linear in $g$, raising Eq.~\eqref{eq:pA_boson} to the $n$-th
power only rescales the stiffness, and
\begin{equation}\label{eq:Zn_boson}
Z_{n,A}=\int\mathcal{D}\varphi_A\,\rho_g[\varphi_A]^n=\frac{\cZ_{ng}}{\Zslit_{ng}}
\left(\frac{\Zslit_g}{\cZ_g}\right)^{\!n}.
\end{equation}
The replicas have disappeared, and the $n$-dependence is entirely in the stiffness. The universal part
of $\ln(\Zslit_g/\cZ_g)$ comes from the two endpoints of the slit, corners of opening angle $2\pi$,
each contributing $c/16$ to the coefficient of the logarithm~\cite{CardyPeschel1988}, so
that~\cite{Stephan2014EFP,Stephan2014}
\begin{equation}\label{eq:EFP}
-\ln\frac{\Zslit_g}{\cZ_g}=a_g\,\ell_A+\frac c8\ln\cX_A+O(1),
\end{equation}
with $a_g$ non-universal. The coefficient of the logarithm depends only on $c=1$, and not on $g$.
The R\'enyi entropies are therefore
\begin{equation}\label{eq:Sn_boson}
S_A^{(n)}=s_n+\alpha_n\,\ell_A+\frac c8\ln\cX_A,
\end{equation}
with a logarithmic coefficient independent of $n$, so that the limit $n\to1$ gives
$\kappa_{\rm bulk}=c/8=1/8$, and the CMI is $I(A:C|B)=\tfrac18\log\eta$. The independence of $g$ is
visible already at the Gaussian level: the stiffness only rescales the covariance of $\varphi$ on the
row, which leaves the CMI of a Gaussian measure invariant.

Equation~\eqref{eq:Sn_boson} assumes that the Dirichlet slit remains critical at stiffness $ng$. On
the lattice the slit is perturbed by the umklapp harmonic $\cos2\varphi$, of dimension $2/(ng)$ at
stiffness $ng$, which is relevant along a line when this is smaller than
$1$~\cite{Stephan2011,Stephan2014}. The result therefore holds for $n<n_c=2/g=4K$, with $n_c\ge2$ on
the whole critical line, so the Shannon point $n=1$ is always in the unlocked regime. At the
Heisenberg point the umklapp operator is marginal, and logarithmic corrections to scaling are
expected as $\Delta\to1$.

\paragraph*{Boundary.} In Eq.~\eqref{eq:Zn_surf} each of the $n$ sheets is Neumann on $A^c$. Since
$\varphi$ is the integrated density, identifying the $Z$ configurations of the replicas on $A$ pins
the $n-1$ relative fields, which become Dirichlet, while their sum remains Neumann. At each end of
$A$, $n-1$ orthogonal directions change from Neumann to Dirichlet, so that
$h^{(n)}_{\mathcal{B}\mathcal{I}}=(n-1)/16$ and
\begin{equation}
\kappa_{\rm bdy}=\kappa_{\rm bulk}=\frac18 .
\end{equation}
The replica-free derivation gives the same result. At the Gaussian level
$\psi[\varphi]\propto e^{-\mathcal{A}_g[\varphi_{\rm cl}]/2}$, so the boundary marginal at stiffness
$g$ is the bulk marginal~\eqref{eq:wavefunctional} at stiffness $g/2$, that is at Luttinger parameter
$2K$. Since $\kappa$ does not depend on the stiffness, $\kappa_{\rm bdy}=\kappa_{\rm bulk}$, and
Eq.~\eqref{eq:xxz_bulk_mi_exponent} at $2K$ gives the boundary MI exponent $\min\{4K,2\}=2$, carried
by the current. The umklapp threshold becomes $n_c=8K\ge4$. Since the staggered boundary field is
irrelevant and the pinned N\'eel boundary flows back to Neumann, this holds for every staggered
field. The boundary marginal of the six-vertex model is therefore non-Markovian along the whole
critical line $K>\tfrac12$, although every operator it carries would give an irrelevant perturbative
gluing. At the Heisenberg point, $K=\tfrac12$, the staggered field is marginal and logarithmic
corrections are expected.

\subsubsection{Numerical results}

\paragraph*{Bulk.} We obtain the XXZ ground state on rings of $N=16,24,\dots,64$ sites with DMRG and
estimate the CMI by sampling the buffer from the MPS (Appendix~\ref{app:mps}). The CMI collapses onto
$\tfrac18\log\eta$ for $\Delta=\pm0.25,\pm0.5$ (red curves in Fig.~\ref{fig:bulk_vs_surface} of the main text).
Fitting $\kappa$ as the only parameter gives values $6$--$14\%$ below $1/8$, with a weak dependence
on $\Delta$. A deficit of this size is expected at $N\le64$: the vertex operators on the slit
generate $g$-dependent corrections to scaling, and even at the free-fermion point the analogous
coefficient required large sizes and extrapolation~\cite{Stephan2014}. The two-site MI follows
Eq.~\eqref{eq:xxz_bulk_mi_exponent} to within $6\%$ for $-0.75\le\Delta\le1$, the largest deviation
being at the Heisenberg point.

\paragraph*{Boundary.} At the XX point, $K=1$, the staggered weight~\eqref{eq:boson_field} is the
exponential of a fermion bilinear, so the deformed boundary state is Gaussian. We sample
$\rho_{{\rm bdy},\mu}$ exactly with free fermions (Appendix~\ref{app:mps}) on rings of $N=16$--$256$
sites, for $\mu\in\{0,0.1,0.25,0.5,1,2,4\}$.
\begin{itemize}
\item \emph{Weak field}, $\mu\le1$. The MI exponent converges to the Neumann value $2.000$ for every
$\mu$, and the finite-size deviation shrinks with $N$ [Fig.~\ref{fig:boson_surface}(a)]; at $\mu=1$
it goes from $1.46$ to $1.99$ for $N=16\to256$. The boundary entropy is $\log g_a=-0.3466$ to four
digits for every $\mu\le1$. At the most symmetric geometry, $|A|=|C|=2$ with $A$ and $C$ antipodal,
the CMI coefficient is $\kappa_{\rm bdy}=0.1250\pm0.0002$ at $N=256$ for every $\mu\le1$. Away from
it, $I(A:C|B)/\log\eta$ fans out with $|B|$, but all curves meet at $\tfrac18$
[Fig.~\ref{fig:boson_surface}(b)].
\item \emph{Strong field}, $\mu=2,4$. At small $N$ the boundary looks pinned: the MI exponent is
$0.73$ at $\mu=4$, $\log g_a\approx0$, and the CMI coefficient is $0.004$. With increasing $N$ every
diagnostic moves back toward Neumann. The two values of $\log g_a$ differ by
$0.347=\log\sqrt2=\log\sqrt{2K}$, as expected for $g_D/g_N$.
\end{itemize}
At the uniform boundary, the mutual information of two arcs at fixed cross ratio levels off as $N$
grows [Fig.~\ref{fig:boson_surface}(c)], consistent with $G(\eta')>0$ in
Proposition~\ref{prop:gluing}(ii), so the boundary marginal, like the bulk one, cannot be prepared
with a sublinear light cone.

\section{Numerical methods}
\label{app:mps}

\subsection{MPS sampling of the bulk CMI}

Ground states of the periodic chains are obtained by DMRG~\cite{White1992,Schollwock2011} using
ITensor~\cite{ITensor2022}, for $N=16,24,\dots,64$, as open-boundary MPS with bond dimension up to
$400$, truncation cutoff $10^{-10}$, and $30$ sweeps. The XXZ ground state is computed in the
$S^z_{\rm tot}=0$ sector using U(1) quantum numbers. For the Ising chain, the MPS is rotated into the
order-parameter basis. In both cases the MPS amplitudes are real and of fixed sign, as required by the
Perron--Frobenius theorem.

We estimate the CMI by sampling the buffer $B$ and evaluating the MI of $A$ and $C$ exactly for each
sample, following the conditional-sampling strategy of Ref.~\cite{Lloyd2025}. The MPS is brought to
right-canonical form, and the sites of $B$ are sampled from left to right. Before site $i\in B$ is
measured, all earlier unmeasured sites are left-canonicalized, so that site $i$ is the orthogonality
center and the conditional probability of outcome $s$ is the norm of the projected
tensor~\cite{FerrisVidal2012}. The projected tensor is normalized and absorbed into site $i+1$. After
$B$ is sampled, contracting the sites of $A$ and $C$ with open physical legs gives a tensor
$\psi_{ac\alpha}$, where $\alpha$ is the bond to the rest of the chain, and the exact conditional
distribution $\rho(a,c|b)=\sum_\alpha|\psi_{ac\alpha}|^2$. Its MI is averaged over $10^3$ samples of $b$
per geometry, and error bars are standard errors over the samples.

\subsection{Boundary marginals from MPS}

The boundary marginal is linear in the ground state, $\rho_{\rm bdy}(\bsig)\propto\psi(\bsig)
\prod_iw(\sigma_i)$, where $w$ contains the boundary field or fugacity. Since $\psi>0$, the MPS of
$\ket{\psi}$ with each physical leg weighted by $w$ is an MPS for the unnormalized distribution
itself, with non-negative entries. Every marginal follows by contracting the unmeasured sites with
the vector $w$, and the normalization is the overlap $\braket{f_\lambda}{\psi}$, which also gives the
boundary entropy through Eq.~\eqref{eq:lng}. We compute the magnetization, the two-site MI and the
overlap by exact contraction. For the CMI we sample the configuration $\bsig_B$ of the buffer site by
site, each conditional being a ratio of such contractions, and evaluate the conditional MI
$I(A:C|\bsig_B)$ exactly for each sample by
contracting the sites of $A$ and $C$ with open legs. We use $|A|=|C|\in\{1,2\}$,
$|B|=1,\dots,N/2-2|A|$, and $2\times10^4$ samples per geometry. For the golden chain, whose DMRG
ground state lives in the full $2^N$-dimensional space, the MPS is first projected exactly onto the
fusion-path space.

The fixed-shape data of Fig.~\ref{fig:tci_fss} of the main text are computed without sampling. For an interval of up
to $N/2$ sites, we enumerate the allowed configurations of each half, contract each with the
environment of the rest of the chain, and multiply the two sets of vectors, which gives the full
distribution of the interval and hence its entropy. The MI of two arcs is obtained in the same way,
with the buffer between them contracted with $w$. The four intervals entering each CMI share one
origin, which cancels the residual breaking of translation invariance by the MPS, of order $10^{-6}$
in the entropy of a single interval. At $N=24$ the CMIs agree with exact diagonalization to
$3\times10^{-10}$ at the ordinary boundary and to $3\times10^{-8}$ at the special and extraordinary boundaries.

\subsection{Free-fermion sampling}

At the free-fermion points, the transverse-field Ising chain at $\Gamma=1$ and the XX chain, we
sample the marginals exactly on rings of up to $N=256$ sites. For the mutual information of two arcs
in Fig.~\ref{fig:bulk_arc_mi} we sample $A$ first and then walk through $C$, conditioning one
functional on $A$ and the sampled part of $C$ and another on the sampled part of $C$ only. By the chain
rule, $I(A:C)$ is the average of the summed relative entropies of their single-site conditionals,
which agrees with exact diagonalization at $N=12$. The functional
$\omega(O)=\bra{\psi}O\ket{\psi}$ (bulk) or $\omega(O)=\bra{f}WO\ket{\psi}/\bra{f}W\ket{\psi}$
(boundary marginal, with a Gaussian boundary weight $W$) satisfies Wick's theorem, and is stored as an
antisymmetric $2N\times2N$ matrix of Majorana two-point functions. For the XX chain the lattice
spins are the commuting Majorana bilinears $Z_j=ib_ja_j$. For the Ising chain the spins are not
bilinears, but the domain walls $Z_jZ_{j+1}=ib_ja_{j+1}$ are. At zero field both marginals are
$\mathbb Z_2$ symmetric, so a block of $\ell$ spins has entropy $\log2$ plus that of its $\ell-1$
domain walls, and the spin CMI with lengths $(|A|,|B|,|C|)$ equals the domain-wall CMI with lengths
$(|A|,|B|-1,|C|)$. Measuring a bilinear updates the two-point matrix by a rank-two correction, which
gives an exact sequential sampler at cost $O(N^3)$ per trajectory. Each trajectory yields the exact
conditional MI of the two variables at the ends of the sampled buffer, and $I(A:C|B)$ is a sum of
these terms by the chain rule. The staggered field of Eq.~\eqref{eq:boson_field} is
$W\propto\prod_j(1+t_jZ_j)$ with $t_j=\tanh[\mu(-1)^j/2]$, a Gaussian operator, so the deformed
functional follows from the product rule for Gaussian operators. All moments of up to four variables
agree with exact diagonalization to $10^{-15}$ for $N\le10$.

\end{document}

%% file: figures/fig1_setup.tex
\begin{tikzpicture}[font=\small]
\tikzset{
  reg/.style   ={line width=2.4pt, line cap=butt},
  bulkpath/.style={black!60, line width=0.6pt, densely dashed, -{Latex[length=1.5mm]}},
  fp/.style={circle,draw=black,line width=0.6pt,inner sep=2.0pt},
  flow/.style={line width=1.0pt,hilite,-{Latex[length=2.2mm]}},
  blk/.style={line width=3.6pt, line cap=butt},
}

\begin{scope}[scale=0.62]
  \fill[black!4] (-5.05,-1.9) rectangle (5.05,1.75);
  \foreach \x in {-4.9,-4.55,...,4.91}{\foreach \y in {-1.75,-1.4,...,1.41}{\fill[lat!55] (\x,\y) circle (0.7pt);}}
  \fill[white, path fading=north] (-5.1,-1.95) rectangle (5.1,-1.25);
  \draw[black!30, line width=0.5pt] (-5.05,1.75) -- (5.05,1.75);
  \draw[reg,Acol] (-1.93,1.75) -- (-0.88,1.75);
  \draw[reg,Bcol] (-0.88,1.75) -- (0.52,1.75);
  \draw[reg,Ccol] (0.52,1.75) -- (1.93,1.75);
  \foreach \x in {-4.9,-4.55,...,-2.09,2.1,2.45,...,4.91}{\fill[black!40] (\x,1.75) circle (1.1pt);}
  \foreach \x in {-1.75,-1.4,-1.05}{\fill[Acol] (\x,1.75) circle (1.2pt);}
  \foreach \x in {-0.7,-0.35,0,0.35}{\fill[Bcol] (\x,1.75) circle (1.2pt);}
  \foreach \x in {0.7,1.05,1.4,1.75}{\fill[Ccol] (\x,1.75) circle (1.2pt);}
  \node[Acol] at (-1.4,2.12) {$A$};
  \node[Bcol] at (-0.18,2.12) {$B$};
  \node[Ccol] at (1.2,2.12) {$C$};
  \draw[bulkpath] (-1.4,1.6) .. controls (-1.25,0.45) and (1.05,0.45) .. (1.2,1.6);
  \node[anchor=west] at (5.2,1.75) {boundary};
  \draw[black!30, line width=0.5pt] (-5.05,-0.35) -- (5.05,-0.35);
  \draw[reg,Acol] (-1.93,-0.35) -- (-0.88,-0.35);
  \draw[reg,Bcol] (-0.88,-0.35) -- (0.52,-0.35);
  \draw[reg,Ccol] (0.52,-0.35) -- (1.93,-0.35);
  \foreach \x in {-4.9,-4.55,...,-2.09,2.1,2.45,...,4.91}{\fill[black!40] (\x,-0.35) circle (1.1pt);}
  \foreach \x in {-1.75,-1.4,-1.05}{\fill[Acol] (\x,-0.35) circle (1.2pt);}
  \foreach \x in {-0.7,-0.35,0,0.35}{\fill[Bcol] (\x,-0.35) circle (1.2pt);}
  \foreach \x in {0.7,1.05,1.4,1.75}{\fill[Ccol] (\x,-0.35) circle (1.2pt);}
  \draw[bulkpath] (-1.4,-0.2) .. controls (-1.3,0.55) and (1.1,0.55) .. (1.2,-0.2);
  \draw[bulkpath] (-1.4,-0.5) .. controls (-1.3,-1.4) and (1.1,-1.4) .. (1.2,-0.5);
  \node[anchor=west] at (5.2,-0.35) {bulk};
  \node[anchor=east] at (-5.9,0.7) {(a)};
\end{scope}

\def\bw{0.77}%
\begin{scope}[yshift=-2.25cm, xshift=-3.04cm]
  \newcommand{\cblk}[3]{\draw[blk,#2] ({\bw*(#1-1)+0.05},#3) -- ({\bw*#1-0.05},#3);}
  \draw[black!30, line width=0.6pt, dashed] (-0.45,0) -- (0,0);
  \draw[black!30, line width=0.6pt, dashed] ({9*\bw},0) -- ({9*\bw+0.45},0);
  \foreach \i in {1,...,7}{%
    \draw[psicol, line width=0.5pt, fill=psicol, fill opacity=0.06]
      ({\bw*(\i+0.5)},0) ellipse [x radius={1.43*\bw}, y radius=0.27];}
  \foreach \j in {1,...,9}{\cblk{\j}{black!45}{0}}
  \draw[black!70, line width=0.6pt, double, double distance=1.2pt, {Implies}-{Implies}] ({4.5*\bw},-0.42) -- ({4.5*\bw},-0.98);
  \node[anchor=east, font=\footnotesize, psicol, align=right] at ({4.5*\bw-0.15},-0.7) {block-local Gibbs\\at scale $\ell$};
  \node[anchor=west, font=\footnotesize, align=left] at ({4.5*\bw+0.15},-0.7) {fast decay of block CMI\\at scale $\ell$};
  \begin{scope}[yshift=-1.55cm]
  \draw[black!30, line width=0.6pt, dashed] (-0.45,0) -- (0,0);
  \draw[black!30, line width=0.6pt, dashed] ({9*\bw},0) -- ({9*\bw+0.45},0);
  \foreach \j in {1,2,8,9}{\cblk{\j}{black!22}{0}}
  \cblk{3}{Acol}{0}
  \foreach \j in {4,5,6}{\cblk{\j}{Bcol}{0}}
  \cblk{7}{Ccol}{0}
  \node[Acol] at ({2.5*\bw},0.3) {$A$};
  \node[Bcol] at ({4.5*\bw},0.3) {$B$};
  \node[Ccol] at ({6.5*\bw},0.3) {$C$};
  \draw[Bcol, line width=0.5pt, decorate, decoration={brace, amplitude=3pt, mirror}] ({3*\bw+0.05},-0.16) -- ({6*\bw-0.05},-0.16);
  \node[Bcol] at ({4.5*\bw},-0.5) {\footnotesize $k$ blocks};
  \draw[black!65, line width=0.5pt, {Bar[width=3pt]}-{Bar[width=3pt]}] (0.05,-0.26) -- ({\bw-0.05},-0.26);
  \node[black!75] at ({0.5*\bw},-0.52) {$\ell\sim o(N)$};
  \draw[black!65, line width=0.5pt, {Bar[width=3pt]}-{Bar[width=3pt]}] (0,-0.95) -- ({9*\bw},-0.95);
  \node[black!75,fill=white,inner sep=1.5pt] at ({4.5*\bw},-0.95) {\footnotesize window of $N=M\ell$ sites};
  \end{scope}
  \node[anchor=east] at (-0.6,-0.7) {(b)};
\end{scope}

\begin{scope}[yshift=-5.85cm, xshift=-3.04cm, font=\footnotesize]
  \draw[black!35,line width=0.5pt] (-0.2,0) -- ({9*\bw+0.2},0);
  \node[fp,fill=black] (Z) at (0.1,0) {};
  \node[fp,fill=white] (D) at ({4.5*\bw},0) {};
  \node[fp,fill=black] (O) at ({9*\bw-0.1},0) {};
  \draw[flow] ({4.5*\bw-0.25},0) -- (0.35,0);
  \draw[flow] ({4.5*\bw+0.25},0) -- ({9*\bw-0.35},0);
  \node[above=3pt,anchor=south west,inner sep=1pt] at (-0.25,0.12) {ordinary};
  \node[above=3pt] at (D) {special, $\lambda^*$};
  \node[above=3pt,anchor=south east,inner sep=1pt] at ({9*\bw+0.25},0.12) {extraordinary};
  \node[below=3pt,anchor=north west,align=left,inner sep=1pt] at (-0.25,-0.14) {Markovian\\[-1pt]$\ell\gg N^{1/5}$};
  \node[below=3pt,align=center,inner sep=1pt] at ({4.5*\bw},-0.14) {non-Markovian\\[-1pt]$\kappa\log\eta$};
  \node[below=3pt,anchor=north east,align=right,inner sep=1pt] at ({9*\bw+0.25},-0.14) {Markovian\\[-1pt]long-range MI};
  \node[anchor=east,font=\small] at (-0.6,0) {(c)};
\end{scope}
\end{tikzpicture}

%% file: figures/fig2_transfer_replica.tex
\begin{tikzpicture}[font=\small]
\tikzset{
  latl/.style={black!22, line width=0.35pt},
  win/.style={hilite, line width=1.6pt},
  brc/.style={psicol, line width=0.6pt, decorate, decoration={brace, amplitude=3pt}},
}

\newcommand{\tpatch}{%
  \fill[tube] (0,-2.2) rectangle (4,2.2);
  \foreach \x in {0.2,0.6,...,3.81}{\draw[latl] (\x,-2.0) -- (\x,2.0);}
  \foreach \y in {-2.0,-1.6,...,2.01}{\draw[latl] (0.2,\y) -- (3.8,\y);}
  \draw[black!45, line width=0.5pt] (0,-2.2) rectangle (4,2.2);}
\newcommand{\twin}[1]{%
  \draw[black!45, line width=0.8pt] (0.2,#1) -- (3.8,#1);
  \draw[win] (1.4,#1) -- (2.6,#1);
  \foreach \x in {0.2,0.6,1.0,3.0,3.4,3.8}{\fill[black!45] (\x,#1) circle (1.1pt);}
  \foreach \x in {1.4,1.8,2.2,2.6}{\fill[hilite] (\x,#1) circle (1.5pt);}}
\begin{scope}[scale=0.5]
  \tpatch
  \twin{0}
  \node[font=\footnotesize, fill=tube, inner sep=1pt] at (2,1.05) {$\T^{L_\tau/2}$};
  \node[font=\footnotesize, fill=tube, inner sep=1pt] at (2,-1.05) {$\T^{L_\tau/2}$};
  \node[black!55,font=\footnotesize] at (2,2.6) {$\bra{f}$};
  \node[black!55,font=\footnotesize] at (2,-2.65) {$\ket{f}$};
  \node at (2,3.45) {bulk};
  \node at (2,-3.35) {$\rho_{\rm bulk}\propto\psi^2$};
  \begin{scope}[shift={(6.6,0)}]
    \tpatch
    \twin{-2.0}
    \node[font=\footnotesize, fill=tube, inner sep=1pt] at (2,0.1) {$\T^{L_\tau}$};
    \node[black!55,font=\footnotesize] at (2,2.6) {$\ket{f}$};
    \node at (2,3.45) {boundary};
    \node at (2,-3.35) {$\rho_{\rm bdy}\propto\psi$};
  \end{scope}
  \node[anchor=east] at (-2.3,0) {(a)};
\end{scope}

\begin{scope}[yshift=-3.55cm,
    x={(0.50cm,0.36cm)}, y={(1cm,0cm)}, z={(0cm,1cm)},
    sheet/.style={fill=tube, fill opacity=0.9, draw=lat, line width=0.35pt, line join=round},
    rowAc/.style={lat!75, line width=0.45pt, densely dashed},
    pinch/.style={hilite, line width=1.7pt, line cap=round},
    small/.style={font=\scriptsize}]
  \def\tgW{2.30}
  \def\tgAone{0.80}
  \def\tgAtwo{1.50}
  \def\tgSw{0.28}
  \def\tgD{0.80}
  \def\tgGap{0.36}
  \pgfmathdeclarefunction{tgsstep}{1}{%
    \pgfmathparse{min(max(#1,0),1)}\pgfmathsetmacro{\tgT}{\pgfmathresult}%
    \pgfmathparse{\tgT*\tgT*(3-2*\tgT)}}
  \pgfmathdeclarefunction{tgbump}{1}{%
    \pgfmathparse{tgsstep((#1-\tgAone+\tgSw)/\tgSw)*(1-tgsstep((#1-\tgAtwo)/\tgSw))}}
  \newcommand{\tgHalfSheet}[2]{%
    \filldraw[sheet] (0,{#2*\tgD},#1) -- (\tgW,{#2*\tgD},#1) -- (\tgW,0,#1)
       -- plot[domain=\tgW:0,samples=50,smooth] (\x,0,{#1*(1-tgbump(\x))})
       -- cycle;}
  \newcommand{\tgSheetRow}[1]{%
    \draw[rowAc] (0,0,#1) -- ({\tgAone-\tgSw},0,#1);
    \draw[rowAc] ({\tgAtwo+\tgSw},0,#1) -- (\tgW,0,#1);}

  \begin{scope}[xshift=0.42cm]
    \foreach \tgZ in {-1,0,1}{\tgHalfSheet{\tgZ*\tgGap}{-1}\tgHalfSheet{\tgZ*\tgGap}{1}%
                              \tgSheetRow{\tgZ*\tgGap}}
    \draw[pinch] (\tgAone,0,0) -- (\tgAtwo,0,0);
    \draw[psicol,line width=0.5pt,decorate,decoration={brace,amplitude=3pt}]
      (0,-\tgD-0.10,-1.05*\tgGap) -- (0,-\tgD-0.10,1.05*\tgGap)
      node[midway,left=3pt,psicol,small] {$n$};
    \node[small,hilite!85!black,anchor=west] at (\tgAtwo,0.05,0.12) {$A$};
  \end{scope}
  \begin{scope}[xshift=3.3cm]
    \foreach \tgZ in {-1,0,1}{\tgHalfSheet{\tgZ*\tgGap}{1}\tgSheetRow{\tgZ*\tgGap}}
    \draw[pinch] (\tgAone,0,0) -- (\tgAtwo,0,0);
    \draw[psicol,line width=0.5pt,decorate,decoration={brace,amplitude=3pt}]
      (0,-0.10,-1.05*\tgGap) -- (0,-0.10,1.05*\tgGap)
      node[midway,left=3pt,psicol,small] {$n$};
    \node[small,hilite!85!black,anchor=east] at (\tgAtwo,-0.05,0.12) {$A$};
  \end{scope}
  \node[anchor=east,font=\small] at (0,-1.15,0) {(b)};
\end{scope}
\end{tikzpicture}

%% file: figures/fig_chain_cmi.tex
\begin{tikzpicture}[font=\small]
\tikzset{blk/.style={line width=4.2pt, line cap=butt}}
\newcommand{\cblk}[3]{\draw[blk,#2] ({0.8*(#1-1)+0.06},#3) -- ({0.8*#1-0.06},#3);}
\newcommand{\clab}[4]{\node[#2] at ({0.8*#1-0.4},{#3+0.32}) {#4};}
\newcommand{\infline}[1]{%
  \draw[black!30, line width=0.6pt, dashed] (-1.1,#1) -- (0,#1);
  \draw[black!30, line width=0.6pt, dashed] (8,#1) -- (9.1,#1);
  \draw[black!15, line width=0.4pt] (0,#1) -- (8,#1);
  \draw[black!45, line width=0.4pt] (0,{#1-0.13}) -- (0,{#1+0.13});
  \draw[black!45, line width=0.4pt] (8,{#1-0.13}) -- (8,{#1+0.13});}

\infline{0}
\foreach \j in {1,2,8,9,10}{\cblk{\j}{black!22}{0}}
\cblk{3}{Acol}{0}
\foreach \j in {4,5,6}{\cblk{\j}{Bcol}{0}}
\cblk{7}{Ccol}{0}
\clab{3}{Acol}{0}{$A$}
\clab{5}{Bcol}{0}{$B$}
\clab{7}{Ccol}{0}{$C$}
\draw[black!65, line width=0.5pt, {Bar[width=3pt]}-{Bar[width=3pt]}] (0.06,-0.3) -- (0.74,-0.3);
\node[black!75] at (0.4,-0.55) {$\ell$};
\node at (4,0.75) {(a) contiguous, $\varepsilon_k$};

\begin{scope}[yshift=-1.5cm]
\infline{0}
\foreach \j in {1,2,3,7,8,9,10}{\cblk{\j}{Ccol}{0}}
\cblk{4}{Bcol}{0}
\cblk{6}{Bcol}{0}
\cblk{5}{Acol}{0}
\clab{5}{Acol}{0}{$A$}
\clab{4}{Bcol}{0}{$B$}
\clab{6}{Bcol}{0}{$B$}
\clab{2}{Ccol}{0}{$C$}
\clab{8.5}{Ccol}{0}{$C$}
\node at (4,-0.55) {(b) annular, $\varepsilon_\circ$};
\end{scope}
\end{tikzpicture}

%% file: figures/fig_twolayer.tex
\begin{tikzpicture}[font=\small]
\tikzset{blk/.style={line width=4.2pt, line cap=butt},
  gate/.style={draw=black!65, line width=0.5pt, rounded corners=2pt}}
\newcommand{\tblk}[3]{\draw[blk,#2] ({0.8*(#1-1)+0.06},#3) -- ({0.8*#1-0.06},#3);}
\newcommand{\tline}[1]{%
  \draw[black!30, line width=0.6pt, dashed] (-1.1,#1) -- (0,#1);
  \draw[black!30, line width=0.6pt, dashed] (8,#1) -- (9.1,#1);
  \draw[black!15, line width=0.4pt] (0,#1) -- (8,#1);
  \draw[black!45, line width=0.4pt] (0,{#1-0.13}) -- (0,{#1+0.13});
  \draw[black!45, line width=0.4pt] (8,{#1-0.13}) -- (8,{#1+0.13});}
\def\yA{0.32}\def\yB{0.78}
\def\yC{0.94}\def\yD{1.28}
\def\yS{0.44}
\def\yT{2.06}

\foreach \j in {1,...,10}{\draw[black!25, line width=0.5pt] ({0.8*\j-0.4},0.1) -- ({0.8*\j-0.4},{\yT-0.1});}

\tline{0}
\foreach \j in {1,...,10}{\tblk{\j}{black!12}{0}}
\tline{\yT}
\foreach \j in {1,3,5,7,9}{\tblk{\j}{Bcol}{\yT}}
\foreach \j in {2,4,6,8,10}{\tblk{\j}{Acol}{\yT}}

\foreach \j in {1,3,5,7,9}{%
  \draw[gate, fill=Bcol!30] ({0.8*(\j-1)+0.06},\yA) rectangle ({0.8*\j-0.06},\yB);}

\def\brick#1#2#3#4{%
  \fill[Acol, opacity=0.14, rounded corners=2pt] ({0.8*(#1-1)+0.06},{\yC+#4}) rectangle ({0.8*#2-0.06},{\yD+#4});
  \fill[Acol, opacity=0.35] ({0.8*(#3-1)+0.06},{\yC+#4}) rectangle ({0.8*#3-0.06},{\yD+#4});
  \draw[gate] ({0.8*(#1-1)+0.06},{\yC+#4}) rectangle ({0.8*#2-0.06},{\yD+#4});}
\brick{1}{3}{2}{0}
\brick{3}{5}{4}{\yS}
\brick{5}{7}{6}{0}
\brick{7}{9}{8}{\yS}
\brick{9}{10}{10}{0}

\node[black!75, align=right, anchor=east] at (-0.08,{(\yA+\yB)/2}) {\scriptsize $\rho(x_o)$};
\node[black!75, align=right, anchor=east] at (-0.08,{(\yC+\yD+\yS)/2}) {\scriptsize $\rho(x_e|x_{e\pm1})$};
\node[black!75, fill=white, inner sep=1pt] at (8.55,0) {\scriptsize input};
\node[black!75, fill=white, inner sep=1pt] at (8.55,\yT) {\scriptsize $q$};
\draw[black!45, line width=0.4pt, -{Latex[length=1.1mm]}] (8.75,0.4) -- (8.75,1.65);
\node[black!55, rotate=90] at (8.95,1.025) {\scriptsize time};

\draw[black!65, line width=0.5pt, {Bar[width=3pt]}-{Bar[width=3pt]}] (0.06,-0.3) -- (0.74,-0.3);
\node[black!75] at (0.4,-0.52) {$\ell$};
\draw[black!65, line width=0.5pt, {Bar[width=3pt]}-{Bar[width=3pt]}] (1.66,-0.3) -- (3.94,-0.3);
\node[black!75,fill=white,inner sep=1.5pt] at (2.8,-0.3) {$3\ell$};
\end{tikzpicture}

%% file: figures/fig_replica_sheets.tex
\begin{tikzpicture}[
    x={(0.50cm,0.36cm)}, y={(1cm,0cm)}, z={(0cm,1cm)},
    sheet/.style  ={fill=tube, fill opacity=0.9, draw=lat, line width=0.35pt,
                    line join=round},
    rowAc/.style  ={lat!75, line width=0.45pt, densely dashed},
    pinch/.style  ={hilite, line width=1.7pt, line cap=round},
    hinge/.style  ={lat, line width=0.6pt},
    stepar/.style ={black!55, line width=0.6pt, -{Latex[length=1.6mm]}},
    lab/.style    ={font=\footnotesize},
    small/.style  ={font=\scriptsize},
  ]

\def\rsW{2.30}
\def\rsAone{0.80}
\def\rsAtwo{1.50}
\def\rsSw{0.28}
\def\rsD{0.80}
\def\rsGap{0.36}
\def\rsH{0.20}
\def\rsR{0.70}

\pgfmathdeclarefunction{rssstep}{1}{%
  \pgfmathparse{min(max(#1,0),1)}\pgfmathsetmacro{\rsT}{\pgfmathresult}%
  \pgfmathparse{\rsT*\rsT*(3-2*\rsT)}}
\pgfmathdeclarefunction{rsbump}{1}{%
  \pgfmathparse{rssstep((#1-\rsAone+\rsSw)/\rsSw)*(1-rssstep((#1-\rsAtwo)/\rsSw))}}

\newcommand{\rsHalfSheet}[2]{%
  \filldraw[sheet] (0,{#2*\rsD},#1) -- (\rsW,{#2*\rsD},#1) -- (\rsW,0,#1)
     -- plot[domain=\rsW:0,samples=50,smooth] (\x,0,{#1*(1-rsbump(\x))})
     -- cycle;}
\newcommand{\rsSheetRow}[1]{%
  \draw[rowAc] (0,0,#1) -- ({\rsAone-\rsSw},0,#1);
  \draw[rowAc] ({\rsAtwo+\rsSw},0,#1) -- (\rsW,0,#1);}

\newcommand{\rsPage}[2]{%
  \filldraw[sheet]
     (0,{\rsH*cos(#2)+\rsR*cos(#1)},{\rsH*sin(#2)+\rsR*sin(#1)})
     -- (\rsW,{\rsH*cos(#2)+\rsR*cos(#1)},{\rsH*sin(#2)+\rsR*sin(#1)})
     -- plot[domain=\rsW:0,samples=50,smooth]
          (\x,{\rsH*(1-rsbump(\x))*cos(#2)},{\rsH*(1-rsbump(\x))*sin(#2)})
     -- cycle;}
\newcommand{\rsHinge}[1]{%
  \draw[hinge] (0,{\rsH*cos(#1)},{\rsH*sin(#1)})
            -- ({\rsAone-\rsSw},{\rsH*cos(#1)},{\rsH*sin(#1)});
  \draw[hinge] ({\rsAtwo+\rsSw},{\rsH*cos(#1)},{\rsH*sin(#1)})
            -- (\rsW,{\rsH*cos(#1)},{\rsH*sin(#1)});}

\begin{scope}
  \node[lab,anchor=south] at (0,0.55,3.05) {(a) bulk marginal};

  \begin{scope}[shift={(0,0,1.60)}]
    \foreach \rsZ in {-1,0,1}{\rsHalfSheet{\rsZ*\rsGap}{-1}\rsHalfSheet{\rsZ*\rsGap}{1}%
                             \rsSheetRow{\rsZ*\rsGap}}
    \draw[pinch] (\rsAone,0,0) -- (\rsAtwo,0,0);
    \draw[psicol,line width=0.5pt,decorate,decoration={brace,amplitude=3pt}]
      (0,-\rsD-0.10,-1.05*\rsGap) -- (0,-\rsD-0.10,1.05*\rsGap)
      node[midway,left=3pt,psicol,small] {$n$};
    \node[small,hilite!85!black,anchor=west] at (\rsAtwo,0.05,0.12) {$A$};
  \end{scope}

  \draw[stepar] (0,-0.45,0.62) -- (0,-0.45,0.02)
     node[midway,left=1pt,small,black!65,align=right] {fold\\at $\tau=0$};

  \begin{scope}[shift={(0,0,-0.95)},x={(0.58cm,0.10cm)}]
    \foreach \rsTa/\rsTb in {150/128, 102/80, 56/34}{%
       \pgfmathsetmacro{\rsHm}{0.5*(\rsTa+\rsTb)}%
       \rsPage{\rsTa}{\rsHm}\rsPage{\rsTb}{\rsHm}\rsHinge{\rsHm}}
    \draw[pinch] (\rsAone,0,0) -- (\rsAtwo,0,0);
    \node[small,psicol,anchor=east] at (0,-0.62,0.62) {$2n$};
    \node[small,hilite!85!black,anchor=west] at (\rsAtwo,0.10,-0.10) {$\mathcal{B}$ on $A$};
    \node[small,lat,anchor=north] at (0,0,-0.10) {$\mathcal{J}$ on $A^c$};
  \end{scope}
\end{scope}

\begin{scope}[xshift=4.15cm]
  \node[lab,anchor=south] at (0,0.55,3.05) {(b) boundary marginal};

  \begin{scope}[shift={(0,0,1.60)}]
    \foreach \rsZ in {-1,0,1}{\rsHalfSheet{\rsZ*\rsGap}{1}\rsSheetRow{\rsZ*\rsGap}}
    \draw[pinch] (\rsAone,0,0) -- (\rsAtwo,0,0);
    \draw[psicol,line width=0.5pt,decorate,decoration={brace,amplitude=3pt}]
      (0,-0.10,-1.05*\rsGap) -- (0,-0.10,1.05*\rsGap)
      node[midway,left=3pt,psicol,small] {$n$};
    \node[small,hilite!85!black,anchor=east] at (\rsAtwo,-0.05,0.12) {$A$};
  \end{scope}

  \draw[stepar] (0,-0.45,0.62) -- (0,-0.45,0.02)
     node[midway,left=1pt,small,black!65,align=right] {open as\\a book};

  \begin{scope}[shift={(0,0,-0.95)},x={(0.58cm,0.10cm)}]
    \foreach \rsTa in {142, 92, 42}{\rsPage{\rsTa}{\rsTa}\rsHinge{\rsTa}}
    \draw[pinch] (\rsAone,0,0) -- (\rsAtwo,0,0);
    \node[small,psicol,anchor=east] at (0,-0.58,0.50) {$n$};
    \node[small,hilite!85!black,anchor=west] at (\rsAtwo,0.10,-0.10) {$\mathcal{B}$ on $A$};
    \node[small,lat,anchor=north] at (0,0,-0.10) {$\mathcal{I}$ on $A^c$};
  \end{scope}
\end{scope}

\end{tikzpicture}

%% file: figures/fig_surface_rg.tex
\begin{tikzpicture}[font=\small,
    fp/.style={circle,draw=black,line width=0.6pt,inner sep=2.4pt},
    flow/.style={line width=1.1pt,hilite,-{Latex[length=2.6mm]}},
    cls/.style={font=\small\itshape},
    glu/.style={font=\footnotesize,align=center},
    ttl/.style={font=\small\bfseries,anchor=west},
    axl/.style={font=\footnotesize,black!60},
  ]
\begin{scope}[yshift=0cm]
  \node[ttl] at (-0.3,1.25) {(a) Ising};
  \draw[black!35,line width=0.5pt] (0.4,0) -- (15.6,0);
  \node[fp,fill=black] (M) at (1,0) {};
  \node[fp,fill=white] (F) at (8,0) {};
  \node[fp,fill=black] (P) at (15,0) {};
  \draw[flow] (7.7,0) -- (1.3,0);
  \draw[flow] (8.3,0) -- (14.7,0);
  \node[above=4pt] at (M) {fixed $(-)$};
  \node[above=4pt] at (F) {free};
  \node[above=4pt] at (P) {fixed $(+)$};
  \node[cls,below=4pt] (cM) at (M) {normal};
  \node[cls,below=4pt] (cF) at (F) {ordinary};
  \node[cls,below=4pt] (cP) at (P) {normal};
  \node[glu,below=0pt] at (cM.south) {$T$, $2\Delta=4$: irrelevant};
  \node[glu,below=0pt] at (cF.south) {$\sigma_b$, $2\Delta=1$: marginally irrelevant};
  \node[glu,below=0pt] at (cP.south) {$T$, $2\Delta=4$: irrelevant};
  \node[axl] at (4.5,0.3) {$b<0$};
  \node[axl] at (11.5,0.3) {$b>0$};
\end{scope}
\begin{scope}[yshift=-3.0cm]
  \node[ttl] at (-0.3,1.25) {(b) Tricritical Ising};
  \draw[black!35,line width=0.5pt] (0.4,0) -- (15.6,0);
  \node[fp,fill=black] (Z) at (1,0) {};
  \node[fp,fill=white] (Dd) at (9,0) {};
  \node[fp,fill=black] (O) at (15,0) {};
  \draw[flow] (8.7,0) -- (1.3,0);
  \draw[flow] (9.3,0) -- (14.7,0);
  \draw[black!70,line width=0.7pt] (5.2,-0.13) -- (5.2,0.13);
  \node[axl] at (5.2,0.33) {$\lambda=0$};
  \node[above=4pt] at (Z) {$(0)$};
  \node[above=4pt] at (Dd) {$(d)$, $\lambda=\lambda^*$};
  \node[above=4pt] at (O) {$(-)+(+)$};
  \node[cls,below=4pt] (cZ) at (Z) {ordinary};
  \node[cls,below=4pt] (cD) at (Dd) {special};
  \node[cls,below=4pt] (cO) at (O) {extraordinary};
  \node[glu,below=0pt] at (cZ.south) {$\psi_{(3,1)}$, $2\Delta=3$: irrelevant};
  \node[glu,below=0pt] at (cD.south) {$\sigma_b$, $2\Delta=\tfrac15$: relevant};
  \node[glu,below=0pt] at (cO.south) {sector label: $h_{\rm bcc}=0$};
  \node[axl] at (11.9,0.3) {boundary fugacity $\lambda$};
\end{scope}
\begin{scope}[yshift=-6.0cm]
  \node[ttl] at (-0.3,1.25) {(c) Compact boson};
  \draw[black!35,line width=0.5pt] (0.4,0) -- (15.6,0);
  \node[fp,fill=black] (N) at (1,0) {};
  \node[fp,fill=white] (D) at (15,0) {};
  \draw[flow] (14.7,0) -- (1.3,0);
  \node[above=4pt] at (N) {Neumann};
  \node[above=4pt,anchor=south east] at ([xshift=6pt]D.north) {Dirichlet (pinned N\'eel), $\mu=\infty$};
  \node[glu,below=4pt,anchor=north west] at ([xshift=-6pt]N.south west) {exact gluing, $\kappa_{\rm bdy}=\tfrac18$};
  \node[glu,below=4pt,anchor=north east] at ([xshift=6pt]D.south) {unstable to phase slips};
  \node[axl] at (8,0.3) {staggered boundary field $\mu$};
\end{scope}
\end{tikzpicture}

%% file: main.bbl
\begin{thebibliography}{79}
\bibitem [{Not()}]{NoteONotation}%
  \BibitemOpen
  \href@noop {} {}\bibinfo {note} {We write $f\sim o(g)$ if $f/g\to0$, and
  $f\sim O(g)$ if $f/g$ stays bounded, as $N\to\infty$.}\BibitemShut {Stop}%
\end{thebibliography}
